\documentclass[12pt,letterpaper]{article}
\pdfoutput=1

\usepackage{microtype}
\usepackage[dvipsnames]{xcolor}
\usepackage{amsmath,amssymb,amsthm,booktabs,needspace}
\usepackage{mathtools,mathrsfs,tabularx,xurl}
\usepackage[numbers,sort&compress]{natbib}
\definecolor{darkblue}{rgb}{0.15,0.35,0.55}
\definecolor{reddish}{rgb}{0.65,0.2,0.2}
\newcommand{\papertitle}{Bound States in the Continuum}
\newcommand{\paperauthor}{Savdeep Sethi}
\newcommand{\paperauthors}{\paperauthor}
\usepackage[linktocpage=true,bookmarksdepth=2]{hyperref}
\hypersetup{
  colorlinks=true, citecolor=darkblue, linkcolor=reddish, urlcolor=darkblue,
  pdftitle={\papertitle},
  pdfauthor={\paperauthors}
}

\makeatletter
\renewcommand\section{\@startsection{section}{1}{\z@}%
  {-3.5ex \@plus -1ex \@minus -.2ex}{2.3ex \@plus .2ex}%
  {\normalfont\large\bfseries}}
\renewcommand\subsection{\@startsection{subsection}{2}{\z@}%
  {-3.25ex \@plus -1ex \@minus -.2ex}{1.5ex \@plus .2ex}%
  {\normalfont\normalsize\bfseries}}
\makeatother
\newcommand{\ul}{\underline}
\newcommand{\minorheading}[1]{\subsubsection*{\ul{\normalfont\itshape #1}}}
\newcommand{\authorname}[2]{\textbf{#1}\footnote{\href{mailto:#2}{\texttt{#2}}}}
\numberwithin{equation}{section}
\newtheorem{theorem}{Theorem}[section]

\newcommand{\Hphys}{\mathcal H_{\mathrm{phys}}}

\newcommand{\Spin}{\operatorname{Spin}}
\newcommand{\SU}{\operatorname{SU}}

\newcommand{\U}{\operatorname{U}}
\newcommand{\Tr}{\operatorname{Tr}}

\newcommand{\diag}{\operatorname{diag}}
\newcommand{\one}{\mathbf1}
\newcommand{\RR}{\mathbb R}
\newcommand{\CC}{\mathbb C}

\newcommand{\physcore}{\mathscr C}
\newcommand{\HphysOp}{H_{\mathrm{phys}}}

\begin{document}
\pagenumbering{roman}
\begin{titlepage}
\begin{center}
December 26, 2026 \hfill \phantom{x}

\vspace{2cm}
{\Large\bfseries \papertitle\par}

\vspace{1.25cm}
\authorname{\paperauthor}{sethi@uchicago.edu}\par
\vspace{0.2cm}
{\itshape Leinweber Institute for Theoretical Physics \& Enrico Fermi Institute\\
\& Kadanoff Center for Theoretical Physics,\\
University of Chicago, Chicago, IL 60637, USA\par}
\vspace{0.4cm}
\end{center}
\vspace{1.5cm}

\begin{abstract}
\baselineskip=18pt
Supersymmetric collections of D-particles often have flat
directions along which particles can separate with no cost
in energy. Examples of this type include the quantum mechanics of
one or two D0-branes interacting with any number of coincident
D4-branes, and the relative quantum mechanics of two D0-branes.
In each of these systems, we find infinitely many positive-energy
non-BPS bound states.
Somewhat surprisingly, in the systems with a single D0-brane we find
infinitely many
bound states embedded in the continuum, even within a single
symmetry sector. Supersymmetry is central to the existence of both the continuum and these embedded bound states.
We determine the large angular momentum behavior of the lowest
energies in several families of bound states. For a single D0-brane
interacting with multiple D4-branes, even the power governing this
growth can depend on whether we fix the flavor representation.
For two D0-branes interacting with D4-branes, we find infinitely many
symmetry sectors in which the lowest energy lies strictly below the
breakup threshold.
\end{abstract}
\end{titlepage}

\pagenumbering{arabic}
\linespread{1.25}\selectfont
\allowdisplaybreaks[2]
\widowpenalty=9000
\clubpenalty=9000
\tableofcontents

\section{Introduction}
\label{sec:comb-intro}

\minorheading{Motivation}

How much energy does it take to remove a D0-brane from a D4-brane?
The supersymmetric bound state is a delicate threshold state sitting at the bottom of a continuum of scattering states, so any
small excitation provides sufficient energy to separate the D0-brane.
One might therefore expect any excited state to decay, perhaps
after spending a very long time in the neighborhood of the D4-brane.
Instead we will see that infinitely many excited non-BPS states are perfectly
stable. We will find similar results for one D0-brane interacting
with multiple D4-branes and for two D0-branes, both with and without
D4-branes.

How should we excite the system? We can draw some inspiration from
spinning black holes, which can be extremal without being BPS. This
suggests looking for stable states carrying angular momentum.
Throughout this discussion we ignore the free motion of the D0-brane
parallel to the D4-brane. Suppose we give the D0-brane angular
momentum in the five directions transverse to the D4-brane. At large separation $r$ the
cost of carrying any fixed orbital angular momentum goes to zero
like $1/r^2$. Now suppose we give the system angular momentum in the
four directions along the D4-brane.  How can
the remaining degrees of freedom carry this angular momentum when the
branes are far apart?

The answer involves the strings stretching between the two branes.
Their excitation energies grow linearly with $r$. Supersymmetry cancels
the zero point energy of these oscillators, allowing the D0-brane to
escape with these modes in their ground state. However, the light fermions can carry only a limited
amount of angular momentum. Once we exceed this limit we must excite
the stretched strings. Pulling the branes apart then costs an unbounded
amount of energy. This simple observation leads to infinitely many
non-BPS bound states.

\minorheading{A bigger surprise}

So far we have argued for bound states by choosing quantum numbers for
which there are no scattering states. Can we find bound states with
precisely the same quantum numbers as scattering states? Supersymmetry
provides a way to do this. Consider the $\SU(2)_R$ subgroup of rotations along the D4-brane. The largest
R-spin available to the separated branes is one. Start with a bound
state of $R$-spin $3/2$. The supercharges are doublets, so we can try to
use a supercharge to turn this state into a state of $R$-spin one at precisely
the same energy. If we succeed we have produced a normalizable state
with just the spin needed for escape.

Two issues arise immediately. The $R$-spin-one component could vanish.
Even if it survives, an additional conserved quantum number could
distinguish it from the scattering states. For one D4-brane there
\emph{is} a further splitting of the Hamiltonian in the transverse
scalar sector of $R$-spin one. This splitting is invisible to the
$\Spin(5)\times\SU(2)_R$ quantum numbers. In one of the two resulting
blocks the strings stretching between the branes must be excited.
We therefore expect only bound states in this block. In the other
block the strings can remain in their ground state and the D0-brane
can escape. It is in this very block that we find infinitely many
distinct bound-state energies. We also construct scattering states
in the block at all positive energies. The bound
states are orthogonal to scattering wave packets, as they must be.
It is their energies that overlap.

What happens to these bound states when we add a second D4-brane?
A D0-brane sitting on the coincident D4-branes can be viewed as a
pointlike instanton of the gauge theory supported on the D4-branes.
The instanton can now grow to arbitrarily large size. In the
D0-brane quantum mechanics this motion is described by a new branch
of classical vacua, the Higgs branch. We might worry that even the
spin-$3/2$ state can escape this way. The key observation
is that a rotation of the instanton by $\SU(2)_R$ can be undone by
a flavor rotation. For a flavor singlet we need only count the spin
carried by the light fermions. Once again the largest spin is one.
This observation gives us the same construction of embedded eigenvalues for
any number of coincident D4-branes.

Adding a second D0-brane changes the question. We can now
put half the angular momentum on each of two bound states
and separate them along the D4-brane. The two D0-branes can
be arbitrarily far apart without stretching a single excited
string between them. To establish binding we have to compare
the energy of the pair with the least energy of all its possible
decay products. We will see explicitly how the strings between
the D0-branes lower the energy when the two come together.

Our interest here is in the positive-energy spectrum. There is a
considerable history to the study of supersymmetric bound states in
these systems. The quantum mechanics of one D0-brane interacting with
one D4-brane also arises in the study of H-monopoles in the heterotic
string \cite{WittenSmallInstantons,PorratiHMonopoles,SethiSternHMonopoles,DKPS}.
The $L^2$ index of this quantum mechanics is one
\cite{SethiSternHMonopoles}. Together with an invariance theorem
\cite{SethiSternInvariance} this implies that the supersymmetric
ground state is unique. A different approach to establishing existence
was developed in \cite{PorratiRozenberg,EHS2005}. The $L^2$ index is
also one for a D0-brane interacting with two coincident D4-branes
\cite{KeurentjesSethi}. For related results on the resolved moduli
space of instantons see \cite{DHKBoundStates,KimLeeYi,LeeYiIndex}.

The structure of the supersymmetric ground state for one D0-brane and
one D4-brane was studied in \cite{SethiStern2000}. One lesson from
that analysis is that the massive degrees of freedom play a role even
in determining the leading asymptotic behavior of the wavefunction.
The dependence of the excited states of the massive degrees of freedom
on the direction of separation also gives rise to interesting geometric
phases \cite{PedderSonnerTong2007}. We will encounter a related
phenomenon in our study of scattering states. Virtual transitions to
excited states of the stretched strings modify even the leading
inverse square potential for the radial motion.

\minorheading{Summary}

In each of the following systems we remove the decoupled free
multiplet and impose Gauss' law before counting states.
\begin{enumerate}
\item In Sections~\ref{sec:d1-system} and~\ref{sec:d1-fine} we study
one D0-brane and one D4-brane. We prove the statement about embedded
eigenvalues and explain precisely which symmetries we resolve.
In Section~\ref{sec:d1-other} we find two quite different laws for
the lowest energy. It grows as $j^{4/3}$ at large R-spin $j$ and
as $L^{2/3}$ at large transverse spin $L$ in the families we specify.
Here $L$ is the rank of a symmetric traceless tensor of $\Spin(5)$.
\item In Section~\ref{comb-ff-model} we consider one D0-brane
interacting with $N_f$ coincident D4-branes.
For flavor singlets, $j>1$ suffices for confinement at any
transverse spin. At $j=1$ we find infinitely many distinct
bound-state energies in the transverse scalar sector containing
the Coulomb scattering channel. At fixed $L$ the lowest singlet
energy grows as $\tfrac32 j^{4/3}$. For $N_f\ge2$, if we minimize
over flavor at fixed $L\ge N_f+1$, the power drops to $2/3$. In this unrestricted
problem the leading energy when both spins become large is
$3\,2^{-1/3}(jL)^{2/3}$, independently of their ratio.
\item In Section~\ref{sec:comb-bfss} we remove the D4-branes and
consider two D0-branes. The relative position supplies only one
orbital angular momentum plane. We ask for large angular momenta
in two independent planes and determine the leading energy, including
its coefficient, in a family of $\Spin(9)$ representations.
\item In Section~\ref{sec:pair-d4} we put the two D0-branes
in the presence of $N_f$ coincident D4-branes. For a single
D4-brane and large even R-spin $m$, with all other spins zero,
the breakup energy is asymptotic to $3(m/2)^{4/3}$. We construct
states with energy at most $3m^{4/3}/40^{1/3}+o(m^{4/3})$.
For each fixed $N_f\ge2$ we find binding by turning on both
transverse angular momentum and flavor charge as well as R-spin.
\end{enumerate}
We return in Section~\ref{sec:comb-discussion} to the question of
what protects a bound state whose energy lies in the continuum.

\section{One D0-brane and one D4-brane}
\label{sec:d1-system}

Consider a D0-brane interacting with a single D4-brane. We will
ignore the free hypermultiplet describing motion parallel to the
D4-brane. The remaining degrees of freedom consist of a vector
multiplet and a charged hypermultiplet. The five scalars $x^\mu$
of the vector multiplet describe the position of the D0-brane
transverse to the D4-brane. The four real scalars $q_j$ of the
hypermultiplet come from strings stretching between the two branes.

The classical potential is
\begin{equation}
 V(x,q)=\frac12|x|^2|q|^2+\frac18|q|^4 .
\end{equation}
There is a single branch of classical vacua, the Coulomb branch
$q=0$. At large separation $r=|x|$, the four $q_j$ behave as
harmonic oscillators of frequency $r$. Their zero point energy
$2r$ would confine the D0-brane were it not for the fermions.
Whether the fermions can cancel this energy depends on the
angular momentum of the state.

\subsection{The Hamiltonian and its symmetries}

We use the conventions of \cite{SethiStern2000} with the fermions
normalized as below. We set the masses and the Fayet--Iliopoulos
parameters to zero and use $\hbar=g=1$ and $p=-i\partial$.
We write $r=|x|$ and $y=|q|$. We denote the vector and hypermultiplet
fermions by $\lambda$ and $\psi$, respectively, and use the measure
$d^5x\,d^4q$.
The sixteen Hermitian fermions obey
\begin{equation}
 \{\lambda_a,\lambda_b\}=\{\psi_a,\psi_b\}=\delta_{ab},\qquad
 \{\lambda_a,\psi_b\}=0\quad (a,b=1,\ldots,8).
 \label{d1:car}
\end{equation}
We sum over both indices in a fermion bilinear, so that
$\psi A\psi=\sum_{ab}\psi_aA_{ab}\psi_b$ with no factor of $1/2$.
Appendix~\ref{sec:d1-conventions} gives our conventions for the
real symmetric gamma matrices $\gamma^\mu$, the quaternion matrices
$s^j$ and the fermion creation and annihilation operators.
Put $q^R=q_js^j$ and
$D(q)=\frac12q^Rs^2(q^R)^T$. The eight supercharges are
\begin{equation}
 Q_a=(\gamma^\mu\lambda)_ap_\mu+D(q)_{ab}\lambda_b
       +(s^j\psi)_ap_j+(\gamma^\mu s^js^2\psi)_ax^\mu q_j,
 \label{d1:charges}
\end{equation}
with $\mu=1,\ldots,5$ and $j=1,\ldots,4$ summed. The Hamiltonian is
\begin{equation}
 \begin{split}
 H={}&\tfrac12(p_x^2+p_q^2)+\tfrac12r^2y^2+\tfrac18y^4
                        +rM(\widehat x)+Y(q),\\
 M(\widehat x)={}&-\tfrac i2\psi\gamma(\widehat x)s^2\psi,\qquad
 Y(q)=-iq_j\lambda s^js^2\psi,\qquad \widehat x=x/r.
 \end{split}
 \label{d1:hamiltonian}
\end{equation}
Although $\widehat x$ is undefined at the origin, $rM(\widehat x)$
is linear in $x$ and vanishes there.

With $W_{jk}=q_jp_k-q_kp_j$, the generator of gauge transformations is
\begin{equation}
 G=W_{12}+W_{34}-\tfrac i2\psi s^2\psi=W_{12}+W_{34}+2-N_\psi.
 \label{d1:gauss}
\end{equation}
Here $N_\psi$ counts the occupied hypermultiplet fermion modes
in the basis of Appendix~\ref{sec:d1-conventions}.
The $2\pi$-periodic action of $G$ rotates both charged coordinate
planes and multiplies a fermionic state with $N_\psi=n$ by
$e^{i\theta(2-n)}$.

We denote the Hilbert space of gauge invariant states by $\Hphys$.
Quantizing the sixteen real fermions gives $2^8=256$ states, so a
wavefunction has 256 components, each a function of the nine bosonic
coordinates $(x,q)$. To integrate by parts without boundary terms we
first work with smooth wavefunctions of compact support. We write
\[
 \mathscr D=C_c^\infty(\RR^9;\CC^{256}),\qquad
 \physcore=\mathscr D\cap\Hphys
\]
for the space of these wavefunctions and its gauge invariant subspace,
respectively. Averaging over $\U(1)$ projects onto $\Hphys$ and
preserves smoothness and compact support. Since $\mathscr D$ is dense
in the full Hilbert space, $\physcore$ is dense in $\Hphys$.

Before imposing Gauss' law, the supersymmetry algebra on $\mathscr D$ is
\begin{equation}
 \{Q_a,Q_b\}=2\delta_{ab}H
                  +2\gamma^\mu_{ab}x^\mu G,\qquad [G,Q_a]=0.
 \label{d1:formal-algebra}
\end{equation}
On gauge invariant states the term proportional to $G$ in
\eqref{d1:formal-algebra} vanishes. For $u\in\physcore$ we therefore have
\begin{equation}
 h_0[u]\equiv\langle u,Hu\rangle
 =\frac18\sum_{a=1}^8\|Q_a u\|^2.
\end{equation}
Completing $\physcore$ in the energy norm $(\|u\|^2+h_0[u])^{1/2}$
gives the space $D(h)$ of finite-energy states. We denote the
extension of $h_0$ to this space by $h$. For a normalized state $u$,
$h[u]$ is simply the expectation value of the energy. We denote the
corresponding self-adjoint Hamiltonian by~$\HphysOp$.

Since we work in
Cartesian coordinates, the regularity conditions at $x=0$ and $q=0$
are already fixed.

Rotations transverse to the D4-brane give a $\Spin(5)$ symmetry.
Rotations along the D4-brane give
$\Spin(4)=\SU(2)_L\times\SU(2)_R$. The $\SU(2)_L$ factor acts
only on the free hypermultiplet we have removed. The generators
of $\Spin(5)$ and $\SU(2)_R$ on the remaining degrees of freedom are
\begin{align}
 T^{\mu\nu}&=x^\mu p_\nu-x^\nu p_\mu
 -\tfrac i4\gamma^{\mu\nu}_{ab}(\lambda_a\lambda_b+\psi_a\psi_b),\nonumber\\
 R_2&=W_{12}-W_{34}+\tfrac i2\lambda s^2\lambda,\nonumber\\
 R_3&=W_{13}+W_{24}+\tfrac i2\lambda s^3\lambda,\qquad
 R_4=W_{14}-W_{23}+\tfrac i2\lambda s^4\lambda,
 \label{d1:symmetry-generators}
\end{align}
where $\gamma^{\mu\nu}=[\gamma^\mu,\gamma^\nu]/2$ and
$J_R^i=-R_{i+1}/2$ for $i=1,2,3$. Thus $[J_R^i,J_R^j]=i\epsilon_{ijk}J_R^k$.
Both groups commute with $G$ and $H$. The supercharges transform
as a spinor of $\Spin(5)$ and a doublet of $\SU(2)_R$. The nontrivial
elements of the two centers act as
\begin{equation}
 Z_{\rm Spin}=P_F,\qquad Z_R=\mathcal I_qP_\lambda,\qquad
 e^{i\pi G}=\mathcal I_qP_\psi=Z_{\rm Spin}Z_R,
 \label{d1:centers}
\end{equation}
where $\mathcal I_q$ sends $q$ to $-q$ and $P_\lambda,P_\psi$ are
the two fermion parities, with $P_F=P_\lambda P_\psi$. The product
$Z_{\rm Spin}Z_R$ acts trivially on physical states, so these states
transform under $(\Spin(5)\times\SU(2)_R)/\mathbb Z_2$.

We label an irreducible representation by $((\ell_1,\ell_2),j)$,
where $(\ell_1,\ell_2)$ is the highest weight of $\Spin(5)$ in an
orthogonal basis and $j$ is the R-spin. Two representations play
a central role in our construction of bound states embedded in the
continuum. We denote them by
\begin{equation}
 s=((\tfrac12,\tfrac12),\tfrac32),\qquad t=((0,0),1).
 \label{d1:source-target}
\end{equation}
The first is a transverse spinor of R-spin $3/2$ and the second
a transverse scalar of R-spin $1$. We will use the supercharges
to construct bound states in $t$ from bound states in $s$.

Let $U(g)$ denote the action of $\mathcal G=\Spin(5)\times\SU(2)_R$
on $\Hphys$. For an irreducible representation $\rho$ with
character $\chi_\rho$, the corresponding projector is
\[
 P_\rho=\dim(\rho)\int_{\mathcal G}dg\,\chi_\rho(g)^*\,U(g),
\]
where the Haar measure is normalized to unit volume. This projector
retains every copy of $\rho$, so $P_s$ and $P_t$ select all states
with the respective quantum numbers in \eqref{d1:source-target}.
Rotations preserve
$\physcore$ and $h_0$, so both projectors commute with $\HphysOp$.
To approximate a finite-energy state in either sector, we first
approximate it in the energy norm by wavefunctions in $\physcore$
and then project them onto that sector.

\subsection{Confinement at R-spin greater than one}
\label{sec:d1-inputs}

How much R-spin can the separated branes carry? At fixed $x\ne0$,
the lowest eigenvalue of $rM(\widehat x)$ cancels the zero point
energy $2r$ of the bosonic oscillators. The resulting fast ground
state is gauge neutral and carries no R-spin. The hypermultiplet
fermions are R-singlets, while quantizing the eight vector multiplet
fermions gives
\[
 \mathcal F_\lambda=5V_0\oplus4V_{1/2}\oplus V_1,
\]
where $V_j$ denotes the spin-$j$ representation of $\SU(2)_R$.
The fermions can therefore carry at most one unit of R-spin.
Each bosonic oscillator quantum carries R-spin $1/2$. A state of
R-spin $j>1$ must consequently contain at least $2(j-1)$ oscillator
quanta, at an energy cost of at least $2(j-1)r$.

This argument suggests confinement. Can we make it precise without
relying on the Born--Oppenheimer approximation?

\begin{theorem}[Global confinement for $j>1$]
\label{d1:compact-source}
Let $H_j$ be the restriction of $\HphysOp$ to a nonempty sector of
R-spin $j>1$. Its spectrum consists entirely of isolated eigenvalues
of finite multiplicity, with no finite accumulation point. Equivalently,
$H_j$ has compact resolvent. Let $h_j$ denote the restriction of $h$
to this sector. With $C_*=3\,16^{1/3}$ we have
\begin{equation}
 \begin{split}
 h_j[u]+C_*\|u\|^2\geq{}&\tfrac12\|\nabla_xu\|^2
 +\frac{j-1}{4j}\bigl(\|\nabla_qu\|^2+\|ryu\|^2\bigr)\\
 &+(j-1)\|r^{1/2}u\|^2+\tfrac1{16}\|y^2u\|^2.
 \label{d1dom:coercivity}
 \end{split}
\end{equation}
\end{theorem}

\begin{proof}
Write
$H=\tfrac12p_x^2+H_{\rm osc}(r)+rM(\widehat x)+y^4/8+Y(q)$,
where $H_{\rm osc}(r)=(p_q^2+r^2y^2)/2$.
The skew matrix $\gamma(\widehat x)s^2$ has four unit skew blocks, so its four
commuting fermion bilinears give $-2\leq M(\widehat x)\leq2$.
The quaternion identity
$(q^Rs^2)(q^Rs^2)^T=y^2\one$ likewise writes $Y$ as eight Hermitian
bilinears of norm $y/2$, hence $\|Y(q)\|\leq4y$.
We only diagonalize the fermion bilinears at fixed $x,q$, so we
never differentiate a position-dependent fermion basis.

The Yukawa coupling $Y(q)$ mixes oscillator levels. However, the
spin counting above applies to each level separately since the
oscillator number operator $N_B$ commutes with $\SU(2)_R$ at fixed
$x\ne0$. At level $n_B$ the largest possible R-spin is
$1+n_B/2$, and imposing Gauss' law can only restrict the allowed
states further. Therefore on the entire spin-$j$ space
$H_{\rm osc}(r)=r(N_B+2)\geq2jr$. With
$\theta=(j-1)/(2j)$,
\[
 H_{\rm osc}+rM\geq\theta H_{\rm osc}+(j-1)r,
 \qquad y^4/8-4y\geq y^4/16-C_*.
\]
This proves \eqref{d1dom:coercivity} for smooth physical wavefunctions
of compact support projected onto R-spin $j$. To extend it to any
$u\in D(h_j)$, choose a sequence of such wavefunctions converging
to $u$ in the energy norm. Applying the bound to their differences
shows that the derivatives and the weighted wavefunctions on the
right converge in $L^2$. Their limits are the corresponding weak
derivatives and weighted functions of $u$.

Why does this bound imply confinement? For normalized states of
bounded energy, the probability of finding the system outside a
ball of radius $R$ goes uniformly to zero as $R$ grows. Indeed,
outside this ball
\[
 (j-1)|x|+|q|^4/16\geq\min\{(j-1)R/\sqrt2,R^4/64\}.
\]
On any fixed ball, the gradient bound and Rellich's theorem give
a subsequence converging in $L^2$ for all 256 components.\footnote{Rellich's
compactness theorem states that on a bounded ball, any sequence of
wavefunctions with uniformly bounded $L^2$ norms and kinetic energies
has a subsequence converging in $L^2$.}
Taking successively larger balls and using the probability bound
gives a subsequence converging on the whole space. This proves compactness
of the resolvent \cite[Theorem~6.6 and Lemma~7.21]{Teschl2014}.
\end{proof}

The spinor sector $s$ of \eqref{d1:source-target} therefore has a discrete spectrum. To use supersymmetry
we need to know what happens to a normalizable eigenfunction when we
act on it with a supercharge. Each $Q_a$ on $\physcore$ has a unique
self-adjoint extension $q_a$ on $\Hphys$, with $q_a^2=\HphysOp$. In particular
if $\HphysOp u=Eu$ then
\[
 q_a u\in D(\HphysOp),\qquad \HphysOp q_a u=E q_a u,\qquad
 \|q_a u\|^2=E\|u\|^2.
\]
We prove these operator statements in Appendix~\ref{sec:d1-domains-weyl}.
For $E>0$ each charge gives a nonzero state. We must still determine
which part of that state transforms as $t$.

\section{Bound states in a scattering channel}
\label{sec:d1-fine}

The supercharges transform as a spinor of $\Spin(5)$ and as a doublet
of $\SU(2)_R$. Since
\[
 \mathbf 4\otimes\mathbf 4=\mathbf 1\oplus\mathbf 5\oplus\mathbf{10},
 \qquad V_{3/2}\otimes V_{1/2}=V_1\oplus V_2,
\]
acting with a supercharge on a bound state in $s$ can produce a
component in $t$. We need to show that this component is nonzero.
There is a further subtlety.

At fixed $r,y$, the transverse scalar wavefunction of R-spin $1$
has 23 independent angular components for each of the three R-spin
projections $m_R=-1,0,1$. Nine of these components decouple from
the other fourteen. As we will show in Section~\ref{sec:d1-separated},
only the fourteen-dimensional block allows the strings stretching
between the branes to remain in their ground state at large
separation. To find bound states embedded in the continuum, we
therefore need to construct bound states in this block.

We label the two blocks in $s$ by $-$ and $+$. In $t$ we use $o$
and $c$ for the open and closed blocks, respectively. We will see
in Section~\ref{sec:d1-infinite} that the projected supercharges
$P_t Q_a P_s$ obey the selection rule
\[
 (s,-)\longrightarrow(t,o),\qquad (s,+)\longrightarrow(t,c).
\]

\begin{center}
\begin{tabular}{@{}llcl@{}}
\toprule
Type & Block & Multiplicity & Large separation \\
\midrule
$s$ & $-$ & 20 & Confined \\
    & $+$ & 20 & Confined \\
$t$ & $o$ & 14 & Scattering and bound states \\
    & $c$ & 9  & Confined \\
\bottomrule
\end{tabular}
\end{center}
We will first obtain this decomposition and identify the block containing
the fast ground state. We then compute one matrix element of a
supercharge. Its nonvanishing will suffice to prove the result for
infinitely many energies.

\subsection{Resolving the angular dependence}

Expand in harmonics of degrees $k$ and $l$ on the spheres in $x$
and $q$, respectively. Only finitely many harmonics occur at fixed
total spin since the fermions carry bounded spin. Coupling them to
the fermions and imposing Gauss' law gives $N_s=40$ copies of $s$
and $N_t=23$ copies of $t$. Each copy has dimension sixteen or
three, respectively. Appendix~\ref{sec:d1-angular} gives the counting
and an explicit basis construction.

Let $\alpha=s,t$ label the two symmetry sectors. In each sector
choose orthogonal highest weight functions $B_i^{(\alpha)}$ of
degrees $(k_i,l_i)$, with $i=0,\ldots,N_\alpha-1$. The overlap
matrix, also called the Gram matrix,
\[
 (G_\alpha)_{ij}=\int_{S^4\times S^3}
 \bigl(B_i^{(\alpha)}\bigr)^\dagger B_j^{(\alpha)}
 \,d\Omega_4\,d\Omega_3,
\]
is diagonal. Here we normalize the measure on each sphere to unit
volume. The radial coefficients have norm
\begin{equation}
 \|u\|^2=\int_0^\infty\!\int_0^\infty r^4y^3
                  u(r,y)^*G_\alpha u(r,y)\,dy\,dr.
 \label{d1:radial-measure}
\end{equation}
Four constant matrices contain all the angular dependence,
\[
 K_x=\diag[k_i(k_i+3)],\quad K_q=\diag[l_i(l_i+2)],\quad
 X_\alpha=G_\alpha^{-1}X_w,\quad Y_\alpha=G_\alpha^{-1}Y_w,
\]
where $X_w$ and $Y_w$ are the matrices of inner products of the
angular basis functions with $M(\widehat x)$ and $Y(\widehat q)$
inserted, respectively, and $\widehat q=q/y$. In this basis the
Hamiltonian restricted to the sector $\alpha$ is
\begin{equation}
 \begin{split}
 H_\alpha={}&-\tfrac12(\partial_r^2+4r^{-1}\partial_r
                   +\partial_y^2+3y^{-1}\partial_y)
        +\frac{K_x}{2r^2}+\frac{K_q}{2y^2}\\
        &+\tfrac12r^2y^2+\tfrac18y^4+rX_\alpha+yY_\alpha.
 \end{split}
 \label{d1:radial}
\end{equation}
We use the domain inherited from $\HphysOp$. Can we simultaneously
block diagonalize all four matrices? Since the four functions
$r^{-2},y^{-2},r,y$ are linearly independent, this is precisely
the question we need to answer for a constant angular projection.

In an orthonormal basis each matrix $B$ becomes
$\widehat B=G_\alpha^{1/2}BG_\alpha^{-1/2}$ and is Hermitian.
Solving the four commutation equations gives a two-dimensional space
in each case. Besides the identity we can choose a traceless
self-adjoint matrix with eigenvalues
\begin{equation}
 \sigma(T_s)=\{-1,1\},\qquad
 \sigma(T_t)=\{-18/23,28/23\}.
 \label{d1:commutant}
\end{equation}
Here and below, $\sigma(A)$ denotes the spectrum of $A$. For a
finite matrix this is just the set of its eigenvalues. For a
Hamiltonian the spectrum also includes any continuum of energies.
We fix the signs in Appendix~\ref{sec:d1-angular}. The projections are
\begin{equation}
 \begin{aligned}
 P_{s,-}&=(I-T_s)/2,&P_{s,+}&=(I+T_s)/2,\\
 P_{t,o}&=(28I/23-T_t)/2,&P_{t,c}&=(T_t+18I/23)/2.
 \end{aligned}
 \label{d1:fine-projections}
\end{equation}
Within each sector, these are complementary orthogonal projections
in the inner product defined by $G_\alpha$. They have ranks
$20,20,14,9$ and commute with all four matrices. No further splitting
is possible using constant matrices acting on the copies of each
representation. This leaves open the possibility of symmetries that
depend on the radii or act nonlocally.

\minorheading{Regularity at the origin}

Applying the same lowering operators to each normalized highest
weight state generates a basis for each copy of the representation
$V_\alpha$, with identical inner products in every copy. We can
therefore separate the spin states from the radial wavefunctions
by a unitary transformation
\begin{equation}
 \mathcal U_\alpha:P_\alpha\Hphys\longrightarrow
 V_\alpha\otimes L^2(r^4y^3drdy;\CC^{N_\alpha})
 \label{d1:carrier-unitary}
\end{equation}
where we use an orthonormal basis for the $N_\alpha$ copies.
The corresponding projector on the physical Hilbert space, taken
to vanish outside this symmetry sector, is
\begin{equation}
 \mathsf P_{\alpha,b}=
 \mathcal U_\alpha^{-1}(I_{V_\alpha}\otimes
             G_\alpha^{1/2}P_{\alpha,b}G_\alpha^{-1/2})
             \mathcal U_\alpha P_\alpha.
 \label{d1:physical-lift}
\end{equation}
These orthogonal projectors commute with the full connected symmetry
group. Every copy satisfies Gauss' law and the constraint on the
centers in \eqref{d1:centers}.

Why do these projections respect the boundary conditions? Since they
commute with $K_x$ and $K_q$, they only mix harmonics of the same
degrees $(k,l)$. The radial coefficient of such a harmonic in a
smooth Cartesian wavefunction has the form $r^ky^lF(r^2,y^2)$ with
$F$ smooth at both axes. Each projector takes linear combinations
of radial coefficients with the same powers of $r$ and $y$. The
resulting wavefunction is therefore still smooth in Cartesian
coordinates and has compact support if the original wavefunction
does. Thus the projections preserve $\physcore$ and commute with
$H$ there by \eqref{d1:radial}.

To extend this statement to the full operator domain, we need to
approximate both a wavefunction and the result of acting on it with
the Hamiltonian. By Theorem~\ref{d1:domains}, for every $u\in D(\HphysOp)$
there are $u_i\in\physcore$ with $u_i\to u$ and $Hu_i\to\HphysOp u$ in
$L^2$. Applying any of our projections $\mathsf P$ to both limits
and using the closedness of $\HphysOp$ gives
$\mathsf P u\in D(\HphysOp)$ and $\HphysOp\mathsf P u=\mathsf P\HphysOp u$.
Thus each block projector commutes with the resolvent and all
spectral projections of $\HphysOp$. A spectral projection onto an
energy interval retains only the components of the state with
energies in that interval. We can make this projection before or
after projecting onto the block.

Let $\mathcal H_{\alpha,b}=\mathsf P_{\alpha,b}\Hphys$ denote the
subspace of physical states in the block $(\alpha,b)$. Then
\begin{equation}
 \begin{aligned}
 D(H_{\alpha,b})&=D(\HphysOp)\cap\mathcal H_{\alpha,b},\\
 D(h_{\alpha,b})&=D(h)\cap\mathcal H_{\alpha,b}.
 \end{aligned}
 \label{d1:fine-domains}
\end{equation}
In each block the projected wavefunctions from $\physcore$ are
dense in $D(h_{\alpha,b})$ in the energy norm. Since
the Hamiltonian in the spinor sector has compact resolvent, so
does its restriction to either block. We denote the four restricted Hamiltonians by
$H_{s,-},H_{s,+},H_{t,o}$ and $H_{t,c}$.

\subsection{Which block contains the separated branes?}
\label{sec:d1-separated}

At fixed $r>0$ the complete radial $q$ oscillator at degree $l$ has
energies $r(2n+l+2)$, $n\ge0$. Here $n$ denotes the radial
oscillator index, not the number of D4-branes used later.
Recall that $X_t$ is the matrix representing $M(\widehat x)$ in
the sector $t$. Since $M(\widehat x)$ is independent of $q$, it
preserves the harmonic degree $l$ in $q$. The fast energies are
therefore
\begin{equation}
 r(2n+l+2+m),\qquad m\in\sigma(X_t|_l).
 \label{d1:fast-cost}
\end{equation}
Here $m$ runs over the eigenvalues of $X_t$ restricted to the
subspace of angular harmonics of degree $l$ in $q$.
For a given highest weight, the decomposition in Appendix~\ref{sec:d1-angular} gives a single zero-energy channel $(l,m,n)=(0,-2,0)$. Its angular vector is
$\omega_c=(-e_0+e_{12})/2$, of unit norm. The vectors obtained
by acting on $\omega_c$ with all products of the four angular matrices
span the entire fourteen-dimensional subspace selected by $P_{t,o}$.
There is one fast ground state for each of the three polarizations
of the R-spin triplet. In the basis of
Appendix~\ref{sec:d1-domains-weyl}, the normalized ground state of
the hypermultiplet fermions depends on the direction of separation
$\widehat x$ through
\[
 \omega(\widehat x)=(\eta+\widehat x^\mu e_\mu)/\sqrt2,\qquad
 M(\widehat x)\omega(\widehat x)=-2\omega(\widehat x).
\]

This is the state we will use to construct the scattering channel.
The distinction between the one-dimensional fast ground space for
each polarization and its fourteen-dimensional angular span is crucial.
The Yukawa interaction takes the state out of the first space while
preserving the second.

In the closed block the strings must be excited. From
\eqref{d1:fast-cost} and the spectrum in Appendix~\ref{sec:d1-angular},
the lowest fast energy in this block is $2r$, attained for $n=0$
and $(l,m)=(1,-1)$ or $(2,-2)$. The energy required to separate
the branes therefore grows linearly with $r$.

We also need a bound on the kinetic energy in the $q$ directions.
If we simply replace the fast Hamiltonian
$K=H_{\rm osc}+rM$ by its lower bound $2r$, we lose the $p_q^2$
term. We therefore apply this bound to three quarters of $K$.
In the remaining quarter we keep the oscillator and use $M\ge-2$.
This gives
\begin{equation}
 \begin{aligned}
 K&=\tfrac34 K+\tfrac14 H_{\rm osc}+\tfrac14 rM\\
  &\ge \tfrac32 r+\tfrac14 H_{\rm osc}-\tfrac12 r
   =\tfrac14 H_{\rm osc}+r.
 \end{aligned}
\end{equation}
For smooth physical wavefunctions of compact support projected onto
the closed block, the bounds $Y(q)\ge-4y$ and
$y^4/16-4y\ge-3\,16^{1/3}$ give
\begin{equation}
 \begin{split}
 h_{t,c}[u]+3\,16^{1/3}\|u\|^2\ge{}&
 \tfrac12\|\nabla_xu\|^2+\tfrac18\|\nabla_qu\|^2\\
 &+\int(\tfrac18r^2y^2+r+y^4/16)|u|^2\,dx\,dq.
 \end{split}
 \label{d1:closed-bound}
\end{equation}
We used the fast energy bound after integrating over the angles
at fixed $r$, keeping all the $x$ derivatives.

To see that \eqref{d1:closed-bound} holds for any finite-energy state
$u\in D(h_{t,c})$, choose a sequence of projected test functions
$u_n$ converging to $u$ in the energy norm. Applying
\eqref{d1:closed-bound} to $u_n-u_m$ shows that the derivatives
$\nabla_x u_n$, $\nabla_q u_n$ and the weighted wavefunctions
$ryu_n$, $r^{1/2}u_n$ and $y^2u_n$ all converge in $L^2$. We can
therefore take the limit on both sides of \eqref{d1:closed-bound}.

The gradient bound gives local compactness by Rellich's theorem,
and the growing potential $r+y^4/16$ keeps the probability at large
distances uniformly small for states of bounded energy. Thus
$H_{t,c}$ has compact resolvent.

It is worth emphasizing why we needed this argument. The absence
of the fast ground state suggests confinement since the energy
needed to excite the strings grows with the separation of the
branes. However, the Yukawa interaction mixes different oscillator
levels, and the oscillator wavefunctions themselves depend on the
separation. The bound \eqref{d1:closed-bound} establishes confinement
directly for the full Hamiltonian in the closed block without making
a Born--Oppenheimer approximation.

\subsection{Acting with a supercharge}
\label{sec:d1-infinite}

The complete projected differential expression, in the original columns, is
\begin{equation}
 \sqrt2\,P_tQ_aP_s=
 D_{r,a}\partial_r+D_{y,a}\partial_y+B_{r,a}/r+B_{y,a}/y+C_a r y+E_a y^2.
 \label{d1:six-term-charge}
\end{equation}
For an angular matrix element $M_w$ in our orthogonal bases
the coefficient acting on radial functions is $G_t^{-1}M_w$.
In particular, write $W_{5,D_r}=G_tD_{r,5}$. The factor of $\sqrt2$
in \eqref{d1:six-term-charge} will be removed when computing norms.
With $J_s=P_{s,+}-P_{s,-}$ and $J_t=P_{t,c}-P_{t,o}$, each of the six
matrices $M$ for each real charge satisfies $J_tM=MJ_s$. Thus, after
projection onto $t$, a supercharge can take a state in the $(s,-)$
block only into the open block $(t,o)$, and a state in the $(s,+)$
block only into the closed block $(t,c)$.

For the highest weight states of $s$ in our basis, only $Q_5$ and
$Q_6$ contribute to the projection onto $t$, with $P_tQ_6=-iP_tQ_5$.
Rotations mix the supercharges but commute with the block projectors
in \eqref{d1:physical-lift}. The same selection rule between blocks
therefore holds for every state in the multiplet.

In the explicit columns of Appendix~\ref{sec:d1-angular}, put
\begin{equation}
 c_\pm=(e_{16}\pm e_{17})/2,\qquad
 c_\pm^*G_sc_\pm=1/4,\qquad P_{s,\pm}c_\pm=c_\pm.
 \label{d1:source-witnesses}
\end{equation}
Both have $(k,l)=(1,1)$. Write $P_{t,-}=P_{t,o}$ and
$P_{t,+}=P_{t,c}$. The radial derivative coefficient obeys
\begin{equation}
 P_{t,\pm}G_t^{-1}W_{5,D_r}c_\pm=-\tfrac i8(e_1\pm e_2).
 \label{d1:derivative-witness}
\end{equation}

Choose a smooth function $f(r,y)$ supported in a small disk inside
the positive quadrant. At its center arrange that $f=0$,
$\partial_r f=1$ and $\partial_y f=0$. Apply the charge to $f c_-$,
using the highest weight angular functions. At the center only the
radial derivative in \eqref{d1:six-term-charge} survives. With the
physical normalization the squared angular norm of the projected
state there is $1/32$. It is consequently nonzero in a neighborhood.
Choosing disjoint disks produces arbitrarily many linearly independent
images under $\mathsf P_{t,o}q_5$.

To see what this implies for energy eigenstates, expand in an
orthonormal eigenbasis of $H_{s,-}$. For coefficients $a_i$ the
squared energy norm is $\sum_i(1+E_i)|a_i|^2$. The partial sums
converge in this norm, so their images under $\mathsf P_{t,o}q_5$
converge in the Hilbert space norm by
$\|\mathsf P_{t,o}q_5 u\|^2\le h[u]$. If only finitely many energies
contributed, the image would lie in a finite-dimensional space since
each eigenspace has finite multiplicity. This contradicts the disk
construction. The charge annihilates zero modes and preserves the
energy of every other eigenvector. Projection onto the open block
preserves that energy as well. The same argument with $c_+$ produces
a second infinite family, this time in the closed block.

\subsection{Scattering at the same energies}
\label{sec:wave-maps}

It remains to verify that the open block really does describe
scattering. An energy $E$ belongs to the \emph{essential spectrum}
if, for every $\epsilon>0$, there are infinitely many mutually
orthogonal states in which a measurement of the energy gives a
value in $(E-\epsilon,E+\epsilon)$ with probability one.

Consider a free particle of mass $m$ moving on a line. We can
construct a wave packet with momentum confined to an arbitrarily
small interval about $p$ and translate it arbitrarily far away
without changing its energy distribution. Within this interval
we can choose infinitely many disjoint momentum intervals, giving
mutually orthogonal packets. Thus every energy $E=p^2/2m$ belongs
to the essential spectrum. The spectrum is also \emph{absolutely
continuous}. For any normalized wave packet the probability of
measuring an energy in an interval $I$ takes the form
\[
 \int_I \rho(E)\,dE
\]
for some probability density $\rho(E)$.

Now consider a charged particle moving in a plane in a uniform
perpendicular magnetic field. Each Landau level belongs to the
essential spectrum because of its infinite degeneracy. Yet we can
choose a complete basis of normalizable energy eigenstates. The
spectrum has no absolutely continuous part.

In our case, constructing approximate energy eigenstates localized
arbitrarily far out along the Coulomb branch would establish that
their limiting energies belong to the essential spectrum. We want
to show that there are scattering states at every positive energy.
To do so we follow the time evolution of a wave packet for
arbitrarily long times.

Set $z=\sqrt r\,y$ and absorb the radial measure as in
\eqref{d1ac:unitary}. Write $\varphi$ for the normalized transverse
Gaussian times $\omega_c$. For a free radial packet $f$, the product
$\varphi f$ has two troublesome couplings to excited oscillators.
The Yukawa term is of order $r^{-1/2}f$ and differentiation of the
moving oscillator gives a term of order $r^{-1}f'$. Neither power
is integrable along an outgoing classical trajectory. Both excitations
cost $2r$. Dividing the unwanted terms by this excitation energy
suggests the corrected wavefunction:
\[
 \varphi f+r^{-3/2}a f+r^{-2}b f'.
\]
The two transverse functions are given in \eqref{d1ac:correctors}.
As a check, projecting directly on the ground state gives a potential
$3/r^2$. The first correction contributes $-2/r^2$, leaving $1/r^2$,
just the radial term for a free scalar in five dimensions.

Appendix~\ref{sec:d1-ac} bounds the full error, including the
components orthogonal to the ground state. For packets with momenta
bounded away from zero the error is integrable in time. We can
therefore associate to each free radial wave packet an incoming
and an outgoing scattering state in the open block. Both maps
preserve inner products and the energy distribution of the packet.

The scattering packets therefore have an absolutely continuous
energy distribution. By choosing the momentum distribution of the
free packet, we can restrict the energies of the scattering packet
to an arbitrarily small interval about any positive energy. Thus the
absolutely continuous spectrum $\sigma_{\rm ac}$ contains $(0,\infty)$.
It is closed, so it also contains the threshold $E=0$. Since the
Hamiltonian is nonnegative and the essential spectrum contains
$\sigma_{\rm ac}$, both spectra are $[0,\infty)$.

Let $\sigma_{\rm pp}$ denote the set of energies of normalizable
eigenstates. The sets $\sigma_{\rm pp}$ and $\sigma_{\rm ac}$ can overlap.
Combining the scattering argument with our construction of bound
states using a supercharge, we find infinitely many energies in
their intersection.

\begin{theorem}[Bound states in the continuum]
\label{d1:main-theorem}
The orthogonal projections in \eqref{d1:physical-lift} on the physical
Hilbert space commute with the full connected symmetry group and
with every spectral projection of $\HphysOp$.
The source restrictions and the rank-nine target $H_{t,c}$ have compact
resolvent. In the rank-fourteen target $H_{t,o}$,
\begin{equation}
 \sigma_{\rm ess}(H_{t,o})=\sigma_{\rm ac}(H_{t,o})=[0,\infty).
 \label{d1:main-spectrum}
\end{equation}
There are infinitely many \emph{distinct} positive energies $E_n\to\infty$
and source eigenvectors $e_n\in D(H_{s,-})$ such that
\begin{equation}
 \begin{gathered}
 H_{s,-}e_n=E_ne_n,\qquad
 0\ne v_n=\mathsf P_{t,o}q_5e_n\in D(H_{t,o}),\qquad
 H_{t,o}v_n=E_nv_n,\\
 E_n\in\sigma_{\rm pp}(H_{t,o})\cap\sigma_{\rm ac}(H_{t,o}).
 \end{gathered}
 \label{d1:main-eigenvalues}
\end{equation}
Here $q_5$ is the physical self-adjoint closure of the full fifth charge.
Separately, $H_{s,+}$ has infinitely many distinct positive energies with
nonzero $q_5$ images in $H_{t,c}$. These energies form an unbounded
\emph{discrete} family in the closed block.
\end{theorem}

The common block is irreducible with respect to constant angular
projections commuting with the radial Hamiltonian. This is a precise
restriction on what we have resolved. In particular, an operator
involving radial derivatives could distinguish states within the
block. Nothing in this result requires a nonzero transition amplitude
from a scattering state to a bound state.

\Needspace{9\baselineskip}
\section{How much energy does it cost to carry spin?}
\label{sec:d1-other}

We can store angular momentum either in the stretched strings or in
the motion of the D0-brane. The energy cost is very different in
these two cases. To compare them, let $e_R(j)$ and $e_S(L)$ denote
the lowest energies in the following two families of symmetry sectors,
\begin{equation}
 \begin{split}
 e_R(j)&=\min\sigma(\HphysOp|_{((0,0),j)}),\quad j\in\mathbb Z_{\ge2},\\
 e_S(L)&=\min\sigma(\HphysOp|_{((L,0),2)}),\quad L\in\mathbb Z_{\ge0}.
 \end{split}
 \label{d1:scaling-families}
\end{equation}

In the first case we vary the R-spin, keeping a transverse scalar.
In the second we keep R-spin two, the smallest integer spin for which
the confinement argument applies, and increase the rank of a symmetric
traceless tensor of $\Spin(5)$. By Theorem~\ref{d1:compact-source}, the
spectrum in each of these sectors is discrete. With
$C=\tfrac32\,2^{2/3}$, we find
\begin{equation}
 e_R(j)=\tfrac32j^{4/3}+O(j^{1/3}),\qquad
 e_S(L)=CL^{2/3}+O(L^{-1/3}).
 \label{d1:scaling-laws}
\end{equation}

\minorheading{Large R-spin}

The operator $-\Delta_{S^3}$ on the unit three-sphere in $q$ has eigenvalues
$\ell(\ell+2)$. A harmonic of degree $\ell$ supplies R-spin
$\ell/2$. Since the fermions can supply at most one unit of spin,
$\ell\ge 2(j-1)$. To leading order we must minimize
\begin{equation}
 \frac{2j^2}{y^2}+\frac{y^4}{8}.
\end{equation}
The minimum occurs at $y^2=2j^{2/3}$. At fixed $y$, $(p_x^2+r^2y^2)/2$
describes a five-dimensional harmonic oscillator of frequency $y$.
Its ground state localizes the D0-brane near $x=0$ with a width
of order $y^{-1/2}$ at an energy cost of $5y/2=O(j^{1/3})$, as in \eqref{d1:scaling-laws}.

\minorheading{Large transverse spin}

Now the state can lower its rotational energy by moving out along the
Coulomb branch. The R-spin forces two quanta of the charged oscillator
to be excited, at a cost of $2r$. The corresponding minimum is
\begin{equation}
 \min_{r>0}\left(\frac{L^2}{2r^2}+2r\right)
       =\frac32\,2^{2/3}L^{2/3}.
\end{equation}
The D0-brane is far away, at $r\simeq(L^2/2)^{1/3}$, even though
it is bound. In Appendix~\ref{sec:d1-scaling} we construct gauge
invariant trial states realizing both minima and bound the energy
from below on the entire representations. The latter step is
important since the Yukawa coupling mixes the oscillator levels.

\section{One D0-brane and several D4-branes}
\label{comb-ff-model}

Suppose we bring a second D4-brane up to the first. There is now a Higgs branch and the D0-brane
can become an instanton of arbitrarily large size. Angular
momentum along the D4-branes, which was so effective at confining a
single D0-brane, can be carried by motion on this new branch.
Once the R-spin exceeds one, there are two ways to prevent
escape. We can give the system
enough angular momentum transverse to the D4-branes. Alternatively,
we can require the state to be a flavor singlet. To see
why the second prescription works we will need to understand how
rotations act on the instanton and its fermion zero modes.

\subsection{The two branches}

For $n=N_f$ coincident D4-branes we have $n$ charged hypermultiplets
$q_\alpha\in\RR^4$ and one vector multiplet. Write $s=|q|$ so
$s^2=\sum_\alpha |q_\alpha|^2$. On the Higgs branch, $s$ is
proportional to the size of the instanton. In quaternionic matrix products the
symbol $s^2$ continues to denote the fixed matrix of
Appendix~\ref{sec:d1-conventions}. Introduce
\[
 I_\alpha=(q_{\alpha1}+iq_{\alpha2})/\sqrt2,\qquad
 J_\alpha=(q_{\alpha3}-iq_{\alpha4})/\sqrt2,
\]
so that gauge acts as $(I,J)\mapsto(e^{i\theta}I,e^{-i\theta}J)$.
The single auxiliary triplet of the vector multiplet couples to the
sum of the matter moment maps \cite{BD1996,BV1999}. Consequently
\begin{align}
 \mu_R&=\sum_\alpha(|I_\alpha|^2-|J_\alpha|^2),&
 \mu_C&=\sum_\alpha I_\alpha J_\alpha,\nonumber\\
 \boldsymbol\mu&=(\mu_R,2\operatorname{Im}\mu_C,
                          2\operatorname{Re}\mu_C),&
 U_4&=\tfrac12|\boldsymbol\mu|^2.\label{comb-ff-quartic}
\end{align}
For $n=1$, $U_4=s^4/8$. For $n\ge2$ there are nonzero flat rays. For example,
$I=(t,0,\ldots)$ and $J=(0,t,0,\ldots)^T$ give
$\boldsymbol\mu=0$ and $s^2=4|t|^2$. A radial $s^4/8$ or a sum of
separate-flavor quartics would therefore define a different operator.

Use the real gamma/quaternion frame of Appendix~\ref{sec:d1-conventions},
with $s^1=I$. The canonical anticommutation relations (CAR) are
$\{\lambda_a,\lambda_b\}=\delta_{ab}$,
$\{\psi_{\alpha a},\psi_{\beta b}\}=\delta_{\alpha\beta}\delta_{ab}$,
$\{\lambda_a,\psi_{\alpha b}\}=0$. The fermion Fock space is
$\mathcal F_n=\CC^{2^{4(n+1)}}$. For $q_\alpha^R=\sum_jq_{\alpha j}s^j$
and $D_\alpha=q_\alpha^Rs^2(q_\alpha^R)^T/2$, the charges are
\begin{equation}
 Q_a^{(n)}=(\gamma^\mu\lambda)_ap_\mu+
 (\textstyle\sum_\alpha D_\alpha\lambda)_a+
 \sum_\alpha\bigl[(s^j\psi_\alpha)_ap_{\alpha j}
 +(\gamma^\mu s^js^2\psi_\alpha)_ax^\mu q_{\alpha j}\bigr].
 \label{comb-ff-charges}
\end{equation}
As before, we sum over both indices in each fermion bilinear.
The Hamiltonian and the generator of gauge transformations are
\begin{align}
 S_n&=-\tfrac12(\Delta_x+\Delta_q)+\tfrac12r^2s^2+U_4+rM+Y,
 \label{comb-ff-H}\\
 M&=-\tfrac i2\sum_\alpha\psi_\alpha\gamma(\widehat x)s^2\psi_\alpha,
 &Y&=-i\sum_{\alpha,j}q_{\alpha j}\lambda s^js^2\psi_\alpha,
 \nonumber\\
 G_n&=\sum_\alpha(W_{\alpha12}+W_{\alpha34})+2n-N_\psi,
 &W_{\alpha ij}&=-i(q_{\alpha i}\partial_{\alpha j}
                      -q_{\alpha j}\partial_{\alpha i}).
 \label{comb-ff-gauss}
\end{align}
We denote the kinetic energies in the $x$ and $q$ directions by
\[
 T_x=-\tfrac12\Delta_x,\qquad T_q=-\tfrac12\Delta_q,
\]
respectively.
As for a single D4-brane, $rM$ is linear in $x$ and vanishes at
the origin. Here $N_\psi$ counts the occupied fermion modes of all
$n$ hypermultiplets. Normal ordering the charged fermions gives
the constant $2n$ in $G_n$. We set $g=\hbar=1$ and take the Fayet--Iliopoulos
parameter and all flavor masses to vanish.

\minorheading{Gauss' law and flavor symmetry}

Write $\boldsymbol\mu=\sum_\alpha\boldsymbol\mu_\alpha$, where
$\boldsymbol\mu_\alpha$ is the contribution of the $\alpha$-th hypermultiplet.
Applying the one-flavor identity $DD^T=|\boldsymbol\mu|^2I_8$ to
$D_\alpha+D_\beta$ and keeping the cross terms gives
\[
 D_\alpha D_\beta^T+D_\beta D_\alpha^T
 =2(\boldsymbol\mu_\alpha\cdot\boldsymbol\mu_\beta)I_8.
\]
The fermions of distinct hypermultiplets anticommute. It is their
coupling to the same vector multiplet that gives the cross terms
in \eqref{comb-ff-quartic}. No third flavor label can occur in a quadratic
anticommutator. Thus
\begin{equation}
 \{Q_a^{(n)},Q_b^{(n)}\}=2\delta_{ab}S_n+
 2\gamma^\mu_{ab}x^\mu G_n,\qquad [G_n,Q_a^{(n)}]=0,
 \qquad S_n=\tfrac18\sum_a(Q_a^{(n)})^2.
 \label{comb-ff-algebra}
\end{equation}
The last equality holds before gauge reduction because
$\operatorname{tr}\gamma^\mu=0$.

The physical Hilbert space $\mathcal H_{n,\mathrm{phys}}$ consists
of the wavefunctions in $L^2(\RR^{5+4n};\mathcal F_n)$ invariant
under $e^{itG_n}$. We again start with smooth physical wavefunctions
of compact support. For $u$ in this space $\mathscr C_n$ we have
\[
 \langle u,S_nu\rangle=\tfrac18\sum_a\|Q_a^{(n)}u\|^2.
\]
As in Section~\ref{sec:d1-system}, we complete $\mathscr C_n$ in
the energy norm. We denote the extension of this quadratic form by
$h_n$ and the corresponding self-adjoint Hamiltonian by $H_n$. Each physical supercharge
squares to $H_n$. The proof in Appendix~\ref{sec:d1-domains-weyl}
applies unchanged since the momentum dependent part of each charge
still squares to $|p|^2 I/2$, the matrix potential is locally bounded
and \eqref{comb-ff-algebra} gives positivity before imposing Gauss' law.

The compact $\Spin(5)\times\SU(2)_R$ actions rotate the charges
orthogonally. There is also a flavor symmetry.
If $F\in U(n)$ acts on the classical columns $I,J^\dagger,v^\dagger$
by $\overline F$, its wavefunction lift is
\begin{equation}
 U_F(F)=(\det F)^2 U_b(F)\Gamma(\overline F),\qquad
 (U_b(F)u)(q)=u(L_F^{-1}q).
 \label{comb-ff-flavor-lift}
\end{equation}
Here $L_F$ is the rotation of the real bosonic coordinates.
The operator $\Gamma(\overline F)$ implements the flavor rotation
on the fermion Fock space by acting with $\overline F$ on each
occupied one-particle state. Inverse conjugation gives the field
transformation above.
The determinant character supplies the normal-ordering shift.
For $F=e^{it}I_n$, this lift is $e^{itG_n}$. On $\SU(n)$ the determinant
character is one, and its center equals a gauge unitary on physical
states, also for odd $n$. Hence physical flavor types have zero
$n$-ality. $\SU(1)$ is trivial. The other centers satisfy
\[
 Z_{\Spin}Z_R=e^{i\pi G_n}.
\]
A $\Spin(5)$ tensor of type $(L,0)$ therefore requires integer
R-spin $j$. We denote the physical sector with these spins and
arbitrary flavor quantum numbers by $\mathcal H_{n;L,j}$. The
projector onto this sector commutes with $H_n$ and preserves
$\mathscr C_n$, since averaging over rotations preserves smoothness
and compact support. The space of finite-energy states and the
domain of the Hamiltonian in this sector are therefore
\begin{equation}
 D(h_{n;L,j})=D(H_n^{1/2})\cap\mathcal H_{n;L,j},\qquad
 D(H_{n;L,j})=D(H_n)\cap\mathcal H_{n;L,j}.
 \label{comb-ff-domains}
\end{equation}

\subsection{Confinement on both branches}

An R-spin $j>1$ forces excitations at large $r$ just as before.
At large $s$ it is $x$ that becomes a fast oscillator of frequency
$s$. If we allow arbitrary flavor representations we can use
transverse spin $L$ to keep this oscillator
excited even after we allow the fermions to carry as much spin as
possible. The following sufficient range allows for every flavor
representation.

\begin{theorem}[Finite-flavor confinement]
\label{comb-nf-compact}
Fix a finite number $n\ge2$ of D4-branes. For integers $j\ge2$ and
$L\ge n+1$, the sector $\mathcal H_{n;L,j}$ is infinite dimensional
and there are constants $c>0,C<\infty$ such that
\[
 h_{n;L,j}[u]+C\|u\|^2\ge c\langle u,(r+s)u\rangle.
\]
The Hamiltonian $H_{n;L,j}$ has compact resolvent. Its eigenvalues
are nonnegative, have finite multiplicity in this sector and tend to
infinity. There are therefore infinitely many distinct positive
energies. The lowest energy could still be zero. For $n=1$ the rank-one quartic argument also gives
compactness for every integer $L\ge0$ at $j\ge2$.
\end{theorem}

\minorheading{The Coulomb branch}

With $A=[q_1^Rs^2\ \cdots\ q_n^Rs^2]$,
quaternion orthogonality gives $AA^T=s^2I_8$. The eight combinations
$\widetilde\psi_a=s^{-1}\sum_{\alpha,b}A_{a,\alpha b}\psi_{\alpha b}$
obey normalized CAR. The commuting bilinears
$-i\lambda_a\widetilde\psi_a$ have eigenvalues $\pm1/2$, so
\begin{equation}
 \|Y(q)\|=4s,\qquad M\ge-2n.
 \label{comb-ff-floors}
\end{equation}
Every sign combination occurs in the active sixteen-real-fermion
Clifford factor. Remaining fermions are spectators. No coordinate
derivative is changed in this pointwise calculation.

Set $a=j-1>0$. The $N$ quanta of the $q$ oscillators can carry
at most $N/2$ units of R-spin, and the $\lambda$ fermions can carry
at most one. At fixed $x$ the $q$ oscillators therefore have energy
at least $2(n+a)r$ in the spin-$j$ sector. For
$0<\theta<a/(n+a)$ and $c_R=2a-2\theta(n+a)>0$, on $r\ge R>0$
\begin{equation}
 h_n[u]\ge\tfrac12\|\nabla_xu\|^2+
 \tfrac\theta2\|\nabla_qu\|^2+
 \langle u,(c_Rr-8/(\theta r^2))u\rangle.
 \label{comb-ff-coulomb-exterior}
\end{equation}
This follows by retaining $\theta$ of the oscillator and completing
$\theta r^2s^2/2-4s$. All fast levels are retained.

\minorheading{The Higgs branch}

At this end we need to keep track of the spin carried by the fermions. In dimension notation for $\Spin(5)$ the $\lambda$
factor is $(\mathbf5,0)\oplus(\mathbf4,1/2)\oplus(\mathbf1,1)$. Each hyper factor is
$3\cdot1\oplus2\cdot4\oplus5$. The unconstrained first Spin weight
ceiling is $n+1$. More sharply, the active complex modes
$c_a=(\lambda_a+i\widetilde\psi_a)/\sqrt2$ transform as $4\oplus4$,
with $Y/s=4-N_c$, where $N_c$ counts the occupied modes.
Each mode contributes at most $1/2$ to the first $\Spin(5)$ weight.
Since the filled state is a singlet, we can count either particles or
holes. For $m=|4-N_c|$ the first weight is therefore at most
$\tfrac12\min(N_c,8-N_c)=\tfrac12(4-m)$.
The $n-1$ spectator factors each contribute at most one, giving a
total upper bound of $n+1-m/2$. In total type $(L,0)$ the
$x$ harmonic degree therefore satisfies
\[
 k\ge\max(0,L-n-1+m/2).
\]
For $0<b,\delta<1$, complete the mass using
$r^2s^2/2-2nr\ge(1-b)r^2s^2/2-2n^2/(bs^2)$.
The remaining five-dimensional $x$ oscillator has bottom
$\omega(k+5/2)s$, $\omega=\sqrt{(1-\delta)(1-b)}$.
Adding the Yukawa eigenvalue gives the lower comparison
$\omega[\max(0,L-n-1+m/2)+5/2]-m$, decreasing on $0\le m\le4$.
Thus, with $D=\max(0,L-n+1)+5/2$ and $\nu=\omega D-4$,
on $s\ge S>0$,
\begin{equation}
 h_n[u]\ge\tfrac\delta2\|\nabla_xu\|^2+
 \tfrac12\|\nabla_qu\|^2+
 \langle u,(\nu s-2n^2/(bs^2))u\rangle.
 \label{comb-ff-higgs-exterior}
\end{equation}
When $L\ge n+1$, $D\ge9/2$. Choosing
$b=\delta=(1-4/D)/2$ gives $\nu=D/2-2>0$.
The Yukawa decomposition is used only on the $x$-oscillator algebraic
term at fixed $q$. $T_q$ remains in its original Cartesian form.
No derivative of a moving fermion basis is omitted. This gives a sufficient condition on $L$.

\minorheading{Physical states and the global estimate}

To exhibit a state obeying Gauss' law, proceed as follows. The harmonic polynomial
$p_1=(q_{11}-iq_{12})(q_{13}+iq_{14})$ is orbital R-highest weight one.
Its two linear gradients are null and mutually orthogonal, so every
$p_1^a$ is harmonic. Let $\xi$ be the $\lambda$ Spin-scalar R-triplet
highest vector and
$\eta_\alpha=(v_{\alpha1}v_{\alpha2}+v_{\alpha3}v_{\alpha4})
|0\rangle/\sqrt2$ the hyper Spin scalar of occupation two.
For any degree-$L$ solid $x$ harmonic $h_L$,
\[
 f(r^2)g(s^2)h_L(x)p_1(q)^a\xi
 \bigotimes_\alpha\eta_\alpha
\]
is a nonzero exact-type compact physical test when the nonzero smooth
radial factors have positive-radius support. Occupation $2n$ cancels
the fermionic Gauss constant. The orbital gauge charge is zero.
The R highest weight is $a+1=j$, Spin type is $(L,0)$, and the centers
hold. Disjoint radial supports prove infinite dimensionality. This
construction does not require a flavor singlet.

To combine the two estimates we use smooth radial cutoffs with
$\chi_0^2+\chi_1^2=\rho_0^2+\rho_1^2=1$, constant near the respective
origins, with $\chi_1$ supported in $r\ge R$ and $\rho_1$ in $s\ge S$.
Localizing the wavefunction with $\zeta_{ab}=\chi_a(r)\rho_b(s)$
costs extra kinetic energy. We subtract this energy using the IMS
localization identity
\[
 h_n[u]=\sum_{a,b}h_n[\zeta_{ab}u]
 -\tfrac12\int\sum_{a,b}|\nabla\zeta_{ab}|^2|u|^2.
\]
Where both $r$ and $s$ are large, we average
\eqref{comb-ff-coulomb-exterior} and \eqref{comb-ff-higgs-exterior}.
Where only one is large we use the corresponding bound, since the
other radius is bounded there. In the remaining compact region we
use $h_n\ge0$. Each inverse square term is bounded in the region
where we use it. This gives the desired global bound, including
when both radii grow without limit.

Each cutoff has bounded first derivatives, so its commutator with
each supercharge is bounded. Multiplication by the cutoff is thus
continuous in the energy norm.

\Needspace{6\baselineskip}
We approximate a finite-energy state
by projected test functions in this norm and use Fatou's lemma to
extend the bound to the limiting state.\footnote{\label{fn:fatou}%
If $f_k\ge0$ and $f_k\to f$ almost everywhere, Fatou's lemma gives
$\int f\le\liminf_k\int f_k$. Here $f_k$ is the weighted probability
density. Convergence in $L^2$ lets us choose a subsequence of
wavefunctions converging almost everywhere.}
For normalized states of bounded energy the
probability of finding $r+s>T$ is then $O(T^{-1})$. On any fixed
ball, localization and the local bound on the matrix potential give
a bound on the gradient. As in Theorem~\ref{d1:compact-source},
Rellich's theorem and the probability estimate give compact resolvent.

\subsection{How much spin can a flavor singlet carry away?}
\label{sec:singlet-confinement}

For $n=2$ the answer is particularly easy to see. Arrange the
hypermultiplets in a matrix $Z=(I,\overline J)$. On the Higgs branch
\begin{equation}
 x=0,\qquad Z^\dagger Z=\frac{s^2}{4}I_2.
 \label{eq:singlet-frame}
\end{equation}
Thus $2Z/s$ is a unitary matrix. A right rotation by $\SU(2)_R$
can be undone by a left rotation of the two flavors. For $n>2$
the two columns simply pick out a two-plane in $\CC^n$. We can
still undo the rotation within this plane. In particular a
flavor-singlet function of the bosons on the Higgs branch carries
no R-spin. What changes when we include the fermions?

\begin{theorem}[Confinement of flavor singlets]
\label{thm:singlet-compact}
For any fixed finite $n\ge1$ the restriction of $H_n$ to flavor
singlets of R-spin $j>1$ has compact resolvent. This holds in every
transverse $\Spin(5)$ representation that occurs.
\end{theorem}

The Coulomb estimate \eqref{comb-ff-coulomb-exterior} already
applies for $j>1$, including $j=3/2$. For $n=1$ there is no other
end. For $n\ge2$ consider a point of \eqref{eq:singlet-frame} at
$s=S$. The three gradients of the moment map are orthogonal and
have length $S$, as follows by differentiating
\eqref{comb-ff-quartic} at the frame with $Z_{11}=Z_{22}=S/2$
and all other entries zero. Together with the five $x$ directions
this gives eight normal oscillators of frequency $S$. Their zero
point energy $4S$ cancels the lowest eigenvalue of $Y$ in
\eqref{comb-ff-floors}. Exciting any of these oscillators or
changing any of the eight fermion occupations costs at least $S$.

Gauss' law and flavor invariance together require invariance under
the full left $U(n)$ of \eqref{comb-ff-flavor-lift}. This group
acts transitively on the frames at fixed $S$. A singlet section of
the normal ground space is therefore determined by its value at
the chosen frame. The R-spin of this value is measured by the
diagonal $\SU(2)$ consisting of a right rotation and its compensating
left rotation. The other factor in the stabilizer is $U(n-2)$.

The first two hypermultiplets supply sixteen real fermions. Under
$\Spin(5)$ and the diagonal $\SU(2)$ their complexification is
two copies of $(\mathbf4,\mathbf2)$, from the creators and
annihilators. Both factors are pseudoreal, so their tensor product
is real. The Yukawa coupling pairs one real copy with $\lambda$.
The ground state of these paired fermions is a line and hence a
singlet of both semisimple groups. Quantizing the remaining eight
real fermions gives precisely the same spins as quantizing $\lambda$,
\begin{equation}
 (\mathbf5,0)\oplus(\mathbf4,\tfrac12)\oplus(\mathbf1,1).
 \label{eq:singlet-light}
\end{equation}
Here the second entry denotes spin. For example, the four creation
operators of weight $1/2$ give multiplicities $1,4,6,4,1$ at
weights $-1,-1/2,0,1/2,1$. The other $n-2$ flavors are inert under
the diagonal $\SU(2)$. Imposing the remaining $U(n-2)$ constraint
cannot increase the largest spin.

We conclude that a flavor singlet of spin $j>1$ has no component
in the normal ground space. In
Appendix~\ref{sec:singlet-tube} we show that the resulting gap
of order $S$ survives away from the exact Higgs branch. This
proves Theorem~\ref{thm:singlet-compact}. In particular, we can
confine a spinor of R-spin $3/2$ without using large transverse
angular momentum. At spin one the scalar triplet in
\eqref{eq:singlet-light} survives even the $U(n-2)$ projection.
We check this in the same appendix.

\subsection{Embedded eigenvalues for any number of D4-branes}
\label{sec:singlet-embedded}

We can now repeat the experiment of Section~\ref{sec:d1-fine}.
Start with a flavor-singlet spinor of R-spin $3/2$ and act with
a supercharge. Does the transverse scalar of R-spin one have a
component in the channel describing a separated D0-brane? There
is a useful way of answering this question without decomposing
the entire angular Hamiltonian. We start with the separated
branes and compute a matrix element in the reverse direction.

\minorheading{The channel containing the separated branes}

The lowest eigenvalue $-2n$ of $M$ is obtained by filling the two
negative modes of each hypermultiplet. Denote the normalized state
by $\Omega_n(\widehat x)=\prod_\alpha\omega_\alpha(\widehat x)$, where
$\omega_\alpha$ is the one-flavor state of
\eqref{d1scale:mass-section}. The resulting wavefunction is a transverse scalar.
The filled modes have flavor character $(\det\overline F)^2$,
which cancels the determinant in \eqref{comb-ff-flavor-lift}.
Let $\xi$ be the highest member of the $\lambda$ triplet. The
angular wavefunction of interest is
\[
 w=\xi\Omega_n(\widehat x),
\]
constant on the $q$ sphere. We normalize both angular measures to
one. In the scalar, spin-one, flavor-singlet highest weight space
there is just one such vector up to scale. Indeed the ground state of $M$ in the
hypermultiplet fermion space is unique, the triplet must come from
$\lambda$, and the
remaining scalar function on the $x$ sphere must be constant.

Consider the smallest closed angular subspace containing $w$ for
which both the subspace and its orthogonal complement are invariant
under the five operators
\begin{equation}
 -\Delta_{S^4},\qquad -\Delta_{S^{4n-1}},\qquad
 M,\qquad Y/s,\qquad U_4/s^4 .
 \label{eq:singlet-coefficients}
\end{equation}
Equivalently, the projector onto this subspace must commute with
every spectral projection of each operator. We construct the subspace
by applying products of these projections to $w$ and taking all linear
combinations and their limits. Restore the whole triplet
and both radial variables and denote the resulting projection by
$\Pi_n$. For $n=1$ this gives the fourteen-dimensional angular
block per polarization. For general $n$ we need no dimension count.
Any angular projection commuting with the coefficients preserves
the intersection of the constant $q$ harmonic with the ground
space of $M$. Since this intersection is a line in the highest weight
space, the projection either keeps or kills $w$, and hence the
entire space it generates. This proves minimality among constant
angular projections on the multiplicity space.

\begin{theorem}[Embedded flavor singlets]
\label{thm:singlet-embedded}
For each fixed finite $n\ge1$, $\Pi_n$ commutes with every
spectral projection of $H_n$. In the block selected by $\Pi_n$
the absolutely continuous spectrum is $[0,\infty)$ and
there are infinitely many distinct positive eigenvalues tending
to infinity. All these bound states are transverse scalars of
R-spin one and are flavor singlets.
\end{theorem}

The domain argument and the construction of the Coulomb wave
operators are given in Appendix~\ref{sec:singlet-scattering}.
The important point is that both corrections to the asymptotic
Gaussian in Section~\ref{sec:wave-maps} stay in the space
generated by $w$. We turn to the eigenvalues.

\minorheading{A matrix element independent of the number of flavors}

Choose a complex linear combination $Q_c$ of \eqref{comb-ff-charges}
of highest R-weight $1/2$, with coefficient row $c$. Apart from
$-i$, its coefficient of $\partial_s$ is
\begin{equation}
 D_c=\sum_{\alpha,l}\widehat q_{\alpha l}\,c\,s^l\psi_\alpha,
 \qquad \widehat q=q/s .
 \label{eq:singlet-symbol}
\end{equation}
Since $s$ is invariant, $D_c$ transforms like the charge.
Consequently $D_cw$, if nonzero, is a flavor-singlet spinor of
R-spin $3/2$. The highest weight choice excludes spin $1/2$.

To compute its norm, average first over $\widehat q$. This sets the
two flavor and quaternion indices equal in the squared norm and
gives a factor $1/(4n)$. In the filled state the two-point function
of each $\psi_\alpha$ has symmetric part $I_8/2$ by the CAR.
Its antisymmetric part is proportional to $\gamma(\widehat x)s^2$
by the mass projection. The four quaternion conjugations of an
imaginary quaternion sum to zero. Since $\gamma(\widehat x)$ commutes
with them, the antisymmetric part drops out and
\begin{equation}
 \|D_cw\|^2
 =\frac1{4n}\sum_{\alpha,l}\|c\,s^l\psi_\alpha w\|^2
 =\frac{|c|^2}{2}.
 \label{eq:singlet-norm}
\end{equation}
This also proves that the required spinor sector occurs.

Now apply $\Pi_n Q_{\bar c}$ to $f(r,s)D_cw$. Take $f$ smooth
with compact support away from both axes. At an interior point
choose $f=\partial_r f=0$ and $\partial_s f=1$. The component
along $w$ there is $-i\langle w,D_c^\dagger D_cw\rangle$.
It survives the projection since $\Pi_n w=w$ on the angles.
Disjoint radial supports give infinitely many independent images.

By Theorem~\ref{thm:singlet-compact} the spinor sector has compact
resolvent. Finite sums of its eigenvectors are dense in the energy
norm. The projected charge is continuous in this norm since each
real supercharge squares to $H_n$. Finitely many contributing energies would
therefore give a finite-dimensional image. Each real charge
preserves energy and kills zero modes, and $\Pi_n$ commutes with
the Hamiltonian. Thus infinitely many distinct positive energies
of the confined spinor occur in the very block carrying the
Coulomb continuum. As for one D4-brane, this argument concerns
spectral support and makes no assumption about transition rates.

\subsection{Large spin with unrestricted flavor}

The leading energy when both spins are large can be understood by
setting the moment map to zero. The remaining terms we would like
to minimize are
\begin{equation}
 \mathcal E(r,s)=\frac{L^2}{2r^2}+\frac{2j^2}{s^2}
                         +\frac12r^2s^2 .
 \label{eq:two-spins}
\end{equation}
Their product is independent of $r$ and $s$, and we can make all
three equal. This gives the energy $3\,2^{-1/3}(jL)^{2/3}$. Can we
ignore the cost of localizing a wavefunction near the zero of the
moment map? The answer depends on how we take the limit.

\begin{theorem}[Finite-flavor large-charge laws]
\label{comb-nf-scaling}
Let $E_n(L,j)=\min\sigma(H_{n;L,j})$ in the compact sectors of
Theorem~\ref{comb-nf-compact}. For fixed $n$ and fixed integer $j\ge2$,
\[
 E_n(L,j)=\tfrac32[2(j-1)]^{2/3}L^{2/3}
                +O_{n,j}(L^{-1/3}).
\]
For $n\ge2$ and fixed $L\ge n+1$,
$E_n(L,j)=\Theta_{n,L}(j^{2/3})$. For fixed $n\ge2$ and
$Q=\min(j,L)\to\infty$,
\begin{equation}
 E_n(L,j)=3\,2^{-1/3}(jL)^{2/3}[1+o(1)],
 \label{comb-ff-joint-law}
\end{equation}
uniformly over all charge ratios. The minimum is over all allowed flavor representations.
Here $\Theta$ means upper and lower bounds by positive multiples,
with $n,L$ fixed.
\end{theorem}

At fixed $j$, the leading energy and the error estimate also hold
if we restrict to flavor singlets. The trial state in
Appendix~\ref{comb-higgs-appendix} uses a power of the complex
moment map. At fixed $L$ and large $j$ we will see that imposing
the singlet condition changes even the power of $j$.

Near the Higgs branch the energy of localizing normal to the branch
is of order $s$. At the minimum of \eqref{eq:two-spins} its ratio to
the leading energy is of order $1/L$. For fixed $L$ this leaves the
coefficient of $j^{2/3}$ undetermined. The change of exponent from
the one-brane result in \eqref{d1:scaling-laws} has a simple origin.
We can now take $s$ large without paying a quartic energy.

There is a second subtlety even when both spins diverge. At the
minimum, $s=2^{2/3}j^{2/3}L^{-1/3}$. For example, $L=j^3$ would
take a wavefunction localized near a smooth part of the Higgs branch
right into the small instanton region. In Appendix~\ref{comb-higgs-appendix}
we use a charged oscillator state on the Coulomb branch in this regime.
The two trial states together give a uniform upper bound. The lower
bound applies to the full wavefunction at all ratios of the spins.

\subsection{The energy cost of fixing flavor}
\label{sec:singlet-energy}

For a flavor singlet, increasing the size of an instanton does
little good if we want it to carry a large R-spin. On the Higgs
branch the rotation can be undone entirely. Close to the branch
only a small part of the rotation is independent of flavor. The
corresponding moment of inertia tends to zero at fixed size. How far should we
move away from the Higgs branch to minimize the energy?

\begin{theorem}[Large R-spin at fixed transverse spin]
\label{thm:singlet-energy}
Write $E_{n,\one}(L,j)$ for the lowest energy of a flavor singlet
of transverse type $(L,0)$ and R-spin $j$. For every fixed finite
$n\ge1$ and integer $L\ge0$, as $j$ tends to infinity through
integers,
\begin{equation}
 E_{n,\one}(L,j)=\tfrac32 j^{4/3}+O_{n,L}(j^{1/3}).
 \label{eq:singlet-law}
\end{equation}
\end{theorem}

Let $a\ge b$ be the singular values of $Z$, with $b=0$ for
$n=1$. We have $s^2=2(a^2+b^2)$. Introduce
\begin{equation}
 d=\frac{a^2-b^2}{a^2+b^2},\qquad e=\frac{2ab}{a^2+b^2},
 \qquad d^2+e^2=1,\qquad U_4=\frac{s^4d^2}{8}.
 \label{eq:singlet-shape}
\end{equation}
Equal singular values give the Higgs branch at $x=0$. At the
other extreme $d=1$ we recover the quartic of a single flavor.

For $n\ge2$ choose singular vectors so that the two occupied rows
of $Z$ form the diagonal matrix $\diag(a,b)$. Denote the orbital
right rotations by $R_i^{\rm orb}$ and the left rotations of these rows by
$F_i$. Choose opposite signs for the two rotations so that their
tangent vectors are $Zi\sigma_i/2$ and $-i\sigma_i Z/2$ on this
matrix. In the metric $2\operatorname{Re}\Tr(dZ^\dagger dZ)$
both have length $s/2$. For example, for $i=1$ the two off-diagonal
entries are proportional to $(a,b)$ and $-(b,a)$, respectively.
Their inner product is $-ab=-es^2/4$. The same holds for $i=2$,
while $R_3^{\rm orb}=-F_3$. Thus
\[
 R_1^{\rm orb}+eF_1,\qquad R_2^{\rm orb}+eF_2
\]
are orthogonal vectors of length $sd/2$. Both are orthogonal to
the gauge rotation. We need no assumption on the orbital gauge
charge.

On a singlet the left orbital generators act as minus the left
fermion generators. The four doublets of creation operators on
the two rows can carry at most spin two. Hence the norm of the
triple of left derivatives is bounded by $\sqrt6$ times the norm
of the state. For the right fermions the analogous bound is
$\sqrt2$. At fixed singular values integrate over the orbit.
The triple of total right generators has norm $\sqrt{j(j+1)}$
on a unit vector of spin $j$. Subtract the right fermion action
and add $(eF_1,eF_2,F_3)$ to the orbital triple. Its last entry
now vanishes. The triangle inequality followed by Bessel's
inequality for the two orthogonal directions gives the kinetic energy bound
\begin{equation}
 T_q\ \ge\ \frac{2A^2}{s^2d^2},\qquad
 A=\bigl(\sqrt{j(j+1)}-\sqrt2-\sqrt6\bigr)_+ .
 \label{eq:singlet-barrier}
\end{equation}
Here $x_+=\max\{x,0\}$ denotes the positive part of $x$.
This is a centrifugal barrier with effective moment of inertia
$s^2d^2/4$. For $n\ge2$ this inertia vanishes as $d\to0$ at fixed
$s$, forcing flavor singlets of sufficiently large R-spin away
from the Higgs branch.

The change of axes acts on the derivatives already taken. We
never differentiate singular vectors. For $n\ge2$ it suffices to
integrate on the full-measure set $a>b>0$. For $n=1$ the three
right generators alone give the bound with $d=1$.

Completing the square in $r$ costs at most $2n^2/s^2$. Set
$B=(A^2-n^2)^{1/2}$ for $j$ large. Since $d\le1$, the energy
is bounded below by the infimum of
\[
 \frac{2B^2}{s^2d^2}+\frac{s^4d^2}{8}-4s.
\]
The first two terms sum to at least $Bs$. We can therefore absorb
the last term by giving up a fraction $4/B$ of this sum. Before
this loss the minimum at fixed $d$ is
\begin{equation}
 s^6=\frac{8B^2}{d^4},\qquad
 E_{\min}(d)=\tfrac32 B^{4/3}d^{-2/3}.
 \label{eq:singlet-minimum}
\end{equation}
The preferred shape has $d=1$, as far from equal singular values
as possible. Since $B=j+O_n(1)$ this gives the desired lower
bound. Notice that \eqref{eq:singlet-barrier} alone would tell
us nothing about confinement at spin $3/2$.

For the upper bound take the angular part of
\[
 (2\overline{\mu_C})^{j-1}\,\xi\Omega_n(\widehat x)\,Z_L(\widehat x),
\]
where $Z_L$ is a spherical harmonic of degree $L$. The polynomial
is gauge and flavor invariant and has highest R-weight $j-1$.
Each term in $2\overline{\mu_C}$ is a product of two orthogonal
null linear forms on a separate flavor, so the polynomial and
all its powers are harmonic. The degree $2j-2$ gives the angular
energy $(2j-2)(2j+4n-4)/(2s^2)$. With $d^2\le1$ the leading
terms are bounded above by $2j^2/s^2+s^4/8$ up to $O_n(j/s^2)$.

Absorb the radial measures and take two normalized smooth
profiles of width $j^{-1/6}$. Center one at $s=\sqrt2 j^{1/3}$
and support the other in $j^{-1/6}<r<2j^{-1/6}$.
The leading expression is stationary at this value of $s$,
with curvature of order $j^{2/3}$. Its variation and the radial
kinetic energies are $O(j^{1/3})$. The $x$ angular energy,
including derivatives of $\Omega_n$, the radial measure terms,
$r^2s^2$ and both fermion couplings cost at most
$O_{n,L}(j^{1/3})$. This proves \eqref{eq:singlet-law}.

For $n\ge2$ and fixed $L\ge n+1$ we can compare directly with
Theorem~\ref{comb-nf-scaling}. The trial states with energy of order
$j^{2/3}$ use motion along the Higgs branch to carry their spin.
Imposing flavor invariance removes precisely this possibility.

\section{Two D0-branes}
\label{sec:comb-bfss}

We can ask a version of the same question with sixteen supercharges.
In the quantum mechanics of two D0-branes there is no preferred
splitting of space into directions parallel and transverse to a
D4-brane. What takes the place of R-spin?

At large separation the orbital angular momentum of the two particles
in the center of mass frame is a simple bivector $x\wedge p$. A
rotation puts it in a single plane. This places no bound on the first
weight of $\Spin(9)$, but it puts a severe restriction on the second.
The fermions can relax the restriction by a finite amount. To carry
a sufficiently large second weight we have to excite the strings
between the D0-branes.

The continuum in this quantum mechanics goes back to the work of
de Wit, L\"uscher and Nicolai \cite{dWLN}. At the bottom of this
continuum there is a unique supersymmetric bound state
\cite{SethiSternRedux,YiThreshold,SethiSternInvariance}.
Recently, remarkably accurate approximations to the wavefunction of
this bound state have been obtained in~\cite{MichelScheinpflugYin,SZ}.
The spectrum of this model is particularly interesting in light of
the BFSS conjecture~\cite{BFSS1996}.

Our question is how the \emph{lowest} energy varies as we increase
the spin. The power of the spin can already be anticipated from
classical rotating brane solutions \cite{Savvidy}. To determine the
coefficient we need to minimize over all configurations obeying Gauss'
law and to show that the quantum states approach this minimum.

\subsection{The relative Hamiltonian}

We remove the center of mass coordinates of
the $\U(2)$ theory. In the remaining $\SU(2)$ theory we use
$\hbar=g=1$, ordinary matrix trace and
$T_a=\sigma_a/\sqrt2$, $[T_a,T_b]=if_{abc}T_c$ with
$f_{abc}=\sqrt2\epsilon_{abc}$. The coordinates and fermions are
\begin{equation}
 x=(x_i^a)\in\RR^{27},\quad
 \{\theta_\alpha^a,\theta_\beta^b\}=\delta_{ab}\delta_{\alpha\beta},
 \quad \mathcal F_{\rm B}=\CC^{2^{24}},
 \label{comb:b-car}
\end{equation}
where $i=1,\ldots,9$, $a=1,2,3$ and $\alpha=1,\ldots,16$.
Choose real symmetric $16\times16$ Clifford matrices $\gamma^i$,
$\{\gamma^i,\gamma^j\}=2\delta_{ij}$, and
$\gamma^{ij}=[\gamma^i,\gamma^j]/2$.
The Hamiltonian is
\begin{align}
 S_{\rm B}&=-\tfrac12\Delta+V_4+B,
 &V_4&=\sum_{a<b}|x^a\wedge x^b|^2,
 \label{comb:b-ham}\\
 B&=\tfrac i2f_{abc}x_i^a\gamma^i_{\beta\gamma}
                \theta_\beta^b\theta_\gamma^c,
 &\|B(x)\|&\le8\sqrt6 R,
 \qquad R^2=\sum_a|x^a|^2.\nonumber
\end{align}
For $X_i=x_i^aT_a$, $V_4=-\frac14\sum_{ij}\Tr[X_i,X_j]^2$.
The ordered $i,j$ sum and the trace convention fix its coefficient.
The bound on $B$ follows by diagonalizing $\gamma(x^a)$ for each color. The sixteen commuting bilinears have norm $1/2$, giving
$8\sqrt2\sum_a|x^a|\le8\sqrt6R$.

The exact Gauss and spatial generators are
\begin{align}
 G_a&=f_{abc}x_i^bp_{ic}-\tfrac i2 f_{abc}
                      \theta_\beta^b\theta_\beta^c,
 \label{comb:b-gauss}\\
 \mathcal J_{ij}&=x_i^ap_{ja}-x_j^ap_{ia}
                  -\tfrac i4\theta_\alpha^a
                             \gamma^{ij}_{\alpha\beta}\theta_\beta^a.
 \label{comb:b-spin}
\end{align}
They integrate to commuting SU(2) and Spin(9) actions, described in
Appendix~\ref{sec:comb-bfss-domains}. We denote the Hilbert space
of gauge invariant states and its dense subspace of smooth
wavefunctions of compact support by
\begin{equation}
 \mathcal H_{\rm B}=[L^2(\RR^{27};\mathcal F_{\rm B})]^{\SU(2)},
 \qquad\mathscr C_{\rm B}=[C_c^\infty(\RR^{27};\mathcal F_{\rm B})]^{\SU(2)}.
 \label{comb:b-physical}
\end{equation}
For $u\in\mathscr C_{\rm B}$ the sixteen supercharges give
\[
 \langle u,S_{\rm B}u\rangle=\tfrac1{16}\sum_{\alpha=1}^{16}
                                     \|Q_\alpha u\|^2.
\]
As in Section~\ref{sec:d1-system}, we complete $\mathscr C_{\rm B}$
in the energy norm to include all states of finite energy. We write
$h_{\rm B}[u]$ for the resulting quadratic form. For a normalized
state $u$, $h_{\rm B}[u]$ is the expectation value of the energy.
We denote by $H^{\rm B}$ the self-adjoint Hamiltonian that generates
time evolution on $\mathcal H_{\rm B}$. It acts as $S_{\rm B}$ on
$\mathscr C_{\rm B}$. In Appendix~\ref{sec:comb-bfss-domains} we show
that this extension is unique and that $H^{\rm B}$ is the square of
each physical supercharge. Projecting onto a $\Spin(9)$ representation
commutes with $H^{\rm B}$ and preserves $\mathscr C_{\rm B}$. Thus
the projected test functions approximate every finite-energy state
in this sector in the energy norm. For $u\in D(H^{\rm B})$ in the
same sector we can choose the approximations to converge in the graph norm
$(\|u\|^2+\|H^{\rm B}u\|^2)^{1/2}$.
We use the Cartesian measure and impose Gauss' law throughout.

The zero set of $V_4$ consists exactly of color vectors spanning at most one
spatial line. At a nonzero point a color rotation gives $(0,0,u)$. The
residual Weyl transformation identifies $u$ and $-u$. Thus the relative
moduli space is $\RR^9/\mathbb Z_2$. No trace coordinate is included.

We denote the restriction to an irreducible type of orthogonal
highest weight $\lambda=(\lambda_1,\lambda_2,\lambda_3,\lambda_4)$
by $H^{\rm B}_\lambda$, including all its copies.

\begin{theorem}[Positive-energy two-D0 bound states]
\label{comb:bfss-main}
Every nonempty physical Spin(9) sector with
$\lambda_2>2$ has compact resolvent. For $\lambda_2\ge120$ there
is no supersymmetric ground state in this sector. The physical sectors with
\begin{equation}
 \lambda(k)=(2k+6,2k,0,0),\qquad k\ge60,
 \label{comb:bfss-family}
\end{equation}
are nonempty and infinite-dimensional. Their lowest energies
are strictly positive and satisfy
\begin{equation}
 E_k=\min\sigma(H^{\rm B}_{\lambda(k)})
       =3\,2^{2/3}k^{4/3}+o(k^{4/3}).
 \label{comb:bfss-law}
\end{equation}
Equivalently, with $L=2k$, the leading
energy is $3\,2^{-2/3}L^{4/3}$.
\end{theorem}

The uniqueness of the supersymmetric ground state implies that it
is a $\Spin(9)$ singlet. Consequently, every nonempty sector with
$\lambda_2>2$ has strictly positive lowest energy. For
$\lambda_2\ge120$ we will establish positivity directly from a
uniform energy bound, independently of the uniqueness result.
The bound $\lambda_2>2$ follows directly from the light degrees of
freedom at large separation.

\subsection{The second weight and the continuum}

Consider the $\Spin(8)$ subgroup of $\Spin(9)$ that leaves a
spatial unit vector fixed. In the decomposition of an irreducible
$\Spin(9)$ representation of highest weight $\lambda$, each allowed
$\Spin(8)$ representation occurs once. Its highest weight $\nu$
satisfies
\begin{equation}
 \lambda_1\ge\nu_1\ge\lambda_2\ge\nu_2\ge\lambda_3
     \ge\nu_3\ge\lambda_4\ge|\nu_4|.
 \label{comb:b-branch}
\end{equation}
Both integral and half-integral lattices are included. A character proof is given in
Appendix~\ref{sec:comb-bfss-domains}.

Take $n$ along the separation. In the ground state of the stretched
strings there are only sixteen real light fermions. For a rotation in
one plane they form eight pairs, each contributing $\pm1/4$.
Consequently $\nu_1\le 2$. Since \eqref{comb:b-branch} requires
$\lambda_2\le\nu_1$, any state with $\lambda_2>2$ must excite the
strings stretching between the two D0-branes. The energy of these
excitations grows with the separation. Let us show how this leads
to compactness.

\minorheading{A neighborhood of the commuting matrices}

Write the $3\times9$ matrix of positions near the rank-one locus as
\[
 x=r e n^T+E z N^T,\qquad |z|<\kappa r,\qquad 0<\kappa<1/4 .
\]
Here $r$ is the largest singular value, $e,n$ are unit vectors in
color and physical space and $E,N$ are orthonormal frames for their
orthogonal complements. The normal coordinate $z$ is a real
$2\times8$ matrix. Using $u=E^Tde$, $v=N^Tdn$ and
$Dz=dz+E^TdE\,z-zN^TdN$ we obtain by differentiation
\[
 |dx|^2=dr^2+|Dz|^2+|ru-zv|^2+|rv-z^Tu|^2.
\]
The last two terms give a positive angular kinetic form in the dual
frame, including its mixed derivatives. We can drop that entire
form in a lower bound. The Jacobian is
$r^{10}d$, with $d=\det(1-zz^T/r^2)$, from the determinant of the
map $(u,v)\mapsto(ru-zv,rv-z^Tu)$. The simultaneous change of sign of
$e,n$ counts each point twice. We can also drop the radial kinetic
form. At fixed $r,e,n$, multiplication by $d^{1/2}$ converts the
remaining normal measure to Lebesgue measure up to a constant.
It adds $\Delta_z\log d/4+|\nabla_z\log d|^2/8=O(r^{-2})$ to the
normal kinetic operator.

The quartic potential is $r^2|z|^2+|z_1\wedge z_2|^2$, where
$z_1,z_2$ are the rows of $z$. Keep the first term and the Yukawa
coupling at $z=0$. This gives
\[
 H_f=-\tfrac12\Delta_z+r^2|z|^2+B(r e n^T).
\]
The sixteen oscillators have frequency $\omega=\sqrt2 r$.
Pairing the two normal colors of the fermions gives sixteen complex
modes. Diagonalizing $\gamma(n)$ gives eight signs of each kind,
so filling the eight negative modes cancels $8\omega$. The filled
determinant is neutral under the residual color rotation, since its
charge is the occupation number minus eight up to sign. It is a
scalar under $\Spin(8)$ since the stabilizer acts on a line and
has no nontrivial character. The remaining fermions are just the
sixteen along $e$ counted above. A single bosonic or fermionic
excitation has color charge $+1$ or $-1$. The neutral excited space
therefore costs at least $2\omega$.

On smooth physical states localized inside the cone, extend the
normal wavefunction by zero. Projection onto the fast ground state
commutes with the stabilizer and the cutoff can be chosen invariant.
By \eqref{comb:b-branch} this projection vanishes for $\lambda_2>2$.
The identification under simultaneous sign reversal can only further
restrict the states. The remaining Yukawa term is bounded in norm by
$C|z|$. For any fixed small $\epsilon>0$,
\[
 C|z|\le \epsilon r^2|z|^2+C_\epsilon r^{-2},\qquad
 r^2|z|^2\le H_f+8\omega
\]
as forms. The gap thus leaves a positive multiple of $r$ at infinity.

Outside a smaller cone the quartic is bounded below by $c R^4$ by
homogeneity and compactness of the unit sphere away from the commuting
locus. A smooth invariant quadratic partition of unity on the sphere,
cut off near the origin, has bounded localization error. Combining the
two estimates gives $h_{\rm B}[u]+C\|u\|^2\ge c'\langle u,Ru\rangle$
first for projected test functions and then, by approximation in the
energy norm, for all states of finite energy in this sector. Localizing to a
ball bounds the local $H^1$ norm since the matrix potential is bounded
there and the complementary form is nonnegative. The first moment
bound controls the tails, proving compactness by Rellich's theorem.

\subsection{An estimate uniform in the spin}

We now give a second argument which keeps part of the kinetic energy
and tracks the growth with $\lambda_2$.
A rotation in one plane acts on the fermions as a sum of
twenty-four commuting bilinears, each with eigenvalues $\pm1/4$.
The generator therefore has eigenvalues $6-N/2$, where $N$ counts
the negative signs. The first weight under the stabilizer is at
most six even if we allow the entire fermion Fock space.

Fix a color $a$ and $u=x^a\ne0$. Write the other vectors as
$x^b=t_b\widehat u+z_b$, $z_b\in u^\perp\simeq\RR^8$, with
$r=|u|$. At fixed $(u,t)$, rotations in the $\Spin(8)$ subgroup
that fixes $u$ act on the $z_b$ and the fermions. Restricting a
smooth wavefunction to this slice commutes with these rotations.
Thus only the $\Spin(8)$ representations in the decomposition of
the original $\Spin(9)$ representation can occur. We do this first
for smooth wavefunctions since a general $L^2$ wavefunction need
not have a well-defined restriction to the slice.

Using $V_4\ge r^2|z|^2$ and part of the kinetic energy, we obtain
the oscillator
\begin{equation}
 A_r=-\tfrac14\Delta_z+r^2|z|^2,
 \quad \sigma(A_r)=\{r(m+8):m\ge0\}.
 \label{comb:b-oscillator}
\end{equation}
Its full level-$m$ representation is
$\operatorname{Sym}^m(\CC^8\oplus\CC^8)$, with first weight at most $m$.
Including the fermions increases this bound to $m+6$.
Thus all levels with $m<\lambda_2-6$ are absent and
$A_r\ge r(\lambda_2+2)$ on slices when $\lambda_2\ge6$.
Integrating over $u,t$ gives the bound for projected physical
test functions.

The oscillator Hamiltonian uses only half of the kinetic energy in
the $z$ directions. We can therefore retain at least half of the
total kinetic energy in our lower bound. Writing
$T=\frac12\|\nabla u\|^2$ for the total kinetic energy, we have
$\frac12T+\langle V_4\rangle\ge(\lambda_2+2)\langle|x^a|\rangle$
for each color $a$. We average the three inequalities and use
$\sum_a|x^a|\ge R$. Adding the remaining half of $T$ and the
Yukawa term $B$ gives
\begin{equation}
 h_{\rm B}[u]\ge\tfrac14\|\nabla u\|^2+
       \left(\frac{\lambda_2+2}{3}-8\sqrt6\right)\langle R\rangle
 \ge\tfrac14\|\nabla u\|^2+\frac{\lambda_2}{6}\langle R\rangle
 \quad(\lambda_2\ge120).
 \label{comb:b-coercive}
\end{equation}
Take a sequence of projected test functions converging in the energy
norm. Applying \eqref{comb:b-coercive} to their differences shows
that both $\nabla u$ and $R^{1/2}u$ converge in $L^2$, so the
inequality extends to all states of finite energy in this sector.
We can also take the limit of the quartic and Yukawa terms
separately. Indeed, on test functions
$\langle V_4\rangle\le h_{\rm B}[u]+8\sqrt6\langle R\rangle$,
so $\sqrt{V_4}u$ converges in $L^2$ by the same argument. For the
Yukawa term we have
$|\langle u,Bv\rangle|\le8\sqrt6\|R^{1/2}u\|\|R^{1/2}v\|$.

For normalized states of bounded energy, the probability of finding
$R>A$ is bounded by $6h_{\rm B}[u]/(\lambda_2 A)$. Together with
the gradient bound, this gives compact resolvent by the same
argument as in Theorem~\ref{d1:compact-source}.
A vector in the kernel would have $\langle R\rangle=0$ by
\eqref{comb:b-coercive}, forcing it to vanish.

\subsection{A family with two large angular momenta}

In a real $\gamma^{12}$ pair frame set
$c_{as}=(\theta^a_{p_s}+i\theta^a_{q_s})/\sqrt2$, $s=1,\ldots,8$.
The common annihilator vacuum $v$, of unit norm, is the unique maximal
$\mathcal J_{12}^F=6-N/2$ line. Its other Cartan weights vanish by
$\Tr(\gamma^{12}\gamma^{ij})=0$ for $(ij)=(34),(56),(78)$.
Every positive root kills it. Roots involving the first coordinate exceed
the ceiling, and others change weight on its unique top line. Thus its
highest weight is $(6,0,0,0)$. SU(2) preserves the line and has no
nontrivial continuous one-dimensional character, so $v$ is gauge invariant.
Both spatial center and residual color Weyl act by $+1$.

Set $\zeta_a=x_1^a+ix_2^a$, $\eta_a=x_3^a+ix_4^a$ and
\begin{equation}
 P=\sum_{a<b}(\zeta_a\eta_b-\zeta_b\eta_a)^2
   =(\zeta\cdot\zeta)(\eta\cdot\eta)-(\zeta\cdot\eta)^2.
 \label{comb:b-polynomial}
\end{equation}
The products are bilinear. This nonzero polynomial is exactly color
invariant. Its bidegree is $(2,2)$. The first simple spatial raising
derivation replaces $\eta$ by $\zeta$ in every determinant, giving zero,
and the others differentiate absent variables. Explicitly the simple
derivations in $z_{ma}=x_{2m-1}^a+ix_{2m}^a$, $t_a=x_9^a$ are
\[
 \sum_a(z_{ma}\partial_{z_{m+1,a}}-\bar z_{m+1,a}\partial_{\bar z_{ma}})
 \ (m=1,2,3),\qquad
 \sum_a(z_{4a}\partial_{t_a}-2t_a\partial_{\bar z_{4a}}).
\]
Consequently $P^k$ is a highest polynomial of weight $(2k,2k,0,0)$,
harmonic of degree $4k$ in 27 real variables. Multiplying $P^kv$ by
a smooth radial function of compact support gives a normalizable
physical state with highest weight \eqref{comb:bfss-family}.
Choosing radial functions with disjoint supports gives infinitely
many orthogonal states in this sector.

Orbital degree-$\ell$ spherical harmonics lie in
$\operatorname{Sym}^\ell(3\CC^9)$ and have first weight at most $\ell$.
The fermion ceiling implies $\ell\ge2k$ throughout this total sector.
Thus for any finite-energy state $u$ in this sector,
\begin{equation}
 \|\nabla u\|^2\ge(2k)(2k+25)\langle R^{-2}\rangle
                 \ge4k^2\langle R^{-2}\rangle.
 \label{comb:b-angular}
\end{equation}
Using only the unspent gradient in \eqref{comb:b-coercive} gives the coarse
bound $E_k\ge\min_R(k^2/R^2+kR/3)=(3/4)^{1/3}k^{4/3}$.

\subsection{The leading coefficient}

To sharpen the bound, we set $x=k^{1/3}y$ and divide the Hamiltonian
by $k^{4/3}$. In these variables the Hamiltonian takes the form
\[
 -\frac{1}{2k^2}\Delta_y+V_4(y)+\frac{1}{k}B(y).
\]
Thus $1/k$ plays the role of $\hbar$ in the orbital motion.
In a highest weight state the two large angular momenta, divided
by $k$, both approach 2. The remaining components
tend to zero in mean square by the quadratic
Casimir identity. Similarly the color angular momenta tend to zero
by Gauss' law.

Let $s_1\ge s_2\ge s_3$ be the squared singular values of $y$.
A single row in a singular frame can account for at most one of
the two rotation planes. Minimizing the kinetic energy with the
color constraint gives
\[
 T+V_4\ \ge\ \frac{2}{s_1}+\frac{2}{s_2}+s_1s_2
 \ \ge\ 3\,2^{2/3}.
\]
Two orthogonal rotations with $s_1=s_2=2^{1/3}$ and $s_3=0$ attain
the minimum. Remarkably, the polynomial \eqref{comb:b-polynomial}
already selects the required shape. On the unit sphere $|P|$ is at
most $1/4$ and all its maxima have squared singular values
$(1/2,1/2,0)$. The angular probability proportional to $|P|^{2k}$
concentrates on this set. To reproduce the classical minimum we need
only localize the radial wavefunction near $R=2^{2/3}k^{1/3}$.

Appendix~\ref{sec:comb-bfss-coeff} makes both steps precise.
For the lower bound the important question is whether a sequence of
states of bounded rescaled energy could lose probability down the
commuting valley. Equation~\eqref{comb:b-coercive} controls the
rescaled first moment as well as the kinetic energy. The limiting
phase space measure therefore has mass one, and the classical lower
bound applies to the entire state. This proves \eqref{comb:bfss-law}.

\section{Two D0-branes in the presence of D4-branes}
\label{sec:pair-d4}

Suppose we bind a D0-brane to a D4-brane and give the bound state
a large R-spin. We can make a second copy and move it as far away
as we like along the D4-brane. Neither D0-brane need leave the
D4-brane. In particular, the energy required to separate the two
D0-branes stays finite at any fixed R-spin.

There is a simple estimate for the cost of this process. To give
the pair R-spin $m$, put spin $s$ on one D0-brane and $m-s$ on
the other. To leading order, we should minimize
\begin{equation}
 \frac32\left(s^{4/3}+(m-s)^{4/3}\right).
 \label{pair:split}
\end{equation}
We save energy by sharing the spin equally. But can we do better
by bringing the D0-branes together? The strings connecting them
then become light. They can carry R-spin, and they couple to the
same auxiliary fields as the strings connecting the D0-branes
to the D4-brane. The cross term in the potential will be important.

\subsection{Binding and breakup}

We remove the free center of mass multiplet along the D4-branes.
The relative position along the D4-branes remains dynamical.
Write $n=N_f$ and label a representation of
$\Spin(5)\times\SU(2)_L\times\SU(2)_R\times\SU(n)$ by
\[
 \tau=((L_1,L_2);j_L,j_R;\Lambda).
\]
The first two entries are orthogonal weights. We omit $\Lambda$
for $n=1$. Let $H_\tau$ denote the physical Hamiltonian restricted
to all copies of the representation $\tau$. We denote the bottom of
its spectrum by $E_\tau$ and the bottom of its essential spectrum
by $\Sigma_\tau$. Physically,
$\Sigma_\tau$ is the threshold for escape to infinity with the
quantum numbers $\tau$. For example, the two D0-branes can
separate from each other or move away from the D4-branes together.

\begin{theorem}\label{thm:pair-d4}
For each fixed $n=N_f\ge1$ there are
infinitely many representations with
\[
                  0<E_\tau<\Sigma_\tau .
\]
For one D4-brane take $\tau_m=((0,0);0,m)$ with $m$ even. Then
\begin{equation}
 \limsup_{m\to\infty}\frac{E_{\tau_m}}{m^{4/3}}\le
 \frac{3}{40^{1/3}},\qquad
 \lim_{m\to\infty}\frac{\Sigma_{\tau_m}}{m^{4/3}}
 =\frac{3}{2^{4/3}} .
 \label{pair:one}
\end{equation}
For $n\ge2$ let $\theta$ be the highest root of $\SU(n)$ and take
\begin{equation}
 \tau_k=\big((2k+1,2k);0,(3+\delta)k;
                  ((1+\delta)k+4)\theta\big).
 \label{pair:rays}
\end{equation}
Here $\delta=0$ or $1/1000$ and $k$ runs over positive integers
with $\delta k$ integral. The bounds are
\begin{align}
 \limsup_{k\to\infty}\frac{E_{\tau_k}}{k^{4/3}}
 &\le\begin{cases}
 9.382792 & \delta=0,\\
 9.384762 & \delta=1/1000 ,
 \end{cases}\nonumber\\
 \liminf_{k\to\infty}\frac{\Sigma_{\tau_k}}{k^{4/3}}
 &\ge \frac32\left(16+8\delta+\frac1{40}\right)^{2/3}.
 \label{pair:many}
\end{align}
\end{theorem}

The two coefficients in \eqref{pair:one} are approximately
$0.8772$ and $1.1906$. The second is precisely the minimum we
anticipated in \eqref{pair:split}, in units of $m^{4/3}$. In
\eqref{pair:many} the two lower bounds are approximately $9.5343$
and $9.5375$. Here the margin is smaller and we do not know the
exact leading breakup energy.

The strict inequality puts the lowest level in the discrete
spectrum of the specified representation. In particular it is a
normalizable state of finite multiplicity there. This conclusion
differs from the one in Section~\ref{sec:d1-fine}, where states
with the same resolved quantum numbers can scatter at the energy
of the bound state.

\subsection{The common potential}

The gauge group is $\U(2)$. Let $X^\mu$ be the five Hermitian
matrices transverse to the D4-branes and $Y^j$ the four traceless
Hermitian matrices parallel to them. In particular, we \emph{keep}
the trace of $X^\mu$. We expand in the basis $T^A=\sigma_A/\sqrt2$,
where $\sigma_0=\one_2$ and $\sigma_1,\sigma_2,\sigma_3$ are the
Pauli matrices. For color $a$ and flavor $f$ write
\[
 B_1=\frac{Y^1+iY^2}{\sqrt2},\qquad
 B_2=\frac{Y^3-iY^4}{\sqrt2},\qquad
 I_{af}=\frac{q^1_{af}+iq^2_{af}}{\sqrt2},\qquad
 J_{fa}=\frac{q^3_{af}-iq^4_{af}}{\sqrt2}.
\]
With $U\in\U(2)$ and $F\in\SU(n)$, the actions on $I,J$ are
$UIF^{-1},FJU^{-1}$. The auxiliary triplet gives the usual
instanton moment maps \cite{BD1996,BV1999}
\begin{align}
 \mu_R&=[B_1,B_1^\dagger]+[B_2,B_2^\dagger]+II^\dagger-J^\dagger J,
 \nonumber\\
 \mu_C&=[B_1,B_2]+IJ . \label{pair:moment}
\end{align}
In the units of Section~\ref{comb-ff-model}, the bosonic potential is
\begin{align}
 V={}&\frac12\sum_{\mu<\nu}\|[X^\mu,X^\nu]\|^2+
 \frac12\sum_{\mu,j}\|[X^\mu,Y^j]\|^2
 +\sum_\mu(\|X^\mu I\|^2+\|JX^\mu\|^2)\nonumber\\
 &+\frac12\|\mu_R\|^2+2\|\mu_C\|^2 .
 \label{pair:V}
\end{align}
Here $\|A\|^2=\Tr A^\dagger A$. The metric on the real coefficients of
$X,Y,q$ is Euclidean. We give the supercharges, the terms linear in
the coordinates and the action of the gauge group in
Appendix~\ref{app:pair-model}. These terms matter at infinity,
where a cancellation to leading order leaves an energy of order
one at fixed spin. They will be subleading in our trial states.

\subsection{A bound state on one D4-brane}

We first find a configuration at which to concentrate the angular
wavefunction. On the unit sphere in the twenty real coordinates
$(Y,q)$ put $Q=|q|^2$, $S=1-Q$. Introduce complex coordinates
\[
 z=(u,v,\alpha,\beta)=(Y^1-iY^2,Y^3+iY^4,q^1-iq^2,q^3+iq^4)
\]
using the three real color coefficients of each $Y^j$.
These are highest components of right doublets. Consider
\[
 z_Q=\left(\sqrt{S/2}\,e_1,-i\sqrt{S/2}\,e_2,
            \sqrt{Q/2}\,e_1,\sqrt{Q/2}\,e_1\right),
\]
where the first two entries refer to adjoint color and the
last two to fundamental color. At $X=0$, \eqref{pair:moment} gives
\begin{equation}
 V(0,z_Q)=\frac{S^2}{4}-\frac{SQ}{4}+\frac{Q^2}{8}
         =\frac1{40}+\frac58\left(Q-\frac35\right)^2 .
 \label{pair:cancel}
\end{equation}
The negative term comes from the interference of the two
contributions to $\mu_C$. At $Q=1$, only the strings ending on
the D4-brane are excited and the coefficient is $1/8$. Allowing
the adjoint hypermultiplet to carry part of the spin reduces this
coefficient by a factor of five.

One might worry that averaging a state concentrated near $z_Q$
over the gauge group gives zero. There is a useful direct test.
Take $Q=3/5$, $N=2m$ and average the homogeneous polynomial
$\langle z_Q,z\rangle^N$ over gauge and $\SU(2)_L$ to obtain $b$.
Holomorphicity makes $b$ harmonic with right spin $m$.
To show that the average is nonzero, it suffices to find an
invariant polynomial of the same degree with nonzero overlap with
the original state. We will also need a quantitative lower bound
on this overlap. Two invariant polynomials are
\[
 p=\alpha^t\beta,\qquad
 D=\Tr [u\cdot T,v\cdot T]^2.
\]
Their absolute values are bounded by $Q/2$ and $S^2/2$ on a
sphere of fixed $Q$, with simultaneous equality at $z_Q$.
Choose $\ell$ nearest $m(1-Q)/2$ and set $h=m-2\ell$. Normalize
$p^hD^\ell$ to have maximum modulus one on the unit sphere.
Its maximum occurs at $|q|^2=h/m$ and its modulus at $z_Q$ is
\[
 \left(\frac{mQ}{h}\right)^h
 \left(\frac{m(1-Q)}{m-h}\right)^{m-h}
 \ge \exp\left(-\frac{1}{mQ(1-Q)}\right).
\]
The inequality follows from $\log x\le x-1$ and $|h-mQ|\le1$.
On the sphere with probability measure the inner product of $b$
with an invariant holomorphic polynomial of degree $N$ reproduces
its value at $z_Q$ divided by $d_N=\binom{N+9}{9}$, by monomial
integration. Thus $\|b\|\ge1/(2d_N)$ for $m\ge10$. Outside distance
$\epsilon$ from the orbit, including common phase, the original
overlap has modulus at most $1-\epsilon^2/2$ before raising it to
the $N$th power. The normalized probability there is at most
$4d_N^2 e^{-N\epsilon^2}$. The common phase is a right rotation.
It follows that the angular average $v_m$ of $V(0,z)$ tends to $1/40$.

Tensor this angular state with the fermion scalar constructed in
Appendix~\ref{app:pair-model}. Write $R=|(Y,q)|$ and use
$R^{-19/2}f(R)$ with $\int|f|^2dR=1$. In the twenty transverse
coordinates take the oscillator ground state of frequency
$\omega=m^{1/3}$. The linear fermion terms have zero expectation
by parity. Using $\langle (X_A^\mu)^2\rangle=1/(2\omega)$ and
$\sum_A(T^A)^2=2\one_2$, the energy is
\begin{equation}
 \begin{aligned}
 &\frac12\|f'\|^2+
 \left(2m^2+18m+\frac{323}{8}\right)\langle R^{-2}\rangle
 +v_m\langle R^4\rangle\\
 &\qquad +5\omega+\frac{15}{\omega^2}
 +\left(5-\frac52\langle Q\rangle\right)
              \frac{\langle R^2\rangle}{\omega}.
 \end{aligned}
 \label{pair:radial}
\end{equation}
The first two terms include the angular eigenvalue $N(N+18)$ and
the radial measure. A bump of fixed width about
$R=40^{1/6}m^{1/3}$ minimizes the leading terms
$2m^2/R^2+R^4/40$ to the required accuracy. This proves the upper
bound in \eqref{pair:one}.

\minorheading{How many states bind?}

The same wavefunction gives a finite spin estimate. For even
$m\ge1\,500\,000$ we find
\begin{equation}
 \operatorname{rank}\one_{(0,\,9m^{4/3}/8]}(H_{\tau_m})
 \ \ge\ (2m+1)\lfloor m/144\rfloor,\qquad
 \Sigma_{\tau_m}\ge \frac76 m^{4/3}.
 \label{pair:rank}
\end{equation}
The rank of the spectral projector on the left counts the number
of states with energies in the interval $0<E\le 9m^{4/3}/8$,
including multiplicities. The factor $2m+1$ counts the different magnetic quantum numbers of
a spin-$m$ representation of $\SU(2)_R$. Thus we have at least
$\lfloor m/144\rfloor$ distinct spin-$m$ multiplets of bound states.
The large value of $m$ is a sufficient condition. It gives little indication of the first
spin at which binding occurs.

Indeed the moment triplet in \eqref{pair:moment} has norm at most
$S+Q/2$ by the adjoint cross product formula and the one-flavor
square. Polarizing the quadratic map gives a bilinear norm at most
one. Thus $V(0,z)\le1/2$ and its Lipschitz constant is at most two.
At $\epsilon=1/100$ the probability bound above is less than
$1/1000$ since $18\log(N+9)-N/10^4$ is decreasing from a value
below $-30$. Hence $v_m<46/1000$. Fit consecutive Dirichlet half
waves of length $12m^{-2/3}$ into
$[5/3,7/4]m^{1/3}$. In units of $m^{4/3}$, \eqref{pair:radial}
is bounded on their span by
\[
 \frac{10}{288}+
 \max_{t=5/3,\,7/4}\left(\frac2{t^2}+\frac{46t^4}{1000}\right)
 +\frac{27}{m}+\frac{30}{m^2}<\frac98 .
\]
Here we used convexity and $\pi^2<10$. The intervals have disjoint
interiors and the waves vanish at their endpoints. Rotation
invariance gives the same bound on the whole spin multiplet.
The lower bound on breakup proved below then gives \eqref{pair:rank}
by the variational principle.

\subsection{The cost of separating the D0-branes}
\label{pair:breakup}

There are two quite different ways of getting to infinity on
one D4-brane. A pair of D0-branes can leave the D4-brane together.
Alternatively the D0-branes can separate from each other, with
either or both leaving the D4-brane. In the second case the light
variables describe two copies of the one-D0 problem and the
relative motion parallel to the D4-brane. Appendix~\ref{app:pair-escape}
derives these comparisons directly in the physical Hamiltonian.
In particular it treats regions where the distance between the
D0-branes and their distances from the D4-brane grow at different
rates. We always take the limit of large distance at fixed charges
before taking the charges large.

First suppose the D0-branes separate from each other. A harmonic of the relative
position in four dimensions has left and right spins $(h,h)$.
The eight relative hypermultiplet fermions have left spin at most
one and right spin zero. Since the total left spin is zero, $h\le1$.
The spins $s_1,s_2$ of the two one-D0 systems therefore satisfy
$s_1+s_2\ge m-1$. This explains why orbital motion along the
D4-brane cannot carry away a large fraction of $m$ at negligible cost.

For one D0-brane with spin $s$ we need a lower bound uniform in
transverse angular momentum. Write $z$ for the hypermultiplet
radius and $x$ for the transverse radius. For $s>1$ the hypermultiplet
harmonic degree is at least $2s-2$. Its oscillator has energy at
least $2sx$. Use a fraction $1/s$ to cancel the fermion energy
$-2x$. The remaining angular energy is at least
$2(s-1)^2/z^2$. The eight orthogonal fermion couplings of length
$z$ cost at most $4z$. Since
$\min_z(z^4/(8s)-4z)=-6s^{1/3}$, minimizing the remaining angular
and quartic terms gives
\[
 \frac32s^{4/3}(1-1/s)^{5/3}-6s^{1/3}.
\]
Together with positivity this gives the increasing convex lower
bound $l(s)=\max\{0,(3s-17)s^{1/3}/2\}$. The two systems cost
at least $2l((m-1)/2)$, including when one carries very little spin.

If the pair leaves together, its internal motion is that of
Section~\ref{sec:comb-bfss}. The free trace fermions can carry
at most one unit of R-spin. The remaining parallel $\Spin(4)$
weight is $(s,\pm s)$ with $s\ge m-1$. Interlacing requires a
second $\Spin(9)$ weight at least $m-1$. Equation~\eqref{pair:B}
gives a lower bound $B_m$ for this process. For $m\ge2000$ we have
\begin{equation}
 \frac{\Sigma_{\tau_m}^3}{m^4}\ \ge\
 \frac{\min\{B_m^3,8l((m-1)/2)^3\}}{m^4}
 \ \ge\ \frac{27}{16}(1-86/m)>\left(\frac76\right)^3 .
 \label{pair:floor}
\end{equation}

To see that the leading coefficient is attained, take $s=m/2$
on each D0-brane. We choose different transverse orbital angular
momenta for the two D0-branes so that the original state and its
image under interchange are orthogonal. This ensures that imposing
the residual gauge symmetry under interchange gives a nonzero
state. Give one transverse orbital degree zero and the other
degree one. On each use the highest
weight of the vector fermion triplet of R-spin one, the hypermultiplet harmonic
$(2\overline{\mu_C})^{s-1}$ and the neutral filled negative modes
of the matter fermions at $\widehat x$. The latter line is a scalar
under the stabilizer of $\widehat x$. The harmonic is a product of
mutually orthogonal null forms. Couple the transverse vector to
the left-singlet vector of the relative hypermultiplet fermions
to get a scalar. Take $h=0$ and add the right spins maximally.

Use radial packets of width $s^{-1/6}$ at $z=\sqrt2\,s^{1/3}$
and $s^{-1/6}<x<2s^{-1/6}$, with the radial measures absorbed.
Each copy costs $3s^{4/3}/2+O(s^{1/3})$. The error includes the
curvature of the radial potential across the packet, both kinetic
energies, the derivatives of the filled line and the mass term
$x^2z^2/2$. Separating these packets along the D4-brane gives
infinitely many orthogonal trials approaching their summed energy,
as shown in Appendix~\ref{app:pair-escape}. This proves the
threshold limit in \eqref{pair:one}.

\subsection{Binding in the presence of several D4-branes}

When we add another D4-brane there is a new difficulty. Even
at fixed separation of the two D0-branes we can go to infinity
by increasing an instanton size. We use three quantum numbers
to control the different ways of escaping.

First, a large \emph{second} transverse weight requires two
independent transverse vectors. When the charged hypermultiplets
are large, at most one of the four transverse color components
can remain light. Second, a pair leaving the D4-branes together
would have to leave the strings ending on them in their ground
state. This state is a flavor singlet. We choose a nontrivial
flavor representation. Finally, once the D0-branes separate
we must pay for distributing both R-spin and flavor between them.
The two costs are correlated. On the Higgs branch of a single
D0-brane a right rotation can be compensated by a flavor rotation.
It is particularly expensive to put a large R-spin on that
D0-brane while giving it little flavor charge.

Here is a quantitative version of the last observation. Divide
the right spin and the square root of the flavor Casimir of each
constituent by $k$ and denote their limiting values by $J_i,F_i$.
For the states \eqref{pair:rays} the constraints include
\begin{equation}
 J_1+J_2\ge3+\delta,\qquad
 |F_1-F_2|\le1+\delta\le F_1+F_2 .
 \label{pair:triangles}
\end{equation}
The lower triangle inequality is crucial. For example, at
$\delta=0$ it forbids putting three units of each charge on
one D0-brane and leaving the other uncharged.

Consider one of the two separated D0-branes. Its charged
hypermultiplets are described by a row vector $I$ and a column
vector $J$, each with $n$ complex components. Assemble these into
the $n\times2$ matrix
\[
 A=(I^\dagger,J).
\]
Let $a\ge b\ge0$ be its singular values. As in
\eqref{eq:singlet-shape}, we introduce
\[
 2(a^2+b^2)=k^{2/3}u^2,\qquad e=\frac{2ab}{a^2+b^2}.
\]
Here $u$ measures the rescaled size of the hypermultiplet
configuration, while $e$ describes its shape. On the Higgs branch
away from the origin the two singular values are equal and $e=1$.

For $J_i\ge F_i$ the leading lower bound in units of
$k^{4/3}$ is the infimum of
\begin{equation}
 2u+\frac{(J_i-F_i)^2}{u^2(1-e)}
    +\frac{(J_i+F_i)^2}{u^2(1+e)}
    +\frac{(1-e^2)u^4}{8}.
 \label{pair:inertia}
\end{equation}
The first term is the energy cost of carrying transverse angular
momentum. The next two terms describe the coupled R-spin and flavor
rotations, while the last is the potential energy associated with
the moment maps. As we approach the Higgs branch, the potential
energy vanishes. However, the moment of inertia associated with
the difference of the two charges also vanishes. Unless $J_i=F_i$,
the corresponding rotational energy diverges at fixed $u$.
Appendix~\ref{app:pair-spin} derives
this formula, treats $J_i<F_i$ and minimizes a lower bound on
the sum subject to \eqref{pair:triangles}.

For the upper bound we let all the matrices rotate together.
We only need one configuration with sufficiently small energy.
If $Z$ denotes its shape, let $K$ be the least kinetic energy
at the specified scaled angular momenta and zero gauge momentum.
A common rescaling by $b_0 k^{1/3}$ gives a leading coefficient
\begin{equation}
 \min_{b_0>0}\left(\frac K{b_0^2}+b_0^4V(Z)\right)
   =\left(\frac{27K^2V(Z)}4\right)^{1/3}.
 \label{pair:dilation}
\end{equation}
Only two flavor directions need be occupied. We exhibit the
configurations and construct quantum states of the \emph{full}
flavor representation in Appendix~\ref{app:pair-packet}.
The two examples illustrate that binding persists for more
than one ratio of R-spin to flavor charge.

Finally, a normalizable state at zero energy would be invariant
under $\SU(2)_R$ \cite{SethiSternInvariance}. We recall the
argument in Appendix~\ref{app:pair-model}. Both families in the theorem have
nonzero R-spin. This excludes zero and completes the argument
for Theorem~\ref{thm:pair-d4}.

\section{Discussion}
\label{sec:comb-discussion}

How big is a non-BPS bound state? Consider a single D0-brane
interacting with a single D4-brane. At fixed R-spin two, the
separation grows as $L^{2/3}$ at large transverse angular momentum
$L$, where $L$ is the rank of a symmetric traceless tensor of
$\Spin(5)$.

With $N_f\ge2$ coincident D4-branes, we can instead make an extended
state by increasing the instanton size. There is an interesting price
for using this motion to carry a large R-spin. At fixed $L\ge N_f+1$
the lowest energy grows as $j^{2/3}$, but if we insist on a flavor
singlet we recover the $j^{4/3}$ law of a single D4-brane.

For two D0-branes in the absence of D4-branes, the configuration
giving the leading energy for the family \eqref{comb:bfss-family}
has size $R=2^{2/3}k^{1/3}$. In a suitable gauge, two of the three
nine-dimensional vectors $x^a$ are orthogonal and of equal length,
while the third vanishes. The matrices $X_i$ therefore do not
commute. This configuration cannot be described by two separated
point particles.

For two D0-branes on a single D4-brane there is a simple way to
express the size of the binding effect. Start with the lowest state
of large even R-spin $m$ and all other spins zero. The fraction of
the breakup energy we save by binding satisfies
\[
 \liminf_{m\to\infty}
 \frac{\Sigma_{\tau_m}-E_{\tau_m}}{\Sigma_{\tau_m}}
 \ge 1-\left(\frac25\right)^{1/3}\simeq 0.263 .
\]
It would be
interesting to determine whether the configuration that led to
\eqref{pair:cancel} actually minimizes the energy. For $N_f\ge2$
D4-branes even the optimal distribution of the spin and flavor
charge between two widely separated D0-branes is an open question.

Perhaps the most puzzling bound states are those we found for a
single D0-brane interacting with $N_f\ge1$ coincident D4-branes.
These states are flavor singlets of R-spin one and transform as
scalars under rotations in the five directions transverse to the
D4-branes. There are scattering states with precisely the same
quantum numbers and energy. Why do these bound states fail to decay?

We constructed these states by acting with supercharges on
flavor-singlet spinors of R-spin $3/2$, which cannot escape even
when the instanton can expand. Acting with a supercharge preserves
both the energy and normalizability of the state. Supersymmetry,
which allows a continuum in the first place, also gives us bound
states embedded in that very same continuum.

We can distinguish these bound states from scattering states by
running the argument in reverse. Let $P_s$ project onto all
flavor-singlet transverse spinors of R-spin $3/2$. For $n=N_f$
D4-branes denote the eight physical supercharges by $q_a$. On
states of positive energy normalize each supercharge by dividing
by the square root of the energy,
\[
 U_a=q_a H_n^{-1/2},\qquad
 \mathcal A=\sum_{a=1}^8 U_a P_s U_a .
\]
Since $q_a^2=H_n$, each $U_a$ preserves norms on wave packets
with energies bounded away from zero. It therefore extends by
continuity to the entire positive-energy subspace. We set $U_a=0$
on zero-energy states. The $U_a$ are then bounded and self-adjoint.
Each term in $\mathcal A$ is positive since it is of the form
$(P_s U_a)^\dagger(P_s U_a)$. Both $U_a$ and $P_s$ preserve
energy, so $\mathcal A$ is conserved.
It is also invariant under rotations since they mix the eight real
supercharges by an orthogonal transformation.

For a scattering wave packet $v$, each $U_a v$ still has an
absolutely continuous energy distribution. The spinor sector
selected by $P_s$ has purely discrete spectrum, so $P_s U_a v=0$
for every $a$. Thus $\mathcal A$ annihilates every scattering wave
packet.

Now consider a nonzero bound state
$v=\Pi_n U_a u$ constructed from a positive-energy eigenstate
$u=P_s u$, where $\Pi_n$ projects onto the block containing the
separated branes as in Section~\ref{sec:singlet-embedded}. Then
\[
 \langle u,P_s U_a v\rangle=\langle U_a u,v\rangle=\|v\|^2,
 \qquad
 \langle v,\mathcal A v\rangle=\sum_{b=1}^8\|P_s U_b v\|^2>0 .
\]
The distinction survives for any nonzero linear combination of
these images since a state annihilated by $\mathcal A$ in this
block is orthogonal to every such image. The supercharges involve
radial derivatives, so this is consistent with the absence of a
further splitting by angular projectors independent of the radial
coordinates.

Which irreducible supermultiplets contain these bound states?
Do they account for all the bound states embedded in this
scattering channel? For two D0-branes without D4-branes,
Sanjurjo and Zikopoulos explained how the
supermultiplet can distinguish a bound state from scattering states
with the same $\Spin(9)$ quantum numbers~\cite{SZ}. It would also
be interesting to break supersymmetry
while preserving rotations and compute the matrix element of the
perturbation between a bound state and the scattering channel.

For two D0-branes without D4-branes, can we bound the first non-BPS energy from both
sides at small spin? For three or more D0-branes an escaping cluster
can itself be in an excited bound state. Which angular momenta can
such clusters carry, and which still require the excitation of
strings stretching between clusters?

\Needspace{27\baselineskip}
\vskip 0.3 in
\noindent{\bf Note Added:} The existence of infinitely many positive-energy
bound states of two D0-branes was also established in
\cite{OpenAI2026Positive} using an almost identical argument.
The basic idea underlying our
construction was developed in July 2026 in the course of studying
the D0--D4 system with the help of Codex, with data sharing for
training purposes enabled. The OpenAI preprint appeared in October
2026. We have no way of knowing whether our earlier interactions
with Codex had any influence on that computation.

There is a broader issue here. Many of us will be exploring similar
questions with these models. To the extent that our interactions
contribute to subsequent training, ideas developed by one group
may become available to others well before results are
written up. From the perspective of advancing science
this could be a very welcome development. However, much of our
present system of allocating credit, positions and research funding
rests on conventions about scientific priority that may rapidly
become obsolete. We will need to rethink both how we disseminate
the results of our research and how we distribute the resources
needed to carry it out.

While this work was being written up, several interesting papers
appeared following up on the results of~\cite{OpenAI2026Positive}.
Bajaj and Lin established the existence of infinitely many
positive-energy bound states which are $\Spin(9)$ singlets and
computed the energies of a number of these states numerically~\cite{BajajLin}.
Sanjurjo and Zikopoulos explained how supersymmetry can give rise to
bound states embedded in the continuum of two D0-branes~\cite{SZ}.
This observation is closely related to our construction for the
D0--D4 system. The role of these excited bound states in scattering
at finite $N$ was investigated in~\cite{Qi}. See also~\cite{Luo}
for an application of supersymmetry to selection rules for exciting
these states.

\section*{Acknowledgements}
S.~S. would like to thank Minjae Cho and Mark Stern for helpful discussions. S.~S. is supported in part by NSF Grant No.~PHY2412985.
The author used ChatGPT and Codex to assist with calculations,
derivations and manuscript editing.

\appendix
\addtocontents{toc}{\protect\Needspace{5\baselineskip}}
\newpage
\section{Fermions and Clifford matrices}
\label{sec:d1-conventions}

The following fixes all signs and normalizations in the operators of
Section~\ref{sec:d1-system}.
\subsection{Fermion creation and annihilation operators}
Following \cite{SethiStern2000}, we take $u_k$ and $v_k$ to be creation
operators. Their Hermitian conjugates annihilate the vacuum.
With $\epsilon=(+1,-1,+1,-1)$ and $k=1,\ldots,4$, we have
\begin{equation}
 u_k=\frac{\lambda_{2k-1}+i\epsilon_k\lambda_{2k}}{\sqrt2},\qquad
 v_k=\frac{\psi_{2k-1}+i\epsilon_k\psi_{2k}}{\sqrt2},\qquad
 u_k^\dagger|0\rangle=v_k^\dagger|0\rangle=0.
\end{equation}
We order the eight creation operators as
$(u_1,u_2,u_3,u_4,v_1,v_2,v_3,v_4)$, with a minus sign for each interchange. Inverting these relations gives
\begin{equation}
 \lambda_{2k-1}=(u_k+u_k^\dagger)/\sqrt2,\qquad
 \lambda_{2k}=(u_k-u_k^\dagger)/(i\epsilon_k\sqrt2),
\end{equation}
and likewise for $\psi$. The occupation number operators are
$N_{u_k}=u_ku_k^\dagger$ and
$N_{v_k}=v_kv_k^\dagger$, with totals
$N_\lambda=\sum_k N_{u_k}$ and $N_\psi=\sum_k N_{v_k}$.
The corresponding fermion parity operators and the total fermion
parity are
\begin{equation}
 P_\lambda=16\lambda_1\cdots\lambda_8=(-1)^{N_\lambda},\quad
 P_\psi=16\psi_1\cdots\psi_8=(-1)^{N_\psi},\quad
 P_F=P_\lambda P_\psi.
\end{equation}
On the tensor product of the $\lambda$ and $\psi$ Fock spaces we write
$\lambda_a=\lambda_a^{(0)}\otimes\one$ and
$\psi_a=P_\lambda\otimes\psi_a^{(0)}$, where the superscript $(0)$
denotes an operator on the individual Fock space.
The factor $P_\lambda$ ensures that the $\psi$ fermions
anticommute with the $\lambda$ fermions.

\subsection{Quaternion and gamma matrices}

Matrices act on real columns from the left. Products act rightmost first.
For quaternion coordinates $(1,I,J,K)$, right multiplication is
\begin{equation}
\begin{split}
 R_I&=\begin{pmatrix}0&-1&0&0\\1&0&0&0\\0&0&0&1\\0&0&-1&0\end{pmatrix},\qquad
 R_J=\begin{pmatrix}0&0&-1&0\\0&0&0&-1\\1&0&0&0\\0&1&0&0\end{pmatrix},\\
 R_K&=\begin{pmatrix}0&0&0&-1\\0&0&1&0\\0&-1&0&0\\1&0&0&0\end{pmatrix}.
\end{split}
\label{d1conv:right}
\end{equation}
Set $s^1=\one_8$, $s^2=\diag(R_I,R_I)$,
$s^3=\diag(R_J,R_J)$, and $s^4=\diag(R_K,R_K)$.
Right actions compose according to $R_AR_B=R_{BA}$, hence
$s^2s^3=-s^4$. For $j=2,3,4$, $(s^j)^T=-s^j$ and $(s^j)^2=-\one$.

With our choice of creation operators,
\[
 -\frac{i}{2}\psi s^2\psi
 =\sum_{k=1}^4\left(\frac12-N_{v_k}\right)=2-N_\psi,
\]
which explains the fermionic contribution to the gauge generator
in \eqref{d1:gauss}.

Let $\sigma_1=\left(\begin{smallmatrix}0&1\\1&0\end{smallmatrix}\right)$,
$\sigma_2=\left(\begin{smallmatrix}0&-i\\i&0\end{smallmatrix}\right)$,
$\sigma_3=\diag(1,-1)$, and define real left multipliers
\begin{equation}
 L_I=\begin{pmatrix}-i\sigma_2&0\\0&-i\sigma_2\end{pmatrix},\quad
 L_J=\begin{pmatrix}0&-\sigma_3\\\sigma_3&0\end{pmatrix},\quad
 L_K=\begin{pmatrix}0&-\sigma_1\\\sigma_1&0\end{pmatrix}.
\end{equation}
They obey $L_IL_J=L_K$ and commute with the right multipliers. Set
\begin{equation}
 \Gamma(A)=\begin{pmatrix}0&A\\-A&0\end{pmatrix},\quad
 \gamma^1=\begin{pmatrix}\one_4&0\\0&-\one_4\end{pmatrix},\quad
 \gamma^2=\begin{pmatrix}0&\one_4\\\one_4&0\end{pmatrix}.
\end{equation}
The remaining three gamma matrices are
\begin{equation}
 (\gamma^3,\gamma^4,\gamma^5)
   =(\Gamma(-L_K),\Gamma(L_I),\Gamma(-L_J)).
 \label{d1conv:gamma}
\end{equation}
These five real symmetric matrices satisfy
$\{\gamma^\mu,\gamma^\nu\}=2\delta^{\mu\nu}\one_8$ and
$[\gamma^\mu,s^j]=0$.

Since $(q^R)^Tq^R=y^2\one_8$, the matrix
$D(q)=\tfrac12 q^Rs^2(q^R)^T$ appearing in the supercharges satisfies
\[
 D^T=-D,\qquad DD^T=\frac{y^4}{4}\one_8.
\]
The anticommutator of the $D(q)\lambda$ terms in the supercharges
therefore gives $\tfrac14 y^4\delta_{ab}$, accounting for the quartic
potential $y^4/8$ in the Hamiltonian.

To obtain the supersymmetry algebra \eqref{d1:formal-algebra} on
$\mathscr D$, we expand the anticommutator of the supercharges
\eqref{d1:charges} using the matrix identities above, the fermion
anticommutation relations \eqref{d1:car} and the canonical commutators
$[p_j,q_k]=-i\delta_{jk}$ and $[p_\mu,x^\nu]=-i\delta_\mu^\nu$.
Taking the trace over the supercharge indices removes the term
proportional to $G$ since $\operatorname{tr}\gamma^\mu=0$.

\section{The supercharges as operators}
\label{sec:d1-domains-weyl}

A state can have finite mean energy even if its energy distribution
has an infinite second moment. Such a state belongs to the space
$D(h)$ of finite-energy states but lies outside $D(\HphysOp)$,
since $\|\HphysOp u\|^2$ would be infinite.

As discussed in Section~\ref{sec:d1-system}, we can approximate any
finite-energy state by states in $\physcore$ using the energy norm
\[
 \bigl(\|u\|^2+h[u]\bigr)^{1/2}.
\]

To approximate both a state $u$ and the result of acting on it with
an operator $A$, we use the \emph{graph norm}
\[
 \bigl(\|u\|^2+\|Au\|^2\bigr)^{1/2}.
\]
A subspace dense in $D(A)$ in this norm is called a
\emph{graph core} for $A$.

\begin{theorem}[The domains of the supercharges and Hamiltonian]
\label{d1:domains}
Let $\mathscr D=C_c^\infty(\RR^9;\CC^{256})$ and
$\physcore=\mathscr D\cap\Hphys$. The supercharges $Q_a$ and the Hamiltonian $H$
are essentially self-adjoint on $\mathscr D$, i.e., each has a unique
self-adjoint extension.
These extensions commute with the projection onto $\Hphys$, and
$\physcore$ is a graph core for their restrictions to $\Hphys$.
The physical supercharges $q_a=\overline{Q_a|_{\physcore}}$ and
the self-adjoint Hamiltonian $\HphysOp$ associated with $h$ satisfy
\begin{equation}
 \begin{gathered}
 q_a^2=\HphysOp=\overline{H|_{\physcore}},\qquad
 \mathcal V:=D(h)=D(\HphysOp^{1/2})=D(q_a),\\
 h[u]=\|q_au\|^2,\qquad
 D(\HphysOp)=\{u\in\mathcal V:q_au\in\mathcal V\}.
 \label{d1dom:domains}
 \end{gathered}
\end{equation}
Each projector onto a symmetry sector of $\Spin(5)\times\SU(2)_R$
preserves $\physcore$ and commutes with the spectral projections
of $\HphysOp$. Each $q_a$ commutes with the spectral
projections of $\HphysOp$ on $\mathcal V$. In particular, if $\HphysOp u=Eu$, then
\begin{equation}
 q_au\in D(\HphysOp),\qquad \HphysOp q_au=E q_au,
 \qquad \|q_au\|^2=E\|u\|^2.
 \label{d1dom:eigenimage}
\end{equation}
\end{theorem}

\subsection{Self-adjointness of the supercharges and the Hamiltonian}
Fix $a$ without summing over it. For $z=(x,q)$ write the charge of
\eqref{d1:charges} as $Q_a=D_a+B_a(z)$, where
\begin{equation}
 \begin{gathered}
 D_a=-iA_a^m\partial_{z_m},\qquad
 A_a^\mu=(\gamma^\mu\lambda)_a,
 \quad A_a^{5+j}=(s^j\psi)_a,\\
 B_a=(D(q)\lambda)_a
       +(\gamma^\mu s^js^2\psi)_a x^\mu q_j.
 \label{d1dom:dirac}
 \end{gathered}
\end{equation}
All $A_a^m$ are constant Hermitian matrices, and $B_a$ is a locally
bounded Hermitian quadratic matrix polynomial. In momentum space
$D_a$ acts by multiplication by $\sigma_a(\xi)=A_a^m\xi_m$, where
$\xi$ is the momentum conjugate to $z$. Using the gamma and quaternion
matrix identities of Appendix~\ref{sec:d1-conventions} together with
the fermion anticommutation relations \eqref{d1:car}, we obtain
\begin{equation}
 \{A_a^m,A_a^n\}=\delta_{mn}\one,\qquad
 \sigma_a(\xi)^2=\tfrac12|\xi|^2\one,\qquad
 \|\sigma_a(\xi)\|=|\xi|/\sqrt2.
 \label{d1dom:symbol}
\end{equation}
In particular, $D_a^2=-\Delta/2$. For $\mu\ne\nu$, the anticommutator
$\{A_a^\mu,A_a^\nu\}$ vanishes because it is the $aa$ entry of the
antisymmetric matrix $\gamma^\mu(\gamma^\nu)^T$. The same argument
applies to the quaternion matrices. The mixed anticommutators vanish
because the $\lambda$ and $\psi$ fermions anticommute.

Let $\chi_R(z)=\chi(z/R)$ with $0\leq\chi\leq1$ compactly
supported and equal to one on the unit ball, and put
$c_\chi=\|\nabla\chi\|_\infty$. Scalar cutoffs commute with $B_a$,
so
\begin{equation}
 [Q_a,\chi_R]=-i\sigma_a(\nabla\chi_R),\qquad
 \|[Q_a,\chi_R]\|\leq c_\chi/(\sqrt2 R).
 \label{d1dom:cutoff}
\end{equation}
The adjoint domain is exactly
$\{u\in L^2:Q_au\in L^2\text{ distributionally}\}$.
To see that these wavefunctions belong to $H^1_{\rm loc}$, we introduce
a smooth cutoff $\eta$ of compact support.\footnote{A wavefunction
belongs to $H^1_{\rm loc}$ if it and its first derivatives are square
integrable on every bounded region. For $H^2_{\rm loc}$ we also require
this of all second derivatives. Derivatives are understood in the
distributional sense.} Then
$D_a(\eta u)=\eta(Q_a^*u-B_au)+[D_a,\eta]u\in L^2$, and Fourier
transformation of \eqref{d1dom:symbol} gives
$\|D_a(\eta u)\|^2=\tfrac12\int|\xi|^2|\widehat{\eta u}|^2$.
Compactly supported $H^1$ vectors belong to the minimal graph closure
by mollification in a fixed compact neighborhood, where $B_a$ is bounded.

To show that $Q_a$ has a unique self-adjoint extension, we use
the deficiency criterion \cite[Corollary~2.8]{Teschl2014}. The two
deficiency spaces consist of square-integrable solutions of
$Q_a^*u=iu$ and $Q_a^*u=-iu$, respectively. We must show that
the only solution for either sign is $u=0$. If $Q_a^*u=\pm iu$, then
$\overline Q_a\chi_Ru=\pm i\chi_Ru+[Q_a,\chi_R]u$.
Taking the inner product with $\chi_Ru$ and equating imaginary
parts gives
\[
 \|\chi_Ru\|\leq c_\chi\|u\|/(\sqrt2 R).
\]
Since $\chi_Ru\to u$ as $R\to\infty$, both deficiency spaces
vanish. This proves essential self-adjointness without a relative
bound on $B_a$.

The gauge action is
$U(\theta)f(x,q)=e^{i\theta(2-N_\psi)}f(x,L_\theta q)$, with $L_\theta$
rotating both charged coordinate planes. It is $2\pi$-periodic because
$2-N_\psi$ has integral eigenvalues. Differentiating
$U(\theta)Q_aU(-\theta)$ on the test space gives zero by
$[G,Q_a]=0$. This differentiation is justified since all gauge
rotations of a given test function have support in a common compact
set. Graph limits and the inverse action imply commutation
of the full closure and its resolvents with $U(\theta)$. The gauge
average $P_{\rm phys}=(2\pi)^{-1}\int U(\theta)d\theta$ is reducing.
If $f_n$ approximates a physical vector in the full graph norm, then
$P_{\rm phys}f_n\in\physcore$ approximates it and its charge image.
Thus $\physcore$ is a physical graph core.

On this core the diagonal formal algebra gives
\begin{equation}
 \|Q_au\|^2=\langle u,Hu\rangle
            =\tfrac18\sum_b\|Q_bu\|^2=h_0[u].
 \label{d1dom:form-square}
\end{equation}
Thus the graph norm of $q_a$ agrees with the energy norm on $\physcore$.
Completing $\physcore$ in this norm gives both $D(q_a)$ and $D(h)$,
with $h[u]=\|q_au\|^2$. The unique self-adjoint operator associated
with $h$ is therefore $q_a^2$, proving \eqref{d1dom:domains}
\cite[Theorems~2.13--2.14]{Teschl2014}.

Since $\HphysOp=q_a^2$, projecting onto an interval of energies
amounts to projecting onto those values of $q_a$ whose squares lie
in that interval. Each supercharge therefore commutes with the energy
projections. In particular, acting with a supercharge on a state of
definite positive energy gives a state of the same energy. Since
$\|q_au\|^2=E\|u\|^2$ for an energy eigenstate, every supercharge
annihilates a zero-energy state. This proves \eqref{d1dom:eigenimage}.

For the separate Hamiltonian graph-core assertion set
$S=H=-\Delta/2+V$ on $\mathscr D$. Taking the charge-index
trace of \eqref{d1:formal-algebra} cancels the gauge term since
$\operatorname{tr}\gamma^\mu=0$. Hence on the \emph{full} Cartesian
test space,
\begin{equation}
 S=\tfrac18\sum_a Q_a^2,\qquad
 \langle f,Sf\rangle=\tfrac18\sum_a\|Q_af\|^2\geq0.
 \label{d1dom:full-positivity}
\end{equation}
For $u\in D(S^*)$, $\Delta u=2(Vu-S^*u)\in L^2_{\rm loc}$ implies
$H^2_{\rm loc}$ regularity. To see this without a global domain
assumption, a compact cutoff gives $\Delta(\eta u)\in H^{-1}$ and the
Fourier multiplier $(1-\Delta)^{-1}$ gives local $H^1$. A nested cutoff
then has $L^2$ commutator terms and gives local $H^2$. Mollification of
compactly supported $H^2$ vectors is a graph approximation because $V$
is bounded on the fixed compact neighborhood. If $S^*u=-u$, integration
by parts gives
\begin{equation}
 \langle\chi_Ru,\overline S\chi_Ru\rangle
 =-\|\chi_Ru\|^2+\tfrac12\int|\nabla\chi_R|^2|u|^2.
 \label{d1dom:schrodinger-cutoff}
\end{equation}
Full-space positivity implies
$\|\chi_Ru\|^2\leq c_\chi^2\|u\|^2/(2R^2)$, so $u=0$.
Since $S$ is nonnegative, excluding a nonzero solution at the single
negative energy $-1$ suffices to prove essential self-adjointness.
Gauge averaging makes $\physcore$ a graph core of its physical
part, which equals $\HphysOp$ because both extend the same initial operator.
In particular
\[
 D(\HphysOp)=\{u\in\Hphys:Hu\in L^2
                       \text{ distributionally}\}.
\]

Finally, the rotations in Section~\ref{sec:d1-system} preserve
$\physcore$ and mix the eight charges by an orthogonal matrix.
They therefore preserve $h_0$ and, by continuity, $h$. By uniqueness
of the self-adjoint operator associated with $h$, the rotations
commute with $\HphysOp$ and its resolvent. The same is true of the
projectors obtained by averaging against group characters. These
averages preserve smoothness and compact support. The projectors
are continuous in the energy norm. Within each symmetry sector,
the projected states from $\physcore$ are therefore dense in the
energy norm.

\subsection{How the fermion ground state depends on the direction of separation}
Let $w_{ab}=v_av_b|0_\psi\rangle$ for $a<b$. The six neutral states
are orthonormal. Put
\begin{align}
 \eta&=(w_{12}+w_{34})/\sqrt2,&
 e_1&=(w_{12}-w_{34})/\sqrt2,&
 e_2&=(w_{14}-w_{23})/\sqrt2,\nonumber\\
 e_3&=i(w_{13}-w_{24})/\sqrt2,&
 e_4&=-i(w_{14}+w_{23})/\sqrt2,&
 e_5&=-(w_{13}+w_{24})/\sqrt2.
 \label{d1dom:neutral-frame}
\end{align}
Let $S_\psi^{\mu\nu}$ denote the contribution of the hypermultiplet
fermions to the rotation generator $T^{\mu\nu}$ in
\eqref{d1:symmetry-generators}, and write $M(\widehat x)=\widehat x^\mu M_\mu$.
Explicitly,
\[
 S_\psi^{\mu\nu}=-\frac i4\psi\gamma^{\mu\nu}\psi,\qquad
 M_\mu=-\frac i2\psi\gamma^\mu s^2\psi.
\]
Using the matrices of Appendix~\ref{sec:d1-conventions}, we find
\begin{equation}
 \begin{gathered}
 S_\psi^{\mu\nu}\eta=0,\qquad
 S_\psi^{\mu\nu}e_\kappa
    =i(\delta_{\kappa\mu}e_\nu-\delta_{\kappa\nu}e_\mu),\\
 M_\mu\eta=-2e_\mu,\qquad
 M_\mu e_\nu=-2\delta_{\mu\nu}\eta.
 \label{d1dom:frame-action}
 \end{gathered}
\end{equation}
The normalized ground state of the hypermultiplet fermions is
$\omega(\widehat x)=(\eta+\widehat x^\mu e_\mu)/\sqrt2$.
It has eigenvalue $-2$ under $M(\widehat x)$, zero gauge charge
and even fermion parity. This choice of state varies smoothly over
the entire $S^4$. Its dependence on $\widehat x$ combines with the
rotation of the fermions to give a transverse scalar,
\[
 F_\psi(g)\omega(R(g)^{-1}\widehat x)=\omega(\widehat x).
\]
The vector multiplet fermions do not enter $M(\widehat x)$. We choose
their state to be $\xi=|0_\lambda\rangle$, which is a $\Spin(5)$
scalar of R-spin one. It satisfies
$J_{R,\lambda}^1\xi=\xi$,
$(J_{R,\lambda}^2+iJ_{R,\lambda}^3)\xi=0$ and
$C_{R,\lambda}\xi=2\xi$. Its entire triplet remains scalar.
With $V_4=8\pi^2/3$ and $A(\widehat x)=\omega(\widehat x)/\sqrt{V_4}$,
\begin{equation}
 \|A\|_{L^2(S^4)}=1,\qquad
 \Delta_{S^4}\omega=-4\widehat x^\mu e_\mu/\sqrt2,
 \qquad\|(\Delta_{S^4}-2)A\|=2\sqrt5.
 \label{d1dom:angular-norm}
\end{equation}

\section{Angular wavefunctions and supercharge matrix elements}
\label{sec:d1-angular}

We give the details of the angular decomposition used in
Section~\ref{sec:d1-fine}. We first count the independent angular
wavefunctions with the quantum numbers of $s$ and $t$. We then
construct the matrices in the radial Hamiltonian and determine which
angular wavefunctions mix under time evolution.

We start with wavefunctions whose components in the fermion basis are
homogeneous polynomials of degree $k$ in $x$ and $l$ in $q$.
We require each component to be harmonic in $x$ and $q$ separately.
We impose Gauss' law and select the highest weight states of $s$ or
$t$ by fixing their Cartan weights and requiring that all raising
operators constructed from \eqref{d1:symmetry-generators} annihilate
them. Lowering operators generate the rest of each representation.
The quadratic Casimirs of $\Spin(5)$ and $\SU(2)_R$ have eigenvalues
$(5/2,15/4)$ for $s$ and $(0,2)$ for $t$, respectively.
At each pair of degrees $(k,l)$ we use Gram--Schmidt orthogonalization
without normalizing the states. This gives a diagonal overlap matrix
$G$ and allows us to work with exact rational arithmetic.

To see which values of $k$ and $l$ can occur, recall the fermion
representations
\begin{equation}
 \mathcal F_\lambda=(\mathbf5,V_0)\oplus(\mathbf1,V_1)
                         \oplus(\mathbf4,V_{1/2}),\qquad
 \mathcal F_\psi|_{N_\psi=0,1,2,3,4}=
 \mathbf1,\mathbf4,\mathbf1\oplus\mathbf5,\mathbf4,\mathbf1.
\end{equation}
Here the boldface labels refer to $\Spin(5)$ and all the $\psi$ states
are R-symmetry singlets. The degree-$l$ harmonics on $S^3$ transform
in the $(l/2,l/2)$ representation of $\SU(2)\times\SU(2)$. One factor
is the R-symmetry acting on $q$. The orbital part of the gauge
generator, $W_{12}+W_{34}$, is twice a Cartan generator of the other
factor. Its eigenvalues are $-l,-l+2,\ldots,l$, each with one
multiplet of R-spin $l/2$. Gauss' law \eqref{d1:gauss} selects the
eigenvalue $N_\psi-2$, so $|N_\psi-2|\le l$ and
$l\equiv N_\psi\pmod2$. Since the $\lambda$ fermions carry at most
one unit of R-spin, a total R-spin $j$ requires $l/2\le j+1$.
Thus $l\le5$ for $s$ and $l\le4$ for $t$.

The degree-$k$ harmonics on $S^4$ transform in the $(k,0)$
representation of $\Spin(5)$. To obtain the spinor $s$, the fermions
must transform as a $\mathbf4$ or a $\mathbf{16}=(3/2,1/2)$, since
$\mathbf5\otimes\mathbf4=\mathbf4\oplus\mathbf{16}$. Equivalently,
the orbital representation $(k,0)$ must occur in the product of the
final spinor with one of these fermion representations. The first
component of its highest weight is therefore at most $1/2+3/2=2$.
To obtain the scalar $t$, the fermions themselves must contain
$(k,0)$. The largest possible $k$ is again two, from the symmetric
traceless part of $\mathbf5\otimes\mathbf5$. These bounds are exact.
No truncation of the angular dependence is involved.

Counting one highest weight state for each copy gives
\begin{equation}
 \begin{array}{c|rrrrrr|r}
 s:\ k\backslash l&0&1&2&3&4&5&\text{sum}\\\hline
 0&0&2&4&4&4&2&16\\1&0&2&5&6&5&2&20\\2&0&0&1&2&1&0&4
 \end{array}\qquad
 \begin{array}{c|rrrrr|r}
 t:\ k\backslash l&0&1&2&3&4&\text{sum}\\\hline
 0&1&2&4&2&3&12\\1&1&2&4&2&1&10\\2&0&0&1&0&0&1
 \end{array}.
 \label{d1ang:counts}
\end{equation}
Summing the entries gives 40 copies of $s$ and 23 copies of $t$.

As a check, we can extract these multiplicities directly from the
character of the gauge invariant states at each $(k,l)$. Recall that
counting states with $J_R^1=j$ includes contributions from multiplets
of spin greater than $j$. Subtracting the number with $J_R^1=j+1$
leaves precisely the number of spin-$j$ multiplets. For the full
group the analogous subtraction is implemented by multiplying the
character by the Weyl denominator $\prod_{\alpha>0}(1-e^{-\alpha})$,
where the product runs over positive roots. By the Weyl character
formula, the coefficient of each dominant weight in this product is
the multiplicity of the representation with that highest weight.
We double all weights to avoid half-integers. The positive roots
in these units are
\[ (2,-2,0),\quad(0,2,0),\quad(2,0,0),\quad(2,2,0),\quad(0,0,2), \]
and the coefficients of the weights $(1,1,3)$ and $(0,0,2)$ give
the entries of the two tables in \eqref{d1ang:counts}.

For the explicit calculation we relabel the coordinates
$x=(x_0,\ldots,x_4)$ and $q=(q_0,\ldots,q_3)$ in this appendix only.
We put
$z_1=x_1+ix_3$, $z_2=x_2+ix_4$, $w_1=q_0+iq_1$, $w_2=q_2+iq_3$.
To evaluate the angular integrals we normalize the measures on
$S^4$ and $S^3$ to unit volume. The required averages are
\begin{equation}
 \left\langle x_0^{2c}|z_1|^{2a}|z_2|^{2b}|w_1|^{2d}|w_2|^{2e}\right\rangle
 =\frac{(1/2)_c\,a!\,b!}{(5/2)_{a+b+c}}\frac{d!\,e!}{(2)_{d+e}}.
 \label{d1ang:moments}
\end{equation}
Here $(a)_n=a(a+1)\cdots(a+n-1)$ is the Pochhammer symbol, with
$(a)_0=1$. The average vanishes for odd powers of $x_0$ or unequal
powers of a complex coordinate and its conjugate. Expanding the
polynomials and using \eqref{d1ang:moments} gives every entry of the
Gram matrix. Inserting $M(\widehat x)$ or $Y(\widehat q)$ in the same
inner products gives $X_w$ or $Y_w$, respectively.
Multiplying on the left by $G^{-1}$ gives the matrices $X$ and $Y$
acting on the radial coefficients.

We seek a constant matrix $B$ commuting with all four angular
matrices in \eqref{d1:radial}. Since $K_x$ and $K_q$ are diagonal
with eigenvalues $k(k+3)$ and $l(l+2)$, $B$ can mix only angular
wavefunctions with the same $(k,l)$. A multiplicity $d$ in
\eqref{d1ang:counts} therefore gives $d^2$ unknown entries in $B$.
The remaining conditions $[B,X]=[B,Y]=0$ are linear equations for
these entries. Solving them over $\mathbb Q(i)$ gives
\begin{equation}
 \begin{array}{c|rrrr|c}
 &\text{unknowns}&\text{equations}&\text{rank}&\text{nullity}&\text{block sizes}\\\hline
 s&156&428&154&2&20+20\\t&61&144&59&2&14+9
 \end{array}.
\end{equation}
In each case the number of unknowns exceeds the rank by two.
One solution is the identity. We choose the other to be traceless
and Hermitian in the inner product defined by $G$. In the sector $s$
we normalize this matrix so that $T_s^2=I$ and fix its sign by
$T_sc_\pm=\pm c_\pm$ with $c_\pm$ as in \eqref{d1:source-witnesses}.

To identify the open block in $t$, start with the angular part of
the fast ground state, $\omega_c=(-e_0+e_{12})/2$. At each step we
act on the states already obtained with $K_x,K_q,X,Y$ and retain
all linearly independent states. The dimension grows from one to
$3,5,8,12,13,14$ and then stops growing. Since the four matrices
are Hermitian in the angular inner product, the nine-dimensional
orthogonal complement is also invariant. The orthogonal projector
onto the fourteen-dimensional space is $P_{t,o}$. Taking
$T_t=28I/23-2P_{t,o}$ fixes the convention in
\eqref{d1:fine-projections} independently of the energy.

\subsection{Two matrix elements}
We label the 256 orthonormal fermion basis states $|b\rangle_B$ by
the integers $b=\sum_{k=0}^7 2^k b_k$, with $b_k=0,1$. Let $b^{(k)}$
denote the integer obtained by replacing $b_k$ by $1-b_k$ and leaving
the other bits unchanged. The Clifford matrices act by
\begin{equation}
 \begin{split}
 C_{2k}|b\rangle_B&=(-1)^{\sum_{j<k}b_j}|b^{(k)}\rangle_B,\\
 C_{2k+1}|b\rangle_B&=i(1-2b_k)(-1)^{\sum_{j<k}b_j}|b^{(k)}\rangle_B.
 \end{split}
 \label{d1ang:bit-clifford}
\end{equation}
Each bit $b_j=1$ with $j<k$ contributes a minus sign. This ensures
that fermions in different modes anticommute. We set
$\lambda_a=C_{a-1}/\sqrt2$ and $\psi_a=C_{a+7}/\sqrt2$.
With the creation operators of Appendix~\ref{sec:d1-conventions},
the vacuum has $b_0=b_2=b_4=b_6=1$ and all other bits zero.
We fix its phase by taking $|0\rangle=|85\rangle_B$.
In this basis the angular wavefunctions we need are
\begin{align}
 B^{(s)}_{16}&=w_2(iz_2|133\rangle_B+z_1|181\rangle_B+x_0|229\rangle_B),\nonumber\\
 B^{(s)}_{17}&=\bar w_1(iz_2|69\rangle_B+z_1|117\rangle_B+x_0|213\rangle_B),\nonumber\\
 B^{(t)}_1&=w_2(-|45\rangle_B-|135\rangle_B+|180\rangle_B+|225\rangle_B),\nonumber\\
 B^{(t)}_2&=\bar w_1(-|29\rangle_B-|71\rangle_B+|116\rangle_B+|209\rangle_B),\nonumber\\
 B^{(t)}_0&=|101\rangle_B+|149\rangle_B,\nonumber\\
 B^{(t)}_{12}&=i\bar z_2|245\rangle_B-iz_2|5\rangle_B
 +\bar z_1|197\rangle_B-z_1|53\rangle_B\nonumber\\
 &\hspace{2em}-x_0|101\rangle_B+x_0|149\rangle_B.
 \label{d1ang:witness-columns}
\end{align}
We evaluate these polynomials on the unit spheres in $x$ and $q$.
Within each sector the displayed states are mutually orthogonal.
The two states in $s$ have squared norm $1/2$ and the four in $t$
have squared norm $2$. We complete each basis by the highest weight
construction above.

The coefficient of $\partial_r$ in $\sqrt2 Q_5$ is linear in
$\widehat x$ and independent of $\widehat q$. Acting on a state with
$(k,l)=(1,1)$, it can therefore give only $(0,1)$ or $(2,1)$.
By \eqref{d1ang:counts} only $(0,1)$ occurs in $t$, with the two
basis states $B^{(t)}_1$ and $B^{(t)}_2$.
Taking the fermion inner product at fixed angles using
\eqref{d1ang:bit-clifford} and \eqref{d1ang:witness-columns} gives
\[
 (B^{(t)}_1)^\dagger
 \bigl[-i\sqrt2(\gamma(\widehat x)\lambda)_5\bigr]B^{(s)}_{16}
 =-i|w_2|^2\bigl(x_0^2+|z_1|^2+|z_2|^2\bigr)=-i|w_2|^2.
\]
The angular average is $-i/2$ by \eqref{d1ang:moments}. Dividing by
the squared norm of $B^{(t)}_1$ gives the coefficient $-i/4$ of this
state. The calculation for $B^{(s)}_{17}$ and $B^{(t)}_2$ gives the
same result with $|w_1|^2$ in place of $|w_2|^2$. The two crossed
matrix elements vanish on angular integration.

Now apply $\sqrt2 Q_5$ to $f(r,y)c_\pm$ at a point where $f=0$,
$\partial_r f=1$ and $\partial_y f=0$. Only the radial derivative
in \eqref{d1:six-term-charge} contributes. The factor of $1/2$ in
$c_\pm$ gives the projected state
$-i(B^{(t)}_1\pm B^{(t)}_2)/8$ in \eqref{d1:derivative-witness}.
For $Q_5$ itself we divide this state by $\sqrt2$, giving a squared
angular norm of
\[
 \frac12\,\frac{2+2}{8^2}=\frac1{32}.
\]
On the highest weight states of $s$, the projected supercharges
satisfy $P_tQ_6=-iP_tQ_5$ and the other six projections vanish.
Summing the squared norms over all eight supercharges gives $1/16$.

\subsection{The fast oscillator spectrum}
For each degree $l$ of the hypermultiplet harmonics, we diagonalize
$M(\widehat x)$ in the sector $t$. Recall from \eqref{d1:fast-cost}
that an eigenvalue $m$ gives the fast energies
\[
 E_{\rm fast}=r(2n+l+2+m),\qquad n=0,1,\ldots,
\]
where $n$ is the radial oscillator quantum number. For a fixed R-spin
polarization we find
\begin{equation}
 \begin{array}{c|l|r}
 l&m\ (\text{multiplicity})&\min(l+2+m)\\\hline
 0&-2\ (1),\ 2\ (1)&0\\
 1&-1\ (2),\ 1\ (2)&2\\
 2&-2\ (2),\ 0\ (5),\ 2\ (2)&2\\
 3&-1\ (2),\ 1\ (2)&4\\
 4&-2\ (1),\ 0\ (2),\ 2\ (1)&4
 \end{array}.
 \label{d1ang:mass-census}
\end{equation}
In the open block the multiplicities for each pair $(l,m)$ are
\begin{equation}
 \begin{array}{c|rrrrr}
 l&0&1&2&3&4\\\hline
 m=-2&1&0&1&0&1\\m=-1&0&1&0&1&0\\
 m=0&0&0&3&0&1\\m=1&0&1&0&1&0\\m=2&1&0&1&0&1
 \end{array}.
 \label{d1ang:open-census}
\end{equation}
The fourteen angular components of the open block include a single
fast ground state at $(n,l,m)=(0,0,-2)$. Its oscillator wavefunction
is a Gaussian. The gap to the first excitation is $2r$. Including
all three R-spin polarizations gives three ground states with the
same gap.

Subtracting \eqref{d1ang:open-census} from \eqref{d1ang:mass-census}
gives the multiplicities in the closed block. Its lowest fast energy
is $2r$, attained at $n=0$ with $(l,m)=(1,-1)$ or $(2,-2)$.

\section{An absolutely continuous Coulomb channel}
\label{sec:d1-ac}

At large separation we expect the D0-brane to move freely in the
five directions transverse to the D4-brane, with the stretched
strings in their ground state. The difficulty is that this ground
state depends on the separation. As outlined in
Section~\ref{sec:wave-maps}, we include the leading admixtures of
excited string states in the wavefunction. This will allow us to
construct exact scattering states that approach a free radial
packet times the fast ground state in the distant past or future.

There is one fast ground state for each of the three polarizations
of the R-spin triplet. After absorbing the radial measure, the free
packets therefore belong to
$\mathcal H_{\rm free}=L^2((0,\infty),dr;V_1)$.
We first consider one D4-brane and extend the argument to several
D4-branes in Section~\ref{sec:singlet-scattering}.

\begin{theorem}[Positive-energy scattering channel]
\label{d1:ac-theorem}
The incoming and outgoing wave operators map free radial packets
in $\mathcal H_{\rm free}$ into the open block $\mathcal H_{t,o}$ and preserve
inner products. Evolving a free packet on the half-line with
Dirichlet boundary condition at $r=0$ and then applying either map
gives the same state as applying the map first and evolving with
$H_{t,o}$. The resulting states have absolutely continuous energy
distributions. In particular,
$\sigma_{\rm ac}(H_{t,o})=[0,\infty)$.
\end{theorem}

\subsection{Rescaling the oscillator coordinates}

We work in the open block of $t$, using the angular basis with
Gram matrix $G$. The matrices $X,Y,K_x,K_q$ in \eqref{d1:radial}
are Hermitian in the inner product defined by $G$. Their angular construction and
fast spectrum are given in Appendix~\ref{sec:d1-angular}.
The width of the oscillator ground state in the $q$ directions
decreases as $r^{-1/2}$. We rescale the radial coordinate $y=|q|$
so that the Gaussian has a fixed width. At the same time we absorb
the $r$ dependence of the measure $r^4y^3dr\,dy$ by setting
\begin{equation}
 z=\sqrt r\,y,\qquad (Uu)(r,z)=r\,u(r,z/\sqrt r),\qquad
 \widetilde H=UH_{t,o}U^{-1},\quad D(\widetilde H)=UD(H_{t,o}).
 \label{d1ac:unitary}
\end{equation}
Since $y^3dy=r^{-2}z^3dz$ at fixed $r$, $U$ preserves the norm
when we use the measure $dr\,z^3dz$ and the same angular inner
product. It commutes with the projector $P_{t,o}$ onto the open block.
No new boundary condition is imposed by this transformation.
Differentiating with respect to $r$ at fixed $y$ also differentiates
$z$, with $\partial_r z=z/(2r)$. This accounts for the plus sign
in the combination $\partial_r+\mathcal D/r$ below. With
$\mathcal D=1+(z/2)\partial_z$, we find
\begin{align}
 U\partial_rU^{-1}&=\partial_r+(\mathcal D-2)/r,\nonumber\\
 U(\partial_r^2+4r^{-1}\partial_r)U^{-1}
   &=(\partial_r+\mathcal D/r)^2-2/r^2,\qquad
 \mathcal D^*=-\mathcal D.
 \label{d1ac:connection}
\end{align}
Indeed $(z\partial_z)^*=-z\partial_z-4$, and the closure of
$\mathcal D$ generates the unitary dilations
$v(z)\mapsto e^s v(e^{s/2}z)$. For smooth wavefunctions supported
away from $r=0$, the transformed Hamiltonian is
\begin{align}
 \widetilde H&=-\tfrac12(\partial_r+\mathcal D/r)^2
                   +rK_0+r^{-1/2}V+r^{-2}W,\label{d1ac:normal}\\
 K_0&=-\tfrac12(\partial_z^2+3z^{-1}\partial_z)
                   +K_q/(2z^2)+z^2/2+X,\nonumber\\
 V&=zY,\qquad W=I+K_x/2+z^4/8.\nonumber
\end{align}
The identity term in $W$ comes from the $-2/r^2$ in
\eqref{d1ac:connection}. It is the contribution of the radial
measure in five dimensions to the kinetic energy.

By Appendix~\ref{sec:d1-angular}, the eigenvalues of $K_0$ are
$2n+l+2+m$, where $n$ is the radial oscillator quantum number,
$l$ is the harmonic degree in $q$ and $m$ is an eigenvalue of $X$.
For each R-spin polarization there is one zero-energy state at
$(n,l,m)=(0,0,-2)$. All other eigenvalues are at least two.
Thus the projector $P_0$ onto the ground states of $K_0$ has rank
three and
\begin{equation}
 K_0\ge0,\qquad Q_0=I-P_0,\qquad K_0Q_0\ge2Q_0.
 \label{d1ac:gap}
\end{equation}
The full Hamiltonian $\widetilde H$ mixes these ground states with
excited states. In our angular basis the neutral fermion ground
state has coefficients $c=(-e_0+e_{12})/2$, with $c^*Gc=1$,
$Xc=-2c$ and $P_{t,o}c=c$. For one R-spin polarization set
$\varphi(z)=\sqrt2 e^{-z^2/2}c$. Its norm is one since
$\int_0^\infty2z^3e^{-z^2}dz=1$. R-symmetry rotations give the
other polarizations. Taking expectation values in $\varphi$ gives
\begin{align}
 \langle z^2\rangle&=2,\quad\langle z^4\rangle=6,
 \quad\langle K_x\rangle=2,\nonumber\\
 \mathcal D\varphi&=(1-z^2/2)\varphi,\quad
 \|\mathcal D\varphi\|^2=\tfrac12,\quad
 P_0V\varphi=P_0\mathcal D\varphi=0.
 \label{d1ac:moments}
\end{align}
Projecting the Hamiltonian onto the fast ground state gives, for
a radial wavefunction $f$,
\[
 \langle\varphi,\widetilde H(\varphi f)\rangle
 =-\tfrac12 f''+
 \frac{\langle W\rangle+\tfrac12\|\mathcal D\varphi\|^2}{r^2}f
 =-\tfrac12 f''+\frac{3}{r^2}f.
\]
Here the inner product is over the fast and angular variables.
We have $\langle W\rangle=1+2/2+6/8=11/4$. Differentiating the
oscillator ground state contributes the remaining $1/4$ to the
coefficient of $1/r^2$.

Virtual transitions to excited states change this coefficient.
The Yukawa coupling creates one oscillator quantum and either adds
a fermion to an empty level or removes one from a filled level.
Each excitation costs $r$. Explicitly, the angular matrices of
Appendix~\ref{sec:d1-angular} give
\[
 XYc=-Yc,\qquad (Yc)^\dagger G(Yc)=2.
\]
Thus $V\varphi$ has $(n,l,m)=(0,1,-1)$ and
$\|V\varphi\|^2=2\langle z^2\rangle=4$. The change in the width
of the Gaussian gives the state $\mathcal D\varphi$ with
$(n,l,m)=(1,0,-2)$. Both are eigenstates of $K_0$ with eigenvalue
two. We therefore define the two corrections
\begin{align}
 a&=-K_0^{-1}Q_0V\varphi=-\tfrac12 V\varphi,\nonumber\\
 b&=K_0^{-1}Q_0\mathcal D\varphi
     =\tfrac12(1-z^2/2)\varphi.
 \label{d1ac:correctors}
\end{align}
The inverse of $K_0$ here acts only on the excited states. Both
$a$ and $b$ are polynomials times a Gaussian in the open block.
Their factors of $z^l$ match the angular harmonics at $q=0$.
Consequently they remain square integrable under all the
differentiations and multiplications by powers of $z$ used below.

\subsection{Constructing the scattering wavefunction}

The free radial Hamiltonian is $h_{\rm free}=-\partial_r^2/2$ with
Dirichlet boundary condition $f(0)=0$. Its domain is
$H^2(0,\infty;V_1)\cap H_0^1(0,\infty;V_1)$. Under the sine
transform it acts by multiplication by $k^2/2$.

Of the terms in $\widetilde H(\varphi f)$ that mix the ground state
with excited states, two fall off more slowly than $1/r^2$. The Yukawa coupling
gives $r^{-1/2}V\varphi f$ and the radial kinetic energy gives
$-r^{-1}\mathcal D\varphi f'$. To cancel each term we divide it
by the excitation energy $2r$ and reverse its sign. We also
introduce a smooth cutoff $0\le\chi\le1$, zero for $r\le1$ and
one for $r\ge2$, so that we only use the asymptotic wavefunction
away from the origin. This gives
\begin{equation}
 Lf=\varphi f+r^{-3/2}af+r^{-2}bf',\qquad Jf=\chi Lf.
 \label{d1ac:identification}
\end{equation}
We first take packets whose sine transform is smooth and supported
in a finite momentum interval $0<k_1\le k\le k_2$.
For a freely evolving packet $f_t=e^{-ith_{\rm free}}f$, the error
in the Schr\"odinger equation is
\[
 (\widetilde H-i\partial_t)Jf_t=Rf_t,\qquad
 R=\widetilde HJ-Jh_{\rm free}.
\]
We need to bound the entire
error, including its components in the excited states.

Set $T=W+(\mathcal D-\mathcal D^2)/2$. For a fixed transverse
wavefunction $d$, the product rule gives
\begin{align}
 &\widetilde H[r^{-p}df^{(j)}]-r^{-p}d(h_{\rm free}f)^{(j)}\nonumber\\
 &\quad=r^{1-p}K_0df^{(j)}+r^{-p-1/2}Vdf^{(j)}\nonumber\\
 &\qquad+r^{-p-2}\bigl(T+p\mathcal D-p(p+1)/2\bigr)df^{(j)}
        +r^{-p-1}(p-\mathcal D)df^{(j+1)}.
 \label{d1ac:leibniz}
\end{align}
Using $K_0a=-V\varphi$ and $K_0b=\mathcal D\varphi$ cancels the
two terms identified above. Before applying the cutoff we are left with
\begin{align}
 (\widetilde HL-Lh_{\rm free})f={}&r^{-2}C_0f+r^{-5/2}C_1f'
                   +r^{-3}C_2f''\nonumber\\
                   &+r^{-7/2}C_3f+r^{-4}C_4f',\label{d1ac:residual}\\
 C_0&=T\varphi+Va,\quad C_1=(3/2-\mathcal D)a+Vb,\nonumber\\
 C_2&=(2-\mathcal D)b,\quad C_3=(T+3\mathcal D/2-15/8)a,\nonumber\\
 C_4&=(T+2\mathcal D-3)b.\nonumber
\end{align}
Projecting $Va$ in $C_0$ onto $\varphi$ gives the contribution
from a virtual transition out of the ground state and back,
\[
 \frac{\langle\varphi,Va\rangle}{r^2}
 =-\frac{\langle V\varphi,K_0^{-1}V\varphi\rangle}{r^2}
 =-\frac{\|V\varphi\|^2}{2r^2}=-\frac{2}{r^2}.
\]
Adding this to $3/r^2$ leaves $1/r^2$, precisely the radial
potential for a free scalar in five dimensions after absorbing
the measure $r^4dr$. This determines the leading contribution in
the ground state. The excited components of \eqref{d1ac:residual}
are still present. Including them and the derivatives of the cutoff
gives the bound
\begin{align}
 \|Rf\|\le{}&c_0\|\chi r^{-2}f\|+c_1\|\chi r^{-5/2}f'\|
                    +c_2\|\chi r^{-3}f''\|\nonumber\\
 &+c_3\|\chi r^{-7/2}f\|+c_4\|\chi r^{-4}f'\|
      +\sum_{j=0}^2 Z_j\|\one_{[1,2]}f^{(j)}\|,
 \label{d1ac:bound}
\end{align}
where $c_j=\|C_j\|$ are finite. Their values and explicit cutoff constants
$Z_j$ are in Appendix~\ref{sec:d1-scattering-estimates}.

For the smooth momentum profiles chosen above, $f_t$ and all its
derivatives decrease faster than any power of $r$ at fixed time.
The wavefunction $Jf_t$ vanishes near
$r=0$ and has regular polynomial--Gaussian transverse factors.
Multiplication by $\rho(r/R)\eta(z^2/S^2)$ and pullback by $U^{-1}$
give compact smooth Cartesian physical vectors in the same open block.
The Gaussian decay in $z$ and rapid decay in $r$ ensure that the
terms from commuting the Hamiltonian through the cutoffs tend to
zero in norm. This includes the commutator of $rK_0$ with the
transverse cutoff (Appendix~\ref{sec:d1-scattering-estimates}). Thus
the approximation converges in the graph norm defined in
Appendix~\ref{sec:d1-domains-weyl}. By
Theorem~\ref{d1:domains}, $Jf_t\in D(\widetilde H)$ and the
calculation above gives the action of $\widetilde H$ on this state.

The restriction on momenta lets us control the derivative in $J$.
The sine and cosine transforms give $\|f^{(j)}\|\le k_2^j\|f\|$.
Since $\chi$ vanishes near the origin,
$\|Jf\|\le(1+\|a\|+k_2\|b\|)\|f\|$, and \eqref{d1ac:bound}
similarly bounds $\|Rf\|$ by a constant times $\|f\|$.
These estimates also control $\widetilde HJf=Jh_{\rm free}f+Rf$,
including the third derivative in $Jh_{\rm free}f$. Free evolution
preserves the momentum interval, so we can differentiate in norm
to obtain
\begin{equation}
 \frac{d}{dt}\bigl(e^{it\widetilde H}Je^{-ith_{\rm free}}f\bigr)
       =i e^{it\widetilde H}R e^{-ith_{\rm free}}f.
 \label{d1ac:cook}
\end{equation}

\subsection{Incoming and outgoing scattering states}

The idea behind Cook's argument is that if $\|Rf_t\|$ is integrable
in time, the error accumulated after any sufficiently late time
can be made arbitrarily small. The same reasoning applies in the
distant past. A free packet with momenta bounded away from zero
travels to separations of order $|t|$. We therefore expect a term
of order $1/r^2$ to give an integrable error. The $r^{-1/2}$ and
$r^{-1}$ terms cancelled by the two corrections in
\eqref{d1ac:identification} would have decayed too slowly for
this argument.

To make this precise, let $g\in C_c^\infty((k_1,k_2);V_1)$ be
the sine transform of $f$. The packet $f_t$ contains both
phases $\epsilon kr-tk^2/2$, $\epsilon=\pm1$. If $T_t=|t|$ and
$0\le r\le k_1T_t/2$, their momentum gradients have magnitude at
least $k_1T_t/2$ for both signs of time. Repeated integration by parts
there, combined with global derivative norms in the remaining region,
gives the quantitative estimate
\begin{equation}
 \|\one_{r\ge1}r^{-p}f_t^{(m)}\|
 \le (2/k_1)^p k_2^m\|g\|T_t^{-p}
         +\sqrt{k_1/2}\,S_{Nm}T_t^{1/2-N}.
 \label{d1ac:propagation}
\end{equation}
We derive the constants $S_{Nm}$ and the bound for $1\le r\le2$ in
Section~\ref{sec:d1-scattering-estimates}. Taking $N=3$ makes every
term of \eqref{d1ac:bound} integrable as $t\to\pm\infty$. The radial
weights have $p\ge2$, the contribution from $r\le k_1T_t/2$ is
$O(T_t^{-5/2})$, and the cutoff error is $O(T_t^{-3})$. On finite
time intervals we use the momentum bound preceding \eqref{d1ac:cook}.

We can now use Cook's argument. By \eqref{d1ac:cook}, the norm of
the difference between the comparison states at two times $t_1<t_2$
is bounded by $\int_{t_1}^{t_2}\|R e^{-ith_{\rm free}}f\|\,dt$. This integral
tends to zero as both times tend to $+\infty$ or both tend to
$-\infty$. We have therefore proved the existence of the limits
\begin{equation}
 \Omega_\pm f=\lim_{t\to\pm\infty}
                     e^{it\widetilde H}Je^{-ith_{\rm free}}f
 \label{d1ac:limits}
\end{equation}
in norm for this dense class of packets.

The two corrections were needed to prove convergence, but both
vanish in norm at early and late times. Indeed,
\eqref{d1ac:propagation} gives
\[
 \|\chi r^{-3/2}af_t\|\longrightarrow0,\qquad
 \|\chi r^{-2}bf_t'\|\longrightarrow0.
\]
We can therefore replace $J$ in \eqref{d1ac:limits} by the simpler
map $J_0f=\chi\varphi f$. Since the probability of finding the free
packet in $0\le r\le2$ tends to zero, $\|J_0f_t\|\to\|f\|$.
Thus $\|\Omega_\pm f\|=\|f\|$.

The map $J_0$ contains no derivative and satisfies
$\|J_0f\|\le\|f\|$ on all of $\mathcal H_{\rm free}$. Both time
evolutions are unitary, so the same bound holds uniformly in $t$
for $e^{it\widetilde H}J_0e^{-ith_{\rm free}}$. Approximating an
arbitrary free packet by the smooth packets used above now gives
\[
 \Omega_\pm f=\lim_{t\to\pm\infty}
 e^{it\widetilde H}J_0e^{-ith_{\rm free}}f,\qquad
 f\in\mathcal H_{\rm free}.
\]
The limits preserve norms and hence inner products.

Shifting the time variable in the limit gives
$e^{-is\widetilde H}\Omega_\pm=\Omega_\pm e^{-ish_{\rm free}}$.
The spectral theorem then gives, for every Borel set of energies $A$,
\begin{equation}
 E_{\widetilde H}(A)\Omega_\pm=\Omega_\pm E_{h_{\rm free}}(A),\qquad
 \|E_{\widetilde H}(A)\Omega_\pm f\|^2
                    =\|E_{h_{\rm free}}(A)f\|^2.
 \label{d1ac:measures}
\end{equation}
Thus an energy measurement on $\Omega_\pm f$ has the same
probability distribution as on the free packet $f$. In particular
this distribution is absolutely continuous. The scattering states
obtained from either map form a closed subspace invariant under
time evolution in both directions. Within it the dynamics is
unitarily equivalent to free radial motion with three R-spin
polarizations. The free radial Hamiltonian has absolutely continuous
spectrum $[0,\infty)$, and $H_{t,o}$ is nonnegative. The physical
wave operators $U^{-1}\Omega_\pm$ therefore establish
Theorem~\ref{d1:ac-theorem} and the assertion
about the absolutely continuous spectrum in
Theorem~\ref{d1:main-theorem}.
The eigenvectors constructed in Section~\ref{sec:d1-infinite} are
orthogonal to this channel. We have exhibited three scattering
polarizations. Whether these exhaust the absolutely continuous
subspace remains open. The argument also leaves open the behavior
at threshold and the possible presence of singular continuous
spectrum.

\subsection{Estimates for the wave operators}
\label{sec:d1-scattering-estimates}
\minorheading{Norms of the correction terms}

Every transverse vector in \eqref{d1ac:correctors} and
\eqref{d1ac:residual} is a finite polynomial--Gaussian in the original
$G$ metric. The identities reduce to angular pairings and
$\int_0^\infty2z^{3+2j}e^{-z^2}dz=(j+1)!$. They give
\begin{align}
 (c_0^2,c_1^2,c_2^2,c_3^2,c_4^2)&=(29/2,7,3/4,5,9/4),\nonumber\\
 A=\|a\|=1,\quad B_1=\|b\|&=1/(2\sqrt2),\quad
 d_0=\|\mathcal D\varphi\|=1/\sqrt2,\nonumber\\
 d_a=\|\mathcal Da\|&=\sqrt3/2,\qquad
 d_b=\|\mathcal Db\|=1/2.
 \label{d1ace:norms}
\end{align}
Only their finiteness is needed for Cook's theorem. With
$B=\partial_r+\mathcal D/r$, the cutoff error is exactly
\begin{align}
 [\widetilde H,\chi]Lf&=-\chi'BLf-\tfrac12\chi''Lf,\nonumber\\
 BLf={}&[r^{-1}\mathcal D\varphi
              +r^{-5/2}(\mathcal D-3/2)a]f\nonumber\\
 &+[\varphi+r^{-3/2}a+r^{-3}(\mathcal D-2)b]f'
              +r^{-2}bf''.
 \label{d1ace:commutator}
\end{align}
It is supported on $[1,2]$. For $M_j=\|\chi^{(j)}\|_\infty$,
triangle inequalities give the following constants in \eqref{d1ac:bound}. We find
\begin{align}
 Z_0&=M_1(d_0+3A/2+d_a)+M_2(1+A)/2,\nonumber\\
 Z_1&=M_1(1+A+2B_1+d_b)+M_2B_1/2,\qquad Z_2=M_1B_1.
 \label{d1ace:cutoff-constants}
\end{align}
This bounds the error in all fast states, including the excited states.

\minorheading{Approximation in the graph norm}

As in Appendix~\ref{sec:d1-domains-weyl}, we must approximate both
the wavefunction and the result of acting on it with the Hamiltonian.
Take smooth cutoffs $\rho(r/R)$ and $\eta(z^2/S^2)$, equal to one
on increasing compact sets and zero outside larger compact sets, and
multiply $Jf_t$ by their product. Under $U^{-1}$ the transverse cutoff
is $\eta(ry^2/S^2)$. On the exterior support of $\chi$ it is smooth
in Cartesian coordinates, including $q=0$, and both radii are bounded.
The factors $\varphi,a,b$ have matching harmonic radial powers, so the
pullbacks are compact smooth physical vectors. These scalar cutoffs
commute with the angular projection and the Gauss action.

For the radial cutoff, $[\widetilde H,\rho]
=-\rho'B-\rho''/2$ with derivatives in $r$. Acting on $Jf_t$, this
commutator gives a state whose norm tends to zero by the rapid decay
of the radial packet and the finiteness of the transverse moments. For the
transverse cutoff, multiplication terms commute and
\begin{align}
 [rK_0,\eta]d
   &=-r\{\eta'\partial_zd
                +(\eta''+3\eta'/z)d/2\},\nonumber\\
 [-B^2/2,\eta]&=-\tfrac12\bigl(B[B,\eta]+[B,\eta]B\bigr),\qquad
 [B,\eta]=\frac{z}{2r}\partial_z\eta .
 \label{d1ace:graph-commutators}
\end{align}
Here $\eta',\eta''$ are $z$ derivatives of $\eta(z^2/S^2)$.
All commutator terms are finitely many derivatives and polynomial
multipliers of fixed polynomial--Gaussians. Their support escapes to
$z\sim S$. Gaussian tails control every such transverse norm.
The extra $r$ in the first line is controlled by the radial Schwartz
profiles. For fixed radial cutoff, let $S\to\infty$, then let
$R\to\infty$, and choose a diagonal sequence. Both the wavefunctions and the results of acting on them with the
Hamiltonian converge in $L^2$, with the cutoff commutators tending
to zero. Thus $Jf_t$ belongs to the domain inherited from the
Cartesian Hamiltonian in \eqref{d1ac:unitary}. No global $H^2\cap D(V)$ formula or
new exterior self-adjoint extension is assumed.

\minorheading{Free radial propagation at early and late times}

The exact sine representation is
\begin{equation}
 f_t^{(m)}(r)=\frac1{i\sqrt{2\pi}}
 \sum_{\epsilon=\pm1}\epsilon\int_{k_1}^{k_2}
 (\epsilon ik)^m e^{i\epsilon kr-itk^2/2}g(k)\,dk.
 \label{d1ace:sine}
\end{equation}
Put $T_t=|t|$, $v=r/T_t$, and $\tau=\operatorname{sgn}t$.
For $0\le v\le k_1/2$ both denominators
$\epsilon v-\tau k$ have absolute value at least $k_1/2$.
Define the amplitude operator
$\mathcal I_{\epsilon,\tau,v}a
=-\partial_k[a/(\epsilon v-\tau k)]$ and the finite constants
\begin{equation}
 S_{Nm}=\frac1{\sqrt{2\pi}}\sum_{\epsilon=\pm1}
 \max_{\tau=\pm1}\sup_{0\le v\le k_1/2}
 \int_{k_1}^{k_2}
 |\mathcal I_{\epsilon,\tau,v}^{N}[(\epsilon ik)^mg(k)]|\,dk.
 \label{d1ace:constants}
\end{equation}
Compact support removes endpoint terms. The $j$th derivative of a
reciprocal denominator is bounded by $j!(2/k_1)^{j+1}$, so these
constants are controlled by finitely many $L^1$ amplitude-derivative
norms. Integration by parts $N$ times gives
$|f_t^{(m)}(r)|\le S_{Nm}T_t^{-N}$ in the low-radius region,
for both branches and both signs of time. Its interval length is at
most $k_1T_t/2$. On the complementary region,
$r^{-p}\le(2/k_1)^pT_t^{-p}$ and
$\|f_t^{(m)}\|\le k_2^m\|g\|$. For $p>0$ and
$T_t\ge2/k_1$ this proves \eqref{d1ac:propagation}. For
$T_t\ge4/k_1$, also
\begin{equation}
 \|\one_{[1,2]}f_t^{(m)}\|\le S_{Nm}T_t^{-N}.
 \label{d1ace:annulus}
\end{equation}
With $N=3$, all five terms in \eqref{d1ac:residual} and the error
from the cutoff are integrable in time. The same estimates with
$p=3/2$ and $p=2$ give $\|(J-J_0)f_t\|\to0$. The bound at small
$r$ also implies $\|\one_{[0,2]}f_t\|\to0$. Both conclusions hold
for the incoming and outgoing packets.

\subsection{The flavor-singlet channel for several D4-branes}
\label{sec:singlet-scattering}

We return to the notation of Section~\ref{sec:singlet-embedded}.
Here $n=N_f$ is the number of D4-branes and $s=|q|$ is the radial
coordinate in the $4n$ hypermultiplet directions. Recall that
$w=\xi\Omega_n(\widehat x)$ is the angular state of the separated
branes with the highest R-spin projection. The projector $\Pi_n$
selects the angular subspace generated from $w$ by the operators
in \eqref{eq:singlet-coefficients}, including the whole R-spin
triplet and arbitrary radial wavefunctions. This subspace can now
involve arbitrarily high harmonics. To prove
Theorem~\ref{thm:singlet-embedded} we must show that the Hamiltonian
preserves this subspace and that it contains the Coulomb scattering
states. Neither step requires a finite angular basis.

First, on annuli in $r,s$ the projection $\Pi_n$ preserves angular
smoothness since it commutes with both sphere Laplacians. It
commutes with radial derivatives and with the Hamiltonian by
\eqref{eq:singlet-coefficients}. Tests supported away from both
axes are a graph core. Indeed, in codimension $D>4$ cutting out
a ball of radius $\epsilon$ costs $O(\epsilon^{D/2-2})$ in the
$L^2$ norm of second derivatives on a compact smooth test. For
$D=4$ use a smooth transition in $\log s$ between $\epsilon^2$
and $\epsilon$. Its second derivatives are bounded by
$C/(s^2|\log\epsilon|)$, with norm $O(|\log\epsilon|^{-1/2})$.
First derivatives cost less. Apply the two cutoffs successively
to smooth Cartesian test functions. Passing to the limit in the
graph norm shows that $\Pi_n$ preserves $D(H_n)$ and commutes with
$H_n$ there.

For the wave operators it is convenient to keep all $4n$ real
components of $z=\sqrt r\,q$. The measure $r^4dr\,d^{4n}q$
becomes $r^{4-2n}dr\,d^{4n}z$, so multiply the transformed
wavefunction by $r^{2-n}$. With $\mathcal D_n=n+z\cdot\nabla_z/2$
the analogue of \eqref{d1ac:connection} gives
\begin{align}
 \widetilde H_n
 &=-\tfrac12(\partial_r+\mathcal D_n/r)^2
   +rK_n+r^{-1/2}V_n+r^{-2}W_n,\nonumber\\
 K_n&=\tfrac12(-\Delta_z+|z|^2)+M,\qquad V_n=Y(z),\qquad
 W_n=1-\tfrac12\Delta_{S^4}+U_4(z).
 \label{eq:singlet-dilation}
\end{align}
For the highest weight state put
$\varphi_n=\pi^{-n}\exp(-|z|^2/2)w$ with Lebesgue measure in $z$
and normalized measure on $S^4$. Then $K_n\varphi_n=0$ and
\[
 K_nV_n\varphi_n=2V_n\varphi_n,\qquad
 K_n\mathcal D_n\varphi_n=2\mathcal D_n\varphi_n .
\]
The excitation energy in both cases is $2r$, independently of $n$.
Each term in $V_n$ excites just one hypermultiplet. It creates one
oscillator quantum of energy $r$ and either adds a fermion to an
empty level or removes one from a filled level, also at a cost of
$r$. All other hypermultiplets remain in their ground states.
The state $\mathcal D_n\varphi_n=(n-|z|^2/2)\varphi_n$ contains
two oscillator quanta. The constant $n$ cancels the ground state
component since $\langle |z|^2\rangle=2n$. Thus for each R-spin
polarization the corrected wavefunction is
\begin{equation}
 J_nf=\chi\left(\varphi_n f
       -\tfrac12r^{-3/2}V_n\varphi_n f
       +\tfrac12r^{-2}\mathcal D_n\varphi_n f'\right).
 \label{eq:singlet-wave}
\end{equation}
All three terms lie in the subspace selected by $\Pi_n$. In
particular, the angular part of $V_n$ is one of the operators
in \eqref{eq:singlet-coefficients}. The three terms are polynomials
times a Gaussian in $z$ with
smooth $x$ angular coefficients. In particular the quartic
$U_4(z)$ acts on them with finite norm even though it depends
on the angles.

The Leibniz identity \eqref{d1ac:leibniz} now gives exactly the
powers of $r$ in \eqref{d1ac:residual}, with finite constants
depending on $n$. The graph approximation uses the same cutoffs
in $r$ and $|z|^2$, with $4n-1$ replacing $3$ in the radial
Laplacian in \eqref{d1ace:graph-commutators}. Gaussian tails
again control the transverse commutator. Thus the bound
\eqref{d1ac:bound} and the propagation estimate
\eqref{d1ac:propagation} give isometric incoming and outgoing
maps by the preceding argument. The absolutely continuous spectrum
in this block is $[0,\infty)$ by nonnegativity and closedness. We have
used only scattering along the Coulomb branch.

\section{Large spin for a single D4-brane}
\label{sec:d1-scaling}

To prove \eqref{d1:scaling-laws}, we construct trial states with the
quantum numbers in \eqref{d1:scaling-families} and bound the energy
from below for all states in each sector. The lower bounds show that
mixing of oscillator levels by the Yukawa interaction cannot change
the leading large-spin behavior.

\minorheading{Allowed angular momenta and physical states}

On physical states the Hamiltonian in \eqref{d1:hamiltonian} takes
the form
\begin{equation}
 \begin{gathered}
 \HphysOp=T_x+H_{\rm osc}(r)+rM(\widehat x)+Y(q)+y^4/8,\\
 H_{\rm osc}(r)=-\tfrac12\Delta_q+\tfrac12r^2y^2,\qquad
 M(\widehat x)\ge-2,\qquad Y(q)\ge-4y.
 \end{gathered}
 \label{d1scale:full-form}
\end{equation}
Here $x\in\RR^5$, $q\in\RR^4$, $y=|q|$ and
$T_x=-\Delta_x/2$. We understand this equality and the bounds below
as statements about quadratic forms. The term
$rM(\widehat x)$ is linear in $x$ and vanishes at the origin.
The fermion states transform as
\begin{equation}
 \begin{split}
 \mathcal F_\lambda&=(\mathbf5,V_0)\oplus(\mathbf4,V_{1/2})
                         \oplus(\mathbf1,V_1),\\
 \mathcal F_\psi|_{N_\psi=0,1,2,3,4}
                    &=\mathbf1,\mathbf4,\mathbf1\oplus\mathbf5,
                       \mathbf4,\mathbf1.
 \end{split}
 \label{d1scale:fermions}
\end{equation}
Here $V_t$ denotes R-spin $t$, $\mathbf4=(\tfrac12,\tfrac12)$ and
$\mathbf5=(1,0)$. The $\psi$ fermions are R-symmetry singlets.
As in Appendix~\ref{sec:d1-angular}, the degree-$\ell_q$ harmonics
on $S^3_q$ carry spin $\ell_q/2$ under each of the two $\SU(2)$
factors. One acts by R-symmetry rotations. The orbital gauge
generator $W_{12}+W_{34}$ is twice a Cartan generator of the other.
Gauss' law fixes its eigenvalue $m$ to be
\begin{equation}
 m=N_\psi-2,\qquad |N_\psi-2|\le\ell_q,\qquad
 \ell_q\equiv N_\psi\pmod2.
 \label{d1scale:gauss}
\end{equation}
Fixing $m$ leaves one multiplet of R-spin $\ell_q/2$. Since the
$\lambda$ fermions carry at most one unit of R-spin, a total R-spin
$j$ requires $2j-2\le\ell_q\le2j+2$.
For radial quantum number $n_q\ge0$, we have $N_B=\ell_q+2n_q$, so
\begin{equation}
 H_{\rm osc}(r)=r(N_B+2)\ge2jr.
 \label{d1scale:all-levels}
\end{equation}
A degree-$k_x$ spherical harmonic in $x$ transforms in the
$(k_x,0)$ representation of $\Spin(5)$. By \eqref{d1scale:fermions}
the fermions can contribute at most two units to the first component
of the highest weight. Thus $L\le k_x+2$. Conversely, coupling the
total representation $(L,0)$ to the conjugate fermion representation
must allow us to recover $(k_x,0)$, so $k_x\le L+2$. With
$\kappa_L=\max(0,L-2)$, the centrifugal barrier gives
\begin{equation}
 \tfrac12\|\nabla_xu\|^2
 \ge\int\frac{\kappa_L(\kappa_L+3)}{2r^2}|u|^2.
 \label{d1scale:centrifugal}
\end{equation}
Projecting onto a fixed orbital angular momentum preserves the total
quantum numbers. Both bounds therefore hold even when $\HphysOp$
mixes different orbital angular momenta or oscillator levels. Since
R-symmetry acts only on $q$ and $\lambda$, the oscillator bound
\eqref{d1scale:all-levels} holds at each fixed $x\ne0$ and can be
integrated over $x$.

To construct a physical state of R-spin $j$, set
$p(q)=(q_1-iq_2)(q_3+iq_4)$. This polynomial is antiholomorphic in
$q_1+iq_2$ and holomorphic in $q_3+iq_4$, so $p^a$ is harmonic for
every nonnegative integer $a$. The two factors have opposite gauge
charges. Each contributes $1/2$ to the eigenvalue of
$L_R^1=-\tfrac12(W_{12}-W_{34})$, the orbital part of $J_R^1$.
Thus $p^{j-1}$ is gauge invariant and has the highest magnetic
quantum number $j-1$ allowed at degree $2j-2$. The $\lambda$ vacuum
$\xi=|0_\lambda\rangle$ supplies the remaining unit of R-spin.
It is the highest weight state of the transverse scalar R-triplet.
With the normalized
neutral scalar $\eta=(w_{12}+w_{34})/\sqrt2$ and
$w_{ab}=v_av_b|0_\psi\rangle$ from Appendix~\ref{sec:d1-domains-weyl},
\begin{equation}
 u_{j,\alpha,\beta}
 =c_{j,\alpha,\beta}\,p^{j-1}
 e^{-\alpha r^2/2-\beta y^2/2}\xi\otimes\eta,
 \qquad \alpha,\beta>0,
 \label{d1scale:R-trial}
\end{equation}
is a transverse scalar of R-spin $j$. For $j=2$, multiplying this
state by a homogeneous harmonic polynomial of degree $L$ in $x$
gives a state in $((L,0),2)$. Both states obey Gauss' law and hence
the center constraint \eqref{d1:centers}. Their Gaussian decay lets
us cut them off at large $r$ and $y$ with arbitrarily small error
in the energy norm. Both families of sectors therefore contain
finite-energy states and, by Theorem~\ref{d1:compact-source}, have
discrete spectra.

\minorheading{Large R-spin}

The fermion mass term can lower the energy by as much as $2r$.
By \eqref{d1scale:all-levels}, a fraction $1/j$ of the oscillator
energy suffices to compensate for this contribution. For $j\ge2$,
\begin{equation}
 H_{\rm osc}+rM
 =(1-j^{-1})H_{\rm osc}+j^{-1}H_{\rm osc}+rM
 \ge(1-j^{-1})H_{\rm osc}.
\end{equation}
We keep the centrifugal barrier in the remaining oscillator energy
and the quartic potential, dropping the other nonnegative kinetic
and potential terms. Since $\ell_q\ge2j-2$, we obtain for smooth
physical states of compact support in this sector
\begin{equation}
 h[u]\ge\int\left(\frac{a_j}{y^2}+\frac{y^4}{8}-4y\right)|u|^2,
 \qquad
 a_j=(1-j^{-1})\frac{(2j-2)(2j)}2.
 \label{d1scale:R-form-lower}
\end{equation}
The elementary inequality $\epsilon y^4/8-4y\ge-6\epsilon^{-1/3}$,
with $\epsilon=1/j$, and minimization of
$a_j/y^2+(1-j^{-1})y^4/8$ give
\begin{equation}
 e_R(j)\ge\tfrac32j^{4/3}(1-j^{-1})^{5/3}-6j^{1/3}
 \ge\tfrac32j^{4/3}-\tfrac{17}{2}j^{1/3}.
 \label{d1scale:R-lower}
\end{equation}
The last step uses $(1-t)^{5/3}\ge1-5t/3$.
This bound holds even at small separation, where the
Born--Oppenheimer approximation breaks down.

For the normalized trial \eqref{d1scale:R-trial}, put $a=2j$.
Its moments are $\langle r^2\rangle=5/(2\alpha)$,
$\langle y^2\rangle=a/\beta$ and
$\langle y^4\rangle=a(a+1)/\beta^2$. The kinetic energies are
$5\alpha/4$ and $a\beta/2$. The identity $M_\mu\eta=-2e_\mu$,
$e_\mu\perp\eta$, makes the expectation value of the fermion mass
term vanish. Each Yukawa term changes $\lambda$ parity, so its
expectation also vanishes. The energy of the trial state is therefore
\begin{equation}
 \mathcal E_R(\alpha,\beta)
 =\frac{5\alpha}{4}+\frac{a\beta}{2}
   +\frac{5a}{4\alpha\beta}+\frac{a(a+1)}{8\beta^2}.
 \label{d1scale:R-quotient}
\end{equation}
Choosing $\beta=j^{1/3}$ and $\alpha=\sqrt2\,j^{1/3}$ proves
\begin{equation}
 e_R(j)\le\tfrac32j^{4/3}
       +\left(\tfrac14+\tfrac5{\sqrt2}\right)j^{1/3}.
 \label{d1scale:R-upper}
\end{equation}
Together with \eqref{d1scale:R-lower}, this proves the first law.

\minorheading{A lower bound at large transverse spin}

At fixed separation $r>0$, R-spin two requires at least two bosonic
oscillator quanta. The oscillator energy is therefore at least $4r$,
of which the hypermultiplet fermions can cancel at most $2r$. Thus
$K_r(\widehat x):=H_{\rm osc}(r)+rM(\widehat x)\ge2r$.
We can attain this lower bound by combining the $\lambda$ vacuum
$\xi$, the oscillator wavefunction $p(q)e^{-ry^2/2}$ and the
normalized ground state of the hypermultiplet fermions,
\begin{equation}
 \omega(\widehat x)=\frac{\eta+\widehat x^\mu e_\mu}{\sqrt2},\qquad
 M(\widehat x)\omega(\widehat x)=-2\omega(\widehat x),\qquad \|\omega(\widehat x)\|=1.
 \label{d1scale:mass-section}
\end{equation}
Here the five orthonormal states $e_\mu$ in
\eqref{d1dom:neutral-frame} satisfy $M_\mu e_\nu=-2\delta_{\mu\nu}\eta$.
The product state has $N_B=2$, $N_\psi=2$ and total R-spin two.
The factor $p(q)$ supplies one unit of R-spin, which we would lose
if we used the oscillator ground state. Restoring the remaining
terms in the Hamiltonian gives
\begin{equation}
 \HphysOp\ge T_x+2r-6
 \label{d1scale:global-lower}
\end{equation}
since
$y^4/8-4y+6=(y-2)^2(y^2+4y+12)/8\ge0$.

Together with the centrifugal barrier \eqref{d1scale:centrifugal},
\eqref{d1scale:global-lower} gives the correct leading behavior at
large $L$. However, the constant error of six is too large to
establish the $O(L^{-1/3})$ remainder in \eqref{d1:scaling-laws}.
To improve the estimate, we use a fraction $\epsilon$ of the
oscillator potential to control the Yukawa interaction. We bound
the remaining fraction $1-\epsilon$ of the oscillator Hamiltonian
below by $4(1-\epsilon)r$ and drop the unused kinetic energy and
the quartic potential. Completing the square gives, for $r>0$
and $0<\epsilon\le1$,
\begin{equation}
 \begin{split}
 K_r+Y+y^4/8
 &\ge(2-4\epsilon)r+\tfrac12\epsilon r^2y^2-4y\\
 &\ge(2-4\epsilon)r-\frac8{\epsilon r^2},\\
 \tfrac12\epsilon r^2y^2-4y
 &=\tfrac12\epsilon r^2
       \left(y-\frac4{\epsilon r^2}\right)^2
       -\frac8{\epsilon r^2}.
 \end{split}
 \label{d1scale:epsilon}
\end{equation}
Since we derived this inequality at fixed $x$, we can choose
$\epsilon$ separately at each $r$ without affecting the kinetic
energy in the $x$ directions.

For $L\ge8$, put $a_L=(L-2)(L+1)$ and
$R_L=(a_L/2)^{1/3}\ge3$. The function
$F_L(r)=a_L/(2r^2)+2r$ has global minimum $3R_L$ at $R_L$.
For $r<R_L/2$, \eqref{d1scale:global-lower} gives
$F_L(r)-6\ge5R_L-6\ge3R_L$.
For $r\ge R_L/2$, choose $\epsilon=\sqrt2\,r^{-3/2}$.
It is admissible since $\epsilon^2\le16/R_L^3\le16/27<1$.
The loss in \eqref{d1scale:epsilon} is then $8\sqrt2\,r^{-1/2}$.
Thus, at all radii,
\begin{equation}
 e_S(L)\ge3R_L-16R_L^{-1/2},\qquad L\ge8.
 \label{d1scale:piecewise-lower}
\end{equation}
We use different estimates in the two regions without cutting off
the wavefunction, so there is no extra kinetic energy from localization.

We can improve the coefficient of the error at large $L$ by choosing
$\epsilon=c/L$ independent of $r$. Combining
\eqref{d1scale:centrifugal} and \eqref{d1scale:epsilon} reduces
the coefficient of $1/(2r^2)$ by $16L/c$ and the coefficient of
$r$ by $4c/L$. After minimizing over $r$, the leading loss depends
on $c$ through $16/c+4c$, which is smallest at $c=2$.
With this choice we obtain, for $L\ge10$,
\begin{equation}
 h[u]\ge\int\left(\frac{L^2-9L-2}{2r^2}
                         +(2-8/L)r\right)|u|^2.
 \label{d1scale:constant-split}
\end{equation}
Both coefficients are positive in this range. Minimization yields
\begin{equation}
 e_S(L)\ge D_L:=\tfrac32(2-8/L)^{2/3}(L^2-9L-2)^{1/3},
 \qquad L\ge10.
 \label{d1scale:D}
\end{equation}
Recalling that $C=\tfrac32\,2^{2/3}$, we find
\begin{equation}
 \begin{split}
 \left(\frac{D_L}{CL^{2/3}}\right)^3
 &=1-17/L+86/L^2-128/L^3-32/L^4,\\
 D_L&=CL^{2/3}-17\,2^{-1/3}L^{-1/3}+O(L^{-4/3}).
 \end{split}
 \label{d1scale:D-expansion}
\end{equation}
We derived these inequalities for smooth physical wavefunctions
of compact support with the required quantum numbers. We can
approximate any finite-energy state in the same sector by such
wavefunctions in the energy norm. We first combine the inverse
square terms and, where necessary, add a constant to make the
resulting potential nonnegative. Fatou's lemma
(see footnote~\ref{fn:fatou}) then extends the bounds to the
limiting state. Combining the terms before taking the limit avoids
subtracting two potentially divergent expectation values.

\minorheading{An upper bound at large transverse spin}

Normalize a degree-$L$ spherical harmonic $Z_L$ on $S^4$ and set
\begin{equation}
 \Phi_r(q)=\frac{r^2}{\pi}p(q)e^{-ry^2/2},\qquad
 u=f(r)Z_L(\widehat x)\,\xi\otimes\omega(\widehat x)\,\Phi_r(q),
 \quad \int_0^\infty r^4|f|^2\,dr=1.
 \label{d1scale:S-trial}
\end{equation}
The oscillator wavefunction $\Phi_r$ has unit norm in $d^4q$.
As we saw in Appendix~\ref{sec:d1-domains-weyl}, $\omega$ is a
scalar under simultaneous rotations of $\widehat x$ and the
fermions. The entire transverse spin therefore comes from $Z_L$.
The trial state is gauge invariant and has quantum numbers
$((L,0),2)$. We find
\begin{equation}
 \begin{gathered}
 \langle y^2\rangle_r=4/r,\qquad \langle y^4\rangle_r=20/r^2,\\
 \langle\Phi_r,\partial_r\Phi_r\rangle=0,\qquad
 \|\partial_r\Phi_r\|^2=1/r^2,\\
 \omega^*d\omega=0,\qquad |\nabla_{S^4}\omega|^2=2.
 \end{gathered}
 \label{d1scale:trial-identities}
\end{equation}
The kinetic cross terms vanish. The Yukawa interaction takes the
trial state into states of opposite $\lambda$ parity, so its
expectation vanishes as well. The energy of the trial state is
\begin{equation}
 \mathcal E_S[f]=\int_0^\infty r^4\,dr\left[
  \tfrac12|f'|^2+
  \left(2r+\frac{L(L+3)/2+4}{r^2}\right)|f|^2\right].
 \label{d1scale:S-quotient}
\end{equation}
The extra four is the sum of $1/2$ from differentiating $\Phi_r$
with respect to $r$, $1$ from angular derivatives of $\omega$,
and $5/2$ from the quartic potential.
In flat $dr$ measure, $g=r^2f$ adds $1/r^2$ from the radial kinetic
Jacobian, giving numerator $L(L+3)/2+5$. We use the Cartesian
$r^4dr$ expression throughout. This is a trial quotient. The trial subspace
need not be invariant under $\HphysOp$, and coupling to other
channels can lower the energy.

Initially take $f$ smooth and supported away from zero. For
$f\propto r^Le^{-\alpha r^2/2}$ the derivative and quartic terms
near zero integrate as $O(r^{2L+2})\,dr$, and cutting off
$r<\delta$ costs $O(\delta^{2L+3})$ in the squared derivative norm.
After that cutoff, the tails in $q$ and the charge derivatives are
uniformly integrable on compact intervals in $r$. Cutoffs at large
$r$ and $|q|$ then give smooth physical wavefunctions that converge
in the energy norm. This justifies the Gaussian
trial without extending $\omega$ smoothly across the origin.

For this Gaussian, \eqref{d1scale:S-quotient} becomes
$A_L\alpha+2g_L\alpha^{-1/2}$, where
\begin{equation}
 A_L=\frac{L+5/2}{2}+\frac4{L+3/2},\qquad
 g_L=\frac{\Gamma(L+3)}{\Gamma(L+5/2)}.
 \label{d1scale:upper-data}
\end{equation}
Its minimum at $\alpha=(g_L/A_L)^{2/3}$ gives
\begin{equation}
 e_S(L)\le U_L:=3A_L^{1/3}g_L^{2/3},\qquad L\ge0.
 \label{d1scale:U}
\end{equation}
The gamma-ratio expansion and elementary expansion of $A_L$ are
\begin{equation}
 \begin{split}
 g_L&=L^{1/2}[1+9/(8L)+O(L^{-2})],\\
 A_L&=(L/2)[1+5/(2L)+O(L^{-2})],\\
 U_L&=CL^{2/3}+\tfrac{19}{4}2^{-1/3}L^{-1/3}+O(L^{-4/3}).
 \end{split}
 \label{d1scale:U-expansion}
\end{equation}
We can also bound the error explicitly at finite $L$. For our
Gaussian trial state,
\[
 \langle r\rangle=\frac{g_L}{\sqrt\alpha},\qquad
 \langle r^2\rangle=\frac{L+5/2}{\alpha}.
\]
By Cauchy--Schwarz, $\langle r\rangle^2\le\langle r^2\rangle$,
so $g_L\le\sqrt{L+5/2}$.
For $L\ge8$, $A_L(L+5/2)\le L^2/2+(7/2)L$, so the concave
cube-root tangent yields $U_L\le CL^{2/3}+7\,2^{-1/3}L^{-1/3}$.
For $t=1/L\le1/10$, the product in \eqref{d1scale:D-expansion}
is $P(t)\in(0,1)$ with $1-P(t)\le17t$. Hence
$1-P(t)^{1/3}\le1-P(t)$ and
$D_L\ge CL^{2/3}-17CL^{-1/3}$. Consequently
\begin{equation}
 CL^{2/3}-17CL^{-1/3}\le D_L\le e_S(L)\le U_L
       \le CL^{2/3}+7\,2^{-1/3}L^{-1/3},\qquad L\ge10.
 \label{d1scale:matching-errors}
\end{equation}
Thus the absolute error in approximating $e_S(L)$ by $CL^{2/3}$
tends to zero at large $L$. The expansions
\eqref{d1scale:D-expansion} and \eqref{d1scale:U-expansion} give
tighter asymptotic bounds on the first correction,
\begin{equation}
 \begin{split}
 -17\,2^{-1/3}
 &\le\liminf_{L\to\infty}L^{1/3}(e_S(L)-CL^{2/3})\\
 &\le\limsup_{L\to\infty}L^{1/3}(e_S(L)-CL^{2/3})
 \le\tfrac{19}{4}\,2^{-1/3}.
 \end{split}
 \label{d1scale:correction-range}
\end{equation}
Whether the $L^{-1/3}$ correction has a definite coefficient, and
which combination of oscillator states minimizes the energy at
this order, remain open questions.

\section{Variational bounds near the Coulomb and Higgs branches}
\label{comb-higgs-appendix}

We give the details of the large-spin estimates in
Theorem~\ref{comb-nf-scaling}. The lower bounds follow from the
centrifugal barriers and apply to all states with the specified
quantum numbers. For the upper bounds we construct two families of
trial states, one adapted to the Coulomb branch and the other to the
Higgs branch. We need both to obtain an estimate valid for arbitrary
ratios of the two spins. Finally, we show why flavor singlets of
R-spin greater than one cannot escape along the Higgs branch.

We keep the number $n=N_f$ of D4-branes fixed. We write $h_n[u]$
for the energy of a normalized state $u$ with transverse spin
$(L,0)$ and R-spin $j$, as in \eqref{comb-ff-domains}. The constants
in our uniform estimates may depend on $n$ and on the fixed shapes
of the wave packets.

\subsection{Lower bounds on the energy}

The $\lambda$ fermions can carry at most one unit of R-spin.
Since a degree-$\ell$ harmonic in $q$ can carry at most R-spin
$\ell/2$, we need $\ell\ge 2(j-1)$. Similarly, the fermions can
contribute at most $n+1$ units to the first component of the
$\Spin(5)$ highest weight. A degree-$k$ harmonic in $x$ must
therefore have $k\ge L-n-1$.

The eigenvalues of $-\Delta_{S^{4n-1}}$ and $-\Delta_{S^4}$ are
$\ell(\ell+4n-2)$ and $k(k+3)$, respectively. Setting $a=j-1$
and $K=\max(0,L-n-1)$, we obtain the centrifugal barriers
$T_q\ge A/s^2$ and $T_x\ge B/r^2$, with
\begin{equation}
 A=2a(a+2n-1),\qquad B=K(K+3)/2.
 \label{comb-higgs-AB}
\end{equation}
The fermion mass term and the Yukawa interaction can lower the
energy by at most $2nr$ and $4s$, respectively, by
\eqref{comb-ff-floors}. Dropping the nonnegative quartic potential
$U_4$, we find for $A,B>0$
\begin{align}
 h_n[u]&\ge\langle u,(F-2nr-4s)u\rangle,
 &F&=A/s^2+B/r^2+r^2s^2/2,\nonumber\\
 h_n[u]&\ge(1-\eta)\langle u,Fu\rangle,
 &\eta&=2n/\sqrt{2A}+4/\sqrt{2B}.
 \label{comb-higgs-global-lower}
\end{align}
To obtain the second inequality we use
\[
 \frac{A}{s^2}+\frac{r^2s^2}{2}\ge\sqrt{2A}\,r,\qquad
 \frac{B}{r^2}+\frac{r^2s^2}{2}\ge\sqrt{2B}\,s.
\]
Minimizing $F$ first in $r$, then in $s$, gives
\begin{equation}
 \inf F=3(AB/2)^{1/3},\quad
 r_*^2=(2B^2/A)^{1/3},\quad s_*^2=(2A^2/B)^{1/3}.
 \label{comb-higgs-minimum}
\end{equation}
Consequently, with $Q=\min(j,L)$ and
$\mathcal E=3\,2^{-1/3}(jL)^{2/3}$,
\begin{equation}
 E_n(L,j)\ge\mathcal E(1-C_n/Q),\qquad Q\ge Q_0(n).
 \label{comb-higgs-uniform-lower}
\end{equation}
For an upper bound we will have to estimate the energy cost of
keeping $U_4$ small.

At fixed $L$ the preceding estimate need not be useful. In
particular, $B$ vanishes at $L=n+1$. Recall from the derivation
of \eqref{comb-ff-higgs-exterior} that the fermion occupations
which lower the Yukawa energy also limit how much transverse spin
the fermions can carry. The remaining spin must come from the $x$
oscillator, increasing its minimum energy.

For $L\ge n+1$ we repeat that argument with $\delta=0$, keeping
all of $T_q$ to supply the R-spin barrier. With $D=L-n+1+5/2$
and $0<b<1-16/D^2$, we obtain
\begin{equation}
 h_n[u]\ge\left\langle u,
 \left[\frac{A-2n^2/b}{s^2}+(\sqrt{1-b}D-4)s\right]u\right\rangle.
 \label{comb-higgs-fixedL-lower}
\end{equation}
We obtain this bound directly on smooth test functions of compact
support by completing the square in the mass term and keeping the
entire $x$ oscillator at fixed $q$. When $j$ is large both coefficients are positive.
The scalar minimum is
$\frac32[2(A-2n^2/b)]^{1/3}(\sqrt{1-b}D-4)^{2/3}$,
of order $j^{2/3}$. We extend the lower bound to all states of finite energy in this
sector by approximating them in the energy norm with projected test
functions and applying Fatou's lemma.

\subsection{Trial states near the Coulomb branch}

Let $\omega_\alpha(\widehat x)=(\eta_\alpha+\widehat x^\mu e_{\alpha\mu})/\sqrt2$
be the normalized fermion ground state for flavor $\alpha$, as in
\eqref{d1scale:mass-section}. It has two occupied modes and
eigenvalue $-2$ under the corresponding mass operator.
Put $\Omega_n=\prod_\alpha\omega_\alpha$. The order of the factors
is immaterial since each has even fermion parity. Let
$E_-(\widehat x)$ denote the two-dimensional negative-energy
eigenspace of the one-particle fermion mass matrix for one flavor.
Filling both modes for every flavor fills the entire space
$E_-(\widehat x)\otimes\overline{\CC^n}$.
Thus $\Omega_n$ is an $\SU(n)$ singlet and
transforms under $U(n)$ by $(\det\overline F)^2$, which cancels
the determinant factor in \eqref{comb-ff-flavor-lift}. This
construction avoids choosing a basis of the two negative modes
at each $\widehat x$.

To supply the orbital R-spin $a=j-1$ we use the polynomial
$p_1^a$ of Section~\ref{comb-ff-model}, with
$p_1=(q_{11}-iq_{12})(q_{13}+iq_{14})=2\overline I_1\overline J_1$.
Combining it with the highest weight state $\xi$ of the $\lambda$
triplet gives the normalized fast wavefunction
\begin{equation}
 \Phi_{n,a;r}=
 \frac{r^{n+a}}{\pi^n\Gamma(a+1)}
 p_1(q)^a e^{-rs^2/2}\xi\Omega_n(\widehat x).
 \label{comb-higgs-coulomb-vector}
\end{equation}
The fermion mass contribution $-2nr$ cancels the zero point energy
of the $q$ oscillators, leaving $2ar$ from the $2a$ excited quanta.
The polynomial is gauge invariant and the occupation number $2n$
cancels the constant in Gauss' law. Since $\Omega_n$ is a transverse
scalar, multiplication by a normalized spherical harmonic
$Z_L(\widehat x)$ of degree $L$ gives the required quantum numbers
$((L,0),j)$. We have imposed no flavor restriction.

The normalization and the moments of $q$ follow from
\[
 \int_{\CC}d^2z\,|z|^{2k}e^{-\alpha|z|^2}
 =\frac{\pi k!}{\alpha^{k+1}},\qquad \alpha>0.
\]
In particular, writing $\Phi=\Phi_{n,a;r}$, we find
\[
 \langle s^2\rangle=\frac{2n+2a}{r},\qquad
 \langle s^4\rangle=\frac{(2n+2a)(2n+2a+1)}{r^2},\qquad
 \|\partial_r\Phi\|^2=\frac{n+a}{2r^2}.
\]
The probability density factorizes in the $I_\alpha,J_\alpha$.
Both $|I_1|^2$ and $|J_1|^2$ have mean $j/(2r)$ and variance
$j/(4r^2)$. For the other flavors we replace $j$ by one.
The real moment map of each flavor has zero mean, and the phases
average to zero in cross terms between flavors in $|\mu_C|^2$.
Thus
\[
 \langle\mu_R^2\rangle=\frac{j+n-1}{2r^2},\qquad
 \langle|\mu_C|^2\rangle=\frac{j^2+n-1}{4r^2}.
\]
Using $U_4=\mu_R^2/2+2|\mu_C|^2$ gives
\[
 \langle U_4\rangle=
 \frac{j(2j+1)+3(n-1)}{4r^2}.
\]
Each $\omega_\alpha$ satisfies $\omega_\alpha^\dagger d\omega_\alpha=0$ and
$\|\nabla_{S^4}\omega_\alpha\|^2=2$, so
$\|\nabla_{S^4}\Omega_n\|^2=2n$ with vanishing mixed terms.
The Yukawa interaction changes $\lambda$ parity, so its expectation
vanishes even though it couples the trial state to other states.

Take $u=r^{-2}g(r)Z_L(\widehat x)\Phi_{n,a;r}$ with $g$ smooth,
supported on a compact interval in $r>0$ and normalized in the
measure $dr$. Including the derivatives of $\Phi$, we obtain
\begin{equation}
 \begin{split}
 h_n[u]&=\tfrac12\|g'\|^2+
 \int\left[\frac{C_{n,j,L}}{r^2}+2(j-1)r\right]|g|^2dr,\\
 C_{n,j,L}&=\tfrac12L(L+3)+\tfrac12j(j+1)+2n.
 \end{split}
 \label{comb-higgs-coulomb-quotient}
\end{equation}
In addition to the centrifugal barrier $L(L+3)/(2r^2)$, four
terms contribute to the coefficient of $1/r^2$. The quartic
interaction contributes $[j(2j+1)+3(n-1)]/4$, radial derivatives
of $\Phi$ give $(n+j-1)/4$, angular derivatives of $\Omega_n$
give $n$, and absorbing the radial measure $r^4dr$ gives one.
The Gaussian trial state has finite energy. Its $x$ support stays
away from the origin, and invariant cutoffs in $q$ give approximations
that converge in the graph norm of each supercharge.

For the lower bound at fixed $j$, we use a fraction $\varepsilon$
of the oscillator potential to control the Yukawa interaction as in
\eqref{d1scale:epsilon}. The remaining fraction $1-\varepsilon$ of
the $q$ oscillator Hamiltonian contributes at least
$(1-\varepsilon)(2n+2a)r$. Completing the square in $s$ gives
\begin{equation}
 h_n[u]\ge\left\langle u,
 \left[\frac{B-8/\varepsilon}{r^2}
 +(2a-\varepsilon(2n+2a))r\right]u\right\rangle.
 \label{comb-higgs-fixedj-lower}
\end{equation}
For large $L$ choose $\varepsilon=L^{-1}$. Both coefficients are
then positive. Minimizing the expression in brackets over $r$
gives the leading term in Theorem~\ref{comb-nf-scaling} at fixed
$j$, with an error of order $L^{-1/3}$.

For the upper bound, the radial potential in
\eqref{comb-higgs-coulomb-quotient} has its minimum at
$r_0=[C_{n,j,L}/(j-1)]^{1/3}\sim L^{2/3}$. Its second derivative
there is $6(j-1)/r_0$, of order $L^{-2/3}$. Localizing a smooth
normalized radial wave packet to a width $w\ll r_0$ costs kinetic
energy of order $w^{-2}$ and raises the potential energy by order
$L^{-2/3}w^2$. Balancing these contributions gives $w\sim L^{1/6}$,
with an energy cost of order $L^{-1/3}$. Higher terms in the
Taylor expansion are suppressed by powers of $w/r_0$.
This gives the same leading coefficient and error as the lower bound.

To construct a flavor-singlet trial state at fixed $j$, replace
$p_1^a$ by $P(q)^a$, with $P=\sum_\alpha p_\alpha=2\overline{\mu_C}$.
The polynomial is nonzero, gauge and flavor invariant, harmonic, and
$\nabla P\cdot\nabla P=0$, so its powers have the same orbital degree
and R-highest weight. The quartic and derivative costs are
$O_{n,j}(r^{-2})$, giving the same fixed-$j$ law in the nonempty singlet
sector. For the opposite limit at fixed $L$ we use the same angular
polynomial with a different radial wavefunction in
Section~\ref{sec:singlet-energy}.

\subsection{Polar coordinates near the Higgs branch}

For $n\ge2$ we can construct a trial state near the Higgs branch
by starting with an instanton supported on the first two flavors.
We use $\rho$ to describe its size and a matrix $U\in U(2)$ to
describe its gauge and R-symmetry orientations. We will need to
know how much kinetic energy it costs to rotate this configuration
and to localize the wavefunction near it.

As in Section~\ref{sec:singlet-confinement}, write
$Z=(I,\overline J)\in\CC^{n\times2}$. For a two-by-two matrix $X$
we denote its traceless part by $X_0=X-\tfrac12\operatorname{tr}(X)\one_2$.
We use the matrix norm $\|X\|_F^2=\operatorname{tr}(X^\dagger X)$
also for rectangular matrices. The Cartesian metric and potential are
\[
 |dq|^2=2\operatorname{Re}\operatorname{tr}(dZ^\dagger dZ),\quad
 s^2=2\operatorname{tr}(Z^\dagger Z),\quad
 U_4=\operatorname{tr}[(Z^\dagger Z)_0^2].
\]
When the top two rows form an invertible matrix, we can write it
uniquely as the product of a positive Hermitian matrix and a unitary
matrix $U$. This polar decomposition gives the coordinates
\begin{equation}
 Z=\begin{pmatrix}\rho\one_2+B\\W\end{pmatrix}U,
 \quad B=b_i\sigma_i=B^\dagger,\quad\operatorname{tr}B=0,
 \quad\rho>|b|,\quad U\in U(2).
 \label{comb-higgs-chart}
\end{equation}
Here the $\sigma_i$ are the Pauli matrices and
$W\in\CC^{(n-2)\times2}$ describes fluctuations of the other
$n-2$ flavors. We have
$Z^\dagger Z=U^\dagger[(\rho\one_2+B)^2+W^\dagger W]U$.
The conjugation by $U$ drops out of the traces. Since
$B^2=|b|^2\one_2$, we obtain
\begin{equation}
 s^2=4\rho^2+4|b|^2+2\|W\|_F^2,\qquad
 U_4=\|2\rho B+(W^\dagger W)_0\|_F^2.
 \label{comb-higgs-invariants}
\end{equation}
At $B=W=0$ the moment map vanishes and $s=2\rho$.
The three components of $B$ describe displacements normal to the
moment map constraint. In contrast, $W$ first enters the constraint
at quadratic order. For $n>2$ these additional directions are
tangent to the Higgs branch at our chosen configuration. We choose
to localize in them as well and must include the corresponding
kinetic energy.

To estimate the angular energy away from $B=W=0$, we compare the
metric $g$ with its value $g_0$ there. Write $A_\rho=\rho\one_2+B$,
$H=dA_\rho$, $T=dW$ and $\Omega=dU\,U^\dagger$. For a displacement
$v$ with these components, direct differentiation gives
\begin{align}
 g(v,v)&=2\bigl(\|H+A_\rho\Omega\|_F^2+
                           \|T+W\Omega\|_F^2\bigr),\nonumber\\
 g_0(v,v)&=2\|H\|_F^2+2\|T\|_F^2+2\rho^2\|\Omega\|_F^2.
 \label{comb-higgs-metric}
\end{align}
To control the cross terms between rotations and fluctuations, let
$\|B\|_F+\|W\|_F\le\delta$ and $t=\delta/\rho<1$. Write
$D_0=(H+\rho\Omega,T)$ and $E=(B\Omega,W\Omega)$.
Since $H$ is Hermitian and $\Omega$ is anti-Hermitian,
$\operatorname{Re}\operatorname{tr}(H^\dagger\Omega)=0$. Thus
$\|E\|\le t\|D_0\|$, hence
\begin{equation}
 (1-t)^2g_0\le g\le(1+t)^2g_0,
 \qquad (1+t)^{-2}g_0^{-1}\le g^{-1}\le(1-t)^{-2}g_0^{-1}.
 \label{comb-higgs-inverse}
\end{equation}
These estimates hold for every $U$ and control the kinetic energy
even at arbitrarily large R-spin. Writing
$\Omega=i\alpha\one_2+i\beta_i\sigma_i/2$, we find
\[
 g_0=4d\rho^2+4\sum_i db_i^2+2\|dW\|_F^2
               +4\rho^2\alpha^2+\rho^2\sum_i\beta_i^2.
\]

The exact volume, with normalized Haar probability $d\nu(U)$, is
\begin{equation}
 d^{4n}q=\mathcal J_n\rho^2(\rho^2-|b|^2)
 d\rho\,d^3b\,d^{4(n-2)}W\,d\nu(U),\qquad
 \mathcal J_n=2^{2n+5}\pi^3.
 \label{comb-higgs-volume}
\end{equation}
To compute the Jacobian, consider first the top two rows.
The map $(H,\Omega)\mapsto H+A_\rho\Omega$ has anti-Hermitian
part $(A_\rho\Omega+\Omega A_\rho)/2$. As a linear map on
anti-Hermitian matrices this has four eigenvalues
$\rho+|b|,\rho-|b|,\rho,\rho$. Relative to $B=0$ its determinant is
$1-|b|^2/\rho^2$. The lower differential $T+W\Omega$ is triangular
with unit determinant in $T$. The invariant volume of $U(2)$ in
this normalization is $16\pi^3$. The top complex-coordinate determinant at $B=0$
is $2\rho^4$, and $d^{4n}q=2^{2n}dZ$, giving the constant.
In particular the density is independent of $W$ and $U$, although the
metric depends on $W$. A gauge invariant wavefunction of the bosons
is independent of the overall phase of $U$, but the integral over
this phase is still part of the Cartesian measure.

\subsection{Trial states near the Higgs branch}

Gauge transformations and R-symmetry rotations act by
$U\mapsto e^{i\theta}U$ and $U\mapsto UV$, respectively, with
$V\in\SU(2)_R$. Both leave $\rho,B,W$ fixed. We can therefore put
all the orbital R-spin into the dependence on $U$. For integer
$a=j-1$ take
\begin{equation}
 f_a(U)=\sqrt{2a+1}(\overline U_{11}U_{22})^a.
 \label{comb-higgs-Haar}
\end{equation}
Writing $U=e^{i\theta}\left(\begin{smallmatrix}u&v\\-\bar v&\bar u\end{smallmatrix}\right)$
gives $f_a=\sqrt{2a+1}\bar u^{2a}$. The gauge phase cancels and
$\int |f_a|^2d\nu=1$ since $|u|^2$ is uniform on $[0,1]$.
To check the R-spin, consider the polynomial
$p_{12}=(q_{11}-iq_{12})(q_{23}+iq_{24})=2\bar Z_{11}Z_{22}$. It obeys
$J_1^Bp_{12}=p_{12}$, $(J_2^B+iJ_3^B)p_{12}=0$, $G_bp_{12}=0$,
where
\[
 J_1^B=-\tfrac12\sum_\alpha(W_{\alpha12}-W_{\alpha34}),\quad
 J_2^B=-\tfrac12\sum_\alpha(W_{\alpha13}+W_{\alpha24}),\quad
 J_3^B=-\tfrac12\sum_\alpha(W_{\alpha14}-W_{\alpha23}).
\]
At $B=W=0$ we have $p_{12}^a=(2\rho^2)^a(\bar U_{11}U_{22})^a$.
Thus $f_a$ is a highest weight state of R-spin $a$.
The angular part of $g_0$ describes a rotor with moment of inertia
$\rho^2=s^2/4$ at this configuration. The orbital kinetic energy
is therefore $a(a+1)/(2\rho^2)=2a(a+1)/s^2$.

We want a wavefunction concentrated near instanton size $s=S$.
By \eqref{comb-higgs-invariants}, the quartic potential grows
quadratically with displacements in $B$, with curvature of order
$S^2$. Localizing to a width $\delta$ costs kinetic energy of order
$\delta^{-2}$ and potential energy of order $S^2\delta^2$.
Both are of order $S$ for $\delta=S^{-1/2}$. Localizing $W$ to
the same width also costs kinetic energy of order $S$.

Choose fixed unit smooth profiles $h\in C_c^\infty(-1,1)$ and
$\phi\in C_c^\infty(\RR^{4n-5})$, with
$\phi$ supported in $\|B\|_F+\|W\|_F\le1$. Let
$\rho_0=S/2$, $w_\rho=\varepsilon\rho_0$, $0<\varepsilon\le1/2$,
$\delta=S^{-1/2}$, and define
\[
 h_\rho=w_\rho^{-1/2}h((\rho-\rho_0)/w_\rho),\qquad
 \phi_\delta=\delta^{-(4n-5)/2}\phi(b/\delta,W/\delta),
\]
with unit flat norms. Set
\begin{equation}
 \psi_q=N\rho^{-2}h_\rho\phi_\delta f_a(U),\qquad
 N^{-2}=\mathcal J_n\int|h_\rho\phi_\delta|^2
                    (1-|b|^2/\rho^2)\,d\rho\,db\,dW.
 \label{comb-higgs-normalized-tube}
\end{equation}
$N^{-2}/\mathcal J_n$ lies between
$1-16\delta^2/S^2$ and $1$. For large $S$ the support has
$\rho\ge S/4$ and $A_\rho$ stays positive definite. Extending the
wavefunction by zero outside these coordinates gives a smooth
function of compact support in $q$. The factors multiplying $f_a$
are invariant under gauge and R-symmetry rotations. Take the
fermion state $\xi\eta_n$, with $\eta_n=\prod_\alpha\eta_\alpha$.
It is a transverse scalar with $N_\psi=2n$ and supplies the last
unit of R-spin. A degree-$L$ harmonic in $x$ then gives a physical
state with quantum numbers $((L,0),j)$. We impose no flavor
singlet condition.

The kinetic energy in $q$ is
$\frac12\int g^{-1}(d\overline{\psi_q},d\psi_q)d^{4n}q$.
In the metric $g_0$, differentiating $\rho^{-2}h_\rho$ gives
the radial term $|h_\rho'-2h_\rho/\rho|^2/8$ after absorbing the
factor $\rho^4$ in the volume. The coefficients of the squared
gradients in $b$ and $W$ are $1/8$ and $1/4$, respectively.
Equations \eqref{comb-higgs-inverse} and
\eqref{comb-higgs-volume} thus give
\begin{align}
 \langle T_q\rangle&\le
 [1+C(\varepsilon+\delta/S)]\frac{2a(a+1)}{S^2}
 +C_n[\delta^{-2}+(\varepsilon S)^{-2}+S^{-2}],
 \label{comb-higgs-Tq}\\
 \langle U_4\rangle&\le C_n(S^2\delta^2+\delta^4)=O_n(S),
 \nonumber\\
 s^2&=S^2[1+O(\varepsilon+\delta^2/S^2)]
 \quad\hbox{on the support}.\label{comb-higgs-tube-potential}
\end{align}
Here the independence of the volume density from $U$ lets us do
the angular integrals separately. Let $X_i$ be the angular
derivatives dual to the three $\beta_i$, so
$X_i f(U)=\left.\frac{d}{dt}f(e^{it\sigma_i/2}U)\right|_{t=0}$.
Left and right rotations have the same quadratic Casimir on $U(2)$,
so $\int\sum_i|X_if_a|^2d\nu=a(a+1)$. This accounts for all the
dependence on $a$ in \eqref{comb-higgs-Tq}, even though $f_a$
becomes sharply peaked at large $a$. The inverse metric bound
\eqref{comb-higgs-inverse} includes the mixed derivatives.

Since $\eta_n$ is a transverse scalar, the expectation of
$rM$ vanishes for each $x$. Similarly, $\lambda$ parity gives
\[
 \langle\xi\eta_n,Y(q)\xi\eta_n\rangle=0.
\]
Even the bounds $2n\langle r\rangle$ and $4\langle s\rangle$ on
the magnitudes of these contributions suffice for the estimates below.
For fixed $L$, take the lowest state of the $x$ oscillator of
frequency $S$ with angular momentum $L$. It has
$\langle T_x\rangle=S(L+5/2)/2$ and $\langle r^2\rangle=(L+5/2)/S$.
Since the trial state is a product, the expectation of the mixed
potential is exactly $\langle r^2\rangle\langle s^2\rangle/2$.
With fixed relative width in $\rho$, we obtain
\begin{equation}
 E_n(L,j)\le C_n[j^2/S^2+(L+1)S+S^{-2}].
 \label{comb-higgs-fixedL-upper}
\end{equation}
The rapidly decaying $x$ factor is approximable by invariant Cartesian
cutoffs in every charge norm. Taking
$S=[j^2/(L+1)]^{1/3}$ and combining with
\eqref{comb-higgs-fixedL-lower} proves the fixed-$L$ exponent.
At fixed $L$ the energy of order $S$ required to localize near
the Higgs branch is itself of order $j^{2/3}$. This is why the
argument determines the exponent but leaves the coefficient open.

\subsection{Uniformity in the ratio of the spins}

When both spins are large, the minimum of \eqref{eq:two-spins}
occurs at $r=R$, $s=S$, where
\[
 R=2^{-1/3}L^{2/3}j^{-1/3},\qquad
 S=2^{2/3}j^{2/3}L^{-1/3}.
\]
The Higgs branch trial state requires its width to be small compared
with the instanton size. At this minimum the condition becomes
\[
 \frac{\delta}{S}=S^{-3/2}=\frac{\sqrt L}{2j}\ll1.
\]
For example, if $L=j^3$, then $S$ decreases as $j^{-1/3}$ while
$\delta/S$ grows as $j^{1/2}$. The wavefunction would extend into
the small instanton region where our coordinates break down.
Fortunately, when $L$ grows so rapidly compared with $j$, the
Coulomb branch trial state gives a good approximation to the energy.

First suppose $\delta/S$ is small. Multiply
\eqref{comb-higgs-normalized-tube} and the fermion state $\xi\eta_n$
by $r^{-2}g_R(r)Z_L(\widehat x)$, where $g_R$ is a smooth packet
normalized in $dr$, centered at $R$ with width $\varepsilon R$.
Its exact $x$ kinetic energy is
$\frac12\|g_R'\|^2+[L(L+3)/2+1]\langle r^{-2}\rangle$.
Combining this with the mixed potential and
\eqref{comb-higgs-Tq}--\eqref{comb-higgs-tube-potential}, we find
\begin{equation}
 E_n(L,j)\le\mathcal E+C_n\bigl[
 (\varepsilon+\delta/S+j^{-1}+L^{-1})\mathcal E
 +S+R+\varepsilon^{-2}(R^{-2}+S^{-2})\bigr].
 \label{comb-higgs-full-upper}
\end{equation}
The terms of order $S$ include the energy of localization in $B$
and $W$ and the quartic potential. The last two terms proportional
to $\varepsilon^{-2}$ come from localizing the two radial wave
packets. To compare these costs with the leading energy
$\mathcal E=3\,2^{-1/3}(jL)^{2/3}$, we use
\begin{equation}
 \frac{\delta}{S}=\frac{\sqrt L}{2j},\quad
 \frac S{\mathcal E}=\frac2{3L},\quad
 \frac R{\mathcal E}=\frac1{3j},\quad
 \frac{R^{-2}}{\mathcal E}=\frac2{3L^2},\quad
 \frac{S^{-2}}{\mathcal E}=\frac1{6j^2}.
 \label{comb-higgs-ratios}
\end{equation}
Recall that $Q=\min(j,L)$. We take $\varepsilon=Q^{-1/4}$ and
use the Higgs branch trial state when $j/L\ge Q^{-1/4}$. This
dividing line is a convenient choice for bounding the errors.
It has no special physical significance.
If $j\le L$, then $Q=j$, $L\le j^{5/4}$,
$S\ge cQ^{1/4}$ and $\sqrt L/j\le Q^{-3/8}$. If $j\ge L$, then
$Q=L$, $S\ge cQ^{1/3}$ and $\sqrt L/j\le Q^{-1/2}$.
The wavefunction therefore stays in the region where our polar
coordinates are valid and the metric estimate \eqref{comb-higgs-inverse}
applies. The relative error in \eqref{comb-higgs-full-upper} is at most
$C_nQ^{-1/4}$.

In the complementary region $j/L<Q^{-1/4}$, $Q=j$ and
$(j/L)^2<Q^{-1/2}$. We use the Coulomb branch trial state of
\eqref{comb-higgs-coulomb-quotient} with a packet centered at
$r_0$ of width $\varepsilon r_0$. Its
relative radial error is $O(\varepsilon+\varepsilon^{-2}L^{-2})$,
while its scalar minimum divided by $\mathcal E$ is exactly
\[
 \left[\frac{2C_{n,j,L}}{L^2}\right]^{1/3}(1-1/j)^{2/3}
 =1+O_n(j^{-1}+L^{-1}+(j/L)^2).
\]
Here we need the full $j$ dependence of
\eqref{comb-higgs-coulomb-quotient} since the error estimate at
fixed $j$ need not be uniform as $j$ grows. Combining the two
upper bounds with \eqref{comb-higgs-uniform-lower}, we obtain
\begin{equation}
 1-C_n/Q\le E_n(L,j)/\mathcal E\le1+C_n'Q^{-1/4}.
 \label{comb-higgs-twofamily}
\end{equation}
This proves \eqref{comb-ff-joint-law} for unrestricted flavor.
The lower bound holds in every allowed flavor representation,
but projecting a trial state onto a specified representation
can give zero. For a single D4-brane the quartic potential is
$s^4/8$ and the Higgs branch is absent. The resulting large
R-spin behavior is derived in Appendix~\ref{sec:d1-scaling}.

\subsection{The normal gap for flavor singlets}
\label{sec:singlet-tube}

Near a smooth point of the Higgs branch there are eight directions
perpendicular to the branch. Five correspond to displacements of
the D0-brane transverse to the D4-branes and three to violations
of the moment map constraint. To quadratic order these give eight
harmonic oscillators of frequency $S$, the instanton size.
In Section~\ref{sec:singlet-confinement} we found that a flavor
singlet of R-spin $j>1$ cannot occupy the ground state of this
system and its fermionic partners. We must check that the gap
survives the curvature of the Higgs branch and the higher order
terms in the potential.

For $n\ge2$ we now work near the entire cone
\eqref{eq:singlet-frame} before dividing by gauge transformations.
At $s=1$ its points are pairs of orthonormal columns in $\CC^n$
rescaled by $1/2$, a compact space. Write a nearby configuration
as $b+z$, with $b$ on the cone, $S=|b|$ and $z$ perpendicular
to the cone at $b$. For sufficiently small fixed $\delta$ these
coordinates are regular for $S>0$ and $|z|<\delta S$.
The Hamiltonian for motion normal to the cone at $b$ is, to
leading order,
\begin{equation}
 K_b=-\tfrac12\Delta_z+\tfrac12 S^2|z|^2+Y(b).
\end{equation}
The quadratic term follows from the three moment gradients and
the five transverse directions. The ground energy is zero and
the gap is $S$.

To compute the kinetic energy, move $b$ along a tangent vector
$v$ and transport $z$ so that its derivative has no component
normal to the cone at that point. The displacement of $b+z$ is
then $(1-\mathcal S_z)v$, where $\mathcal S_z$ is the shape
operator.\footnote{The shape operator measures how the normal
directions rotate as we move along a curved surface. For a normal
vector field $z$, $\mathcal S_z v$ is minus the tangential
component of the derivative of $z$ along $v$.}
This displacement is orthogonal to changes of $z$ at fixed $b$,
which have the ordinary Euclidean metric. By scaling and compactness,
$\|\mathcal S_z\|\le C|z|/S$. We absorb the square root of the
Jacobian $\det(1-\mathcal S_z)$ into the wavefunction so that the
measure becomes the product of the volume on the cone and $d^8z$.
We can then drop the nonnegative tangential kinetic energy.
The normal kinetic energy changes by a potential of order
$S^{-2}$, since the first and second normal derivatives of the
logarithm of the density are $O(S^{-1})$ and $O(S^{-2})$.

The cubic and quartic remainders of the scalar potential are
bounded by $C\delta S^2|z|^2$ and the variation of the fermion
potential by $C_n\delta S$. Since $Y(b)\ge-4S$, the oscillator
energy is bounded above by $K_b+4S$. The energy of a state
localized in this neighborhood is therefore bounded below by
the integral over $b$ of the expectation value in the $z$ variables
of the operator
\begin{equation}
 (1-C\delta)K_b-C_n\delta S-C_n S^{-2}.
 \label{eq:singlet-tube}
\end{equation}
At each $b$ we extend the localized wavefunction by zero to all
$z\in\RR^8$ and project onto the ground space of $K_b$. This
projection preserves the symmetries, as do the Jacobian and our
choice of cutoff. For a flavor singlet of R-spin $j>1$ the
projection must therefore vanish by \eqref{eq:singlet-light}.
Every remaining component costs at least $S$ in energy under $K_b$.
Choosing $\delta$ sufficiently small in \eqref{eq:singlet-tube}
leaves a positive multiple of $S$ at large $S$.

Finally use an invariant squared partition of unity on the sphere
into this tube, a neighborhood of the Coulomb branch and the
remaining region. In the Coulomb neighborhood $r$ is comparable
to $r+s$ and \eqref{comb-ff-coulomb-exterior} applies. On the
remaining compact angular set the quartic potential is strictly
positive and dominates both linear terms at large radius. The
localization error is $O((r+s)^{-2})$ outside a ball. The resulting
exterior bound and local Cartesian compactness, as in the proof of
Theorem~\ref{comb-nf-compact}, give compact resolvent.

\minorheading{Escape along the Higgs branch at R-spin one}

The restriction on R-spin is sharp. A flavor-singlet transverse
scalar of R-spin one can escape along the Higgs branch with
arbitrarily small energy. To show this we must first check that
the scalar triplet in \eqref{eq:singlet-light} survives the
remaining $U(n-2)$ projection. We need a state of the unused
fermions which is a transverse scalar and cancels the determinant
factor in \eqref{comb-ff-flavor-lift}.

Put $p=n-2$. For $p=0$ there is no
further constraint. Otherwise let $v_{ia}$ be the fermion creation
operators on the unused flavors and $\omega_{ab}$ the invariant
antisymmetric form on the $\Spin(5)$ spinor. The matrix
\[
 B_{ij}=\omega_{ab}v_{ia}v_{jb},\qquad 1\le i,j\le p,
\]
is symmetric. Its determinant acting on the vacuum is a transverse
scalar of character $(\det\overline F)^2$ under $F\in U(p)$.
This cancels the character in \eqref{comb-ff-flavor-lift}.
To see that the determinant is nonzero, keep just one symplectic
pair of creators $a_i,b_i$ on each flavor. Then
$B_{ij}=a_i b_j+a_j b_i$. In a term of the determinant, each cycle
of the permutation admits two consistent choices of the creators.
All others repeat a creator. Reordering into $\prod_i a_i b_i$
cancels the permutation sign. The coefficient is therefore
$\sum_{\pi\in S_p}2^{\#\mathrm{cycles}(\pi)}=(p+1)!$, where the
last equality follows by inserting one index at a time.

Thus there is a smooth equivariant ground section in the scalar
triplet. To see the consequence, multiply the normalized normal
ground state with this polarization by a radial packet centered
at $S_0\to\infty$ of width $\sqrt{S_0}$ and phase
$\exp(i\sqrt{2E}S)$, $E\ge0$. Absorb the cone radial measure and
use an invariant tube cutoff. The radial free error tends to zero.
On the Gaussian the cubic, quartic and fermion remainders have
norms of orders $S_0^{-1/2}$, $S_0^{-2}$ and $S_0^{-1/2}$,
respectively. In unit tangent directions derivatives of the
polarization and normalized Gaussian cost $O(S_0^{-1})$ and
second derivatives $O(S_0^{-2})$ by scaling. The tangential metric
correction is $O(|z|/S)$ and its tangential derivative is
$O(|z|/S^2)$, so even terms differentiating the phase twice give
vanishing errors. The tube cutoff costs exponentially little.
The normalized packets $u_{S_0}$ therefore satisfy
$\|(H_n-E)u_{S_0}\|\to0$ as $S_0\to\infty$. The probability of
finding the system in any fixed bounded region also tends to zero.
Thus the packets form a Weyl sequence escaping to infinity, which
places $E$ in the essential spectrum. This argument concerns the
full scalar triplet
of flavor singlets. It leaves open how the Higgs channel decomposes
under the angular projection $\Pi_n$ used for Coulomb scattering.

\section{Supercharges and symmetries for two D0-branes}
\label{sec:comb-bfss-domains}

\subsection{The supersymmetry algebra}

We begin with smooth wavefunctions of compact support in the 27
Cartesian coordinates $x_i^a$, before imposing Gauss' law.
With the conventions of \eqref{comb:b-car}, the sixteen supercharges are
\begin{equation}
 Q_\alpha=\gamma^i_{\alpha\beta}\theta_\beta^ap_{ia}
 +\tfrac12f_{abc}x_i^bx_j^c\gamma^{ij}_{\alpha\beta}\theta_\beta^a.
 \label{comb:b-charge}
\end{equation}
The coefficients of the momenta are constant Hermitian matrices.
The remaining term is a Hermitian matrix quadratic in the coordinates.
The fermion anticommutators and Clifford algebra give
\begin{equation}
 \{Q_\alpha,Q_\beta\}
 =2\delta_{\alpha\beta}S_{\rm B}
       +2\gamma^i_{\alpha\beta}x_i^aG_a,\qquad [G_a,Q_\alpha]=0.
 \label{comb:b-charge-algebra}
\end{equation}
Here $\sum_a[G_a,x_i^a]=0$, so there is no ordering ambiguity in
$x_i^aG_a$. The gauge term vanishes on physical states.

The anticommutator of the terms linear in the momenta gives
$\delta_{\alpha\beta}p^2$. To evaluate the anticommutator of the
quadratic terms, take the nine-dimensional spatial vectors
$u=x^1$ and $v=x^2$ associated with the first two colors. Write
$\gamma(u)=u_i\gamma^i$ and
$D(u,v)=\gamma(u)\gamma(v)-(u\cdot v)\one_{16}$.
The coefficient of $\theta^3_\beta$ in the quadratic term in
$Q_\alpha$ is $\sqrt2 D_{\alpha\beta}$, with the other two
coefficients obtained by cyclic permutation of the colors. Since
\[
 DD^T=|u\wedge v|^2\one_{16},
\]
the three colors together give $2\delta_{\alpha\beta}V_4$.

The mixed anticommutators give both the Yukawa interaction and
the gauge transformation. Write $G_a=G_a^{\rm B}+G_a^{\rm F}$
for the bosonic and fermionic terms in \eqref{comb:b-gauss}.
When the momentum acts on the wavefunction, the identity
\[
 [D,\gamma^i]=-2(u_iv_j-v_iu_j)\gamma^j
\]
gives $2\gamma^i_{\alpha\beta}x_i^aG_a^{\rm B}$. When it
differentiates the quadratic coefficient in \eqref{comb:b-charge},
we use the Fierz identity
\begin{align}
 \sum_i(&\gamma^i_{\alpha d}\gamma^{ij}_{\beta e}
 +\gamma^i_{\beta d}\gamma^{ij}_{\alpha e}
 +\gamma^i_{\alpha e}\gamma^{ij}_{\beta d}
 +\gamma^i_{\beta e}\gamma^{ij}_{\alpha d})\nonumber\\
 &=2\delta_{\alpha\beta}\gamma^j_{de}
                -2\gamma^j_{\alpha\beta}\delta_{de}.
 \label{comb:b-fierz}
\end{align}
After antisymmetrizing the color indices, the first term on the
right gives $2\delta_{\alpha\beta}B$ and the second gives
$2\gamma^i_{\alpha\beta}x_i^aG_a^{\rm F}$. This completes the
derivation of \eqref{comb:b-charge-algebra}.

For completeness, we give an explicit real representation of the
Clifford algebra in which \eqref{comb:b-fierz} can be checked
directly. We construct the octonions from pairs of quaternions
using the Cayley--Dickson multiplication rule
\[
 (a,b)(c,d)=(ac-\bar d b,\,da+b\bar c).
\]
In the real basis $(1,e_1,\ldots,e_7)$ let $E_k$ be the matrix
of left multiplication by the imaginary unit $e_k$.
These real skew matrices satisfy
$E_kE_l+E_lE_k=-2\delta_{kl}\one_8$. Take
\[
 \gamma^k=\begin{pmatrix}0&E_k\\-E_k&0\end{pmatrix}
 \quad(k=1,\ldots,7),\qquad
 \gamma^8=\begin{pmatrix}0&\one_8\\\one_8&0\end{pmatrix},\qquad
 \gamma^9=\begin{pmatrix}\one_8&0\\0&-\one_8\end{pmatrix}.
\]
Direct substitution gives \eqref{comb:b-fierz}. The identity is
unchanged by an orthogonal change of spinor basis.

\Needspace{9\baselineskip}
\subsection{Group actions and self-adjointness}

The bosons and fermions transform in the adjoint representation of
the gauge group $\SU(2)$. We should check that the center of
$\SU(2)$ continues to act trivially after quantizing the fermions.
A $2\pi$ color rotation rotates sixteen independent planes in the
space of real fermions, one for each spinor index. Each contributes
a factor of $-1$ on the fermion Hilbert space, giving an overall
sign of $(-1)^{16}=1$. Thus the gauge group acts through $\mathrm{SO}(3)$.

Spatial rotations are generated by \eqref{comb:b-spin}. In
particular,
\[
 e^{-it\mathcal J_{ij}}\theta^a e^{it\mathcal J_{ij}}
 =e^{t\gamma^{ij}/2}\theta^a.
\]
Together with the rotation of $x$ this gives a $\Spin(9)$ action
which commutes with gauge transformations, preserves $S_{\rm B}$
and rotates the sixteen supercharges as a spinor.

A $2\pi$ spatial rotation acts as fermion parity. In the basis of
Section~\ref{sec:comb-bfss}, let $v$ be the vacuum annihilated by
all $c_{as}$ and $N=\sum_{a,s}c^\dagger_{as}c_{as}$ the total
fermion occupation number. Since $\mathcal J_{12}^{\rm F}=6-N/2$
and the orbital angular momentum is integral, we have
\[
 e^{2\pi i\mathcal J_{12}}=(-1)^N.
\]
Gauss' law allows odd fermion number. For example, at fixed $s$
the state $c^\dagger_{1s}c^\dagger_{2s}c^\dagger_{3s}v$
is a gauge singlet since the three creation operators transform
with the determinant of the color rotation, which is one. Physical
states can therefore carry half-integral spatial spin.

Taking the trace of \eqref{comb:b-charge-algebra} over the sixteen
supercharge indices eliminates the gauge term since
$\operatorname{tr}\gamma^i=0$. Thus even before imposing Gauss' law
we have, for smooth wavefunctions of compact support,
\begin{equation}
 \langle u,S_{\rm B}u\rangle
       =\tfrac1{16}\sum_\alpha\|Q_\alpha u\|^2\ge0.
 \label{comb:b-form}
\end{equation}
For $u\in\mathscr C_{\rm B}$, Gauss' law gives the stronger result
$\|Q_\alpha u\|^2=\langle u,S_{\rm B}u\rangle$ for every $\alpha$.
We next show that the square of each physical supercharge and the
Hamiltonian agree on the same domain.

Fix $\alpha$ without summing over it. The coefficients
$A_\alpha^{ia}=\gamma^i_{\alpha\beta}\theta_\beta^a$ of the momenta
satisfy $\{A_\alpha^{ia},A_\alpha^{jb}\}=\delta_{ij}\delta_{ab}$.
The momentum-dependent part of $Q_\alpha$ therefore squares to
$p^2/2$. As in Appendix~\ref{sec:d1-domains-weyl}, to prove that
$Q_\alpha$ has a unique self-adjoint extension we need to rule
out nonzero square-integrable solutions of
$Q_\alpha^*u=\pm iu$ for both signs.

On any bounded region the matrix potential is bounded. The
Fourier transform argument of Appendix~\ref{sec:d1-domains-weyl}
then shows that the first derivatives of $u$ are locally square
integrable. After multiplying $u$ by a smooth cutoff, we can
therefore approximate the resulting wavefunction in the graph
norm of $Q_\alpha$ by smoothing it.
Choose a real radial cutoff $\chi_R$
equal to one inside the ball of radius $R$ and zero outside the
ball of radius $2R$, with $|\nabla\chi_R|\le C/R$. Then
\[
 [Q_\alpha,\chi_R]=-iA_\alpha^{ia}\partial_{ia}\chi_R,\qquad
 \|[Q_\alpha,\chi_R]u\|\le C\|u\|/(\sqrt2 R).
\]
Applying the supercharge to $\chi_Ru$, taking the inner product
with $\chi_Ru$ and comparing imaginary parts gives
\[
 \|\chi_Ru\|^2\le C\|\chi_Ru\|\|u\|/(\sqrt2R).
\]
Letting $R\to\infty$ gives $u=0$. Neither equation admits a nonzero
square-integrable solution, so each supercharge is essentially
self-adjoint. Since the supercharges commute with gauge
transformations, their self-adjoint extensions preserve the
physical subspace. Averaging the approximating wavefunctions over
the gauge group gives approximations in the same graph norm by
states in $\mathscr C_{\rm B}$.

For the Hamiltonian, \eqref{comb:b-form} shows that $S_{\rm B}$
is nonnegative on all smooth wavefunctions of compact support.
As in Appendix~\ref{sec:d1-domains-weyl}, it suffices in this case
to exclude nonzero square-integrable solutions of
$(S_{\rm B}^*+1)u=0$. Such a solution has locally square-integrable
first and second derivatives. Taking the real part of the inner
product with $\chi_R^2 u$ and integrating by parts gives
\[
 \langle\chi_Ru,S_{\rm B}\chi_Ru\rangle+\|\chi_Ru\|^2
             =\tfrac12\int|\nabla\chi_R|^2|u|^2.
\]
The first term is nonnegative by \eqref{comb:b-form}, and the
right hand side tends to zero as $R\to\infty$. Thus $u=0$.
This proves essential self-adjointness of $S_{\rm B}$. Averaging
over the gauge group again gives the corresponding result on
$\mathscr C_{\rm B}$.

Denote the self-adjoint physical supercharges by
$q_\alpha^{\rm B}$. On $\mathscr C_{\rm B}$ the energy norm
agrees with the graph norm of each supercharge. Completing this
space in either norm therefore gives the same states. A physical
state has finite energy precisely when we can act on it with any
one of the sixteen supercharges. To act with the Hamiltonian, we
must be able to apply the same supercharge twice. Indeed,
$h_{\rm B}[u]=\|q_\alpha^{\rm B}u\|^2$ on the space of finite-energy
states, so the Hamiltonian associated with $h_{\rm B}$ is
$(q_\alpha^{\rm B})^2$. We have
\begin{equation}
 \begin{gathered}
 (q_\alpha^{\rm B})^2=H^{\rm B},\qquad
 D(h_{\rm B})=D((H^{\rm B})^{1/2})=D(q_\alpha^{\rm B}),\\
 D(H^{\rm B})=\{u\in D(q_\alpha^{\rm B}):
                        q_\alpha^{\rm B}u\in D(q_\alpha^{\rm B})\}.
 \end{gathered}
 \label{comb:b-domains}
\end{equation}
Spatial rotations preserve $h_{\rm B}$ and hence commute with
$H^{\rm B}$. Projecting onto all copies of a $\Spin(9)$
representation by averaging with its character preserves
$\mathscr C_{\rm B}$, since rotations preserve the radius of
the support. We can therefore project the approximating
wavefunctions onto the desired sector in either the energy norm
or the graph norm of $H^{\rm B}$. The Hamiltonian is self-adjoint
in each sector.

\subsection{Branching from \texorpdfstring{$\Spin(9)$ to $\Spin(8)$}{Spin(9) to Spin(8)}}

At large separation the direction joining the two D0-branes
picks out a $\Spin(8)$ subgroup of $\Spin(9)$. We derive the
branching rule \eqref{comb:b-branch}, which determines the angular
momenta available under rotations preserving this direction.
For example, the vector and spinor representations decompose as
\[
 \mathbf9\longrightarrow\mathbf8_v\oplus\mathbf1,\qquad
 \mathbf{16}\longrightarrow\mathbf8_s\oplus\mathbf8_c.
\]
The vector splits into components perpendicular and parallel to
the separation. The spinor gives the two chiral spinors of $\Spin(8)$.

We compare the characters on rotations by angles $\theta_j$ in
four mutually orthogonal planes perpendicular to the separation.
Write $t_j=e^{i\theta_j}$, with $t_j^{1/2}=e^{i\theta_j/2}$.
The Lie algebras of $\Spin(9)$ and $\Spin(8)$ are of type $B_4$
and $D_4$, respectively. For a $\Spin(9)$ representation of
highest weight $\lambda$, the numerator in the Weyl character
formula is
\[
 \det(t_j^{\lambda_i+\rho_{B,i}}-t_j^{-\lambda_i-\rho_{B,i}}),
 \qquad \rho_B=(7/2,5/2,3/2,1/2).
\]
The Weyl denominator is the same expression evaluated at zero
highest weight. For a $\Spin(8)$ representation of highest weight
$\nu$ the numerator is
\[
 \det(t_j^{\nu_i+\rho_{D,i}}+t_j^{-\nu_i-\rho_{D,i}})
 +\det(t_j^{\nu_i+\rho_{D,i}}-t_j^{-\nu_i-\rho_{D,i}}),
 \qquad \rho_D=(3,2,1,0),
\]
and the denominator is the first determinant at $\nu=0$, since
the last row of the second determinant then vanishes.

We sum the $\Spin(8)$ characters over the weights allowed by
\eqref{comb:b-branch}. Each $\nu_i$ for $i<4$ runs from
$\lambda_{i+1}$ to $\lambda_i$ in unit steps, and $\nu_4$ runs
from $-\lambda_4$ to $\lambda_4$. The sign of $\nu_4$ distinguishes
the two chiral spinors in the example above. Both signs must be
included. To perform the sums, define
\[
 A_i(t)=\sum_{q=-\lambda_i-4+i}^{\lambda_i+4-i}t^q
 =\frac{t^{\lambda_i+4-i+1/2}-t^{-\lambda_i-4+i-1/2}}
              {t^{1/2}-t^{-1/2}}.
\]
The second determinant changes sign under $\nu_4\mapsto-\nu_4$
and drops out of the sum. Each row of the first determinant
depends on just one $\nu_i$, so we can sum the rows independently.
This gives $A_i-A_{i+1}$ for $i<4$ and $2A_4$ for the last row.
Factoring out the two and adding successive rows from the bottom
up gives $2\det[A_i(t_j)]$. The same calculation at $\lambda=0$
gives the denominator. The factors $t_j^{1/2}-t_j^{-1/2}$ cancel
column by column in the ratio, leaving exactly the $\Spin(9)$
character. Since irreducible characters are linearly independent,
each allowed $\Spin(8)$ representation occurs once. The argument
applies to both integral and half-integral weights.

\section{The leading energy for two D0-branes}
\label{sec:comb-bfss-coeff}

We show that the classical minimum at fixed angular momentum
determines the leading energy of the quantum bound states in
\eqref{comb:bfss-family}. First we construct trial states whose
rescaled energies approach the classical minimum. We then show
that no quantum state with the required angular momenta can have
a lower leading energy. The second step requires some care because
the classical potential has flat directions along which the two
D0-branes can separate.

\subsection{Classical minimum subject to Gauss' law}

As in Section~\ref{sec:comb-bfss}, the balance between the
centrifugal barrier and the quartic potential suggests a size
of order $k^{1/3}$ and an energy of order $k^{4/3}$. We set
$x=k^{1/3}y$ and divide the energy by $k^{4/3}$. The rescaled
wavefunction $u(y)=k^{9/2}\psi(k^{1/3}y)$ has the same norm as
$\psi$ since there are 27 coordinates. With $h=1/k$ playing the
role of $\hbar$, the energy of a normalized state becomes
\begin{equation}
 \begin{split}
 \mathcal E_h[u]&=k^{-4/3}h_{\rm B}[\psi]
 =\tfrac12\|h\nabla u\|^2+\langle V_4(y)\rangle+h\,b[u],\\
 b[u]&=\int\langle u(y),B(y)u(y)\rangle\,dy.
 \end{split}
 \label{comb:scaled-form}
\end{equation}
As explained after \eqref{comb:b-coercive}, each expectation value
is finite in the sectors we consider. We need no assumption that
$B u$ and $V_4 u$ separately belong to $L^2$.

The highest weight is $(2k+6,2k,0,0)$. Dividing by $k$ and taking
$k$ large suggests two equal angular momenta of magnitude two in
mutually orthogonal planes. Let $J^0$ be the antisymmetric matrix
with $J^0_{12}=J^0_{34}=2$ and all other entries above the diagonal
zero. For real $9\times3$ position and momentum matrices $Y,\Pi$
with columns $y^a,\pi^a$, the color and spatial angular momenta are
\[
 g_a=f_{abc}y_i^b\pi_i^c,\qquad
 J_{ij}=\sum_a(y_i^a\pi_j^a-y_j^a\pi_i^a).
\]
We minimize $\frac12|\Pi|^2+V_4(Y)$ subject to Gauss' law $g=0$,
or equivalently $Y^T\Pi=\Pi^TY$, and require that $J$ be a spatial
rotation of $J^0$. In particular, $J$ has rank four, operator norm
two and $\sum_{i<j}J_{ij}^2=8$. Fixing just the expectation values
of two commuting angular momenta would leave the other components
unconstrained. In Appendix~\ref{sec:two-d0-highest-momenta} we show
that the quantum states satisfy the stronger constraint in the
large-$k$ limit.

Use spatial and color rotations to put $Y$ in the form
$y^a=r_a e_a$, where the $e_a$ are the first three spatial basis
vectors. The singular values $r_a$ are the nonnegative square
roots of the eigenvalues $s_a=r_a^2$ of $Y^TY$, ordered so that
$s_1\ge s_2\ge s_3\ge0$. We can choose both rotations to have
determinant one by adjusting the signs of paired singular vectors
and of an unused spatial basis vector. Write $\Pi$ in two blocks,
the first three rows $A$ and the remaining six rows $D$. Gauss'
law gives $r_iA_{ij}=r_jA_{ji}$, while
$J_{ij}=r_iA_{ji}-r_jA_{ij}$ for $i,j\le3$ and
$J_{i\mu}=r_iD_{\mu i}$ for $\mu>3$, where we retain the spatial
row labels on $D$. All $J_{\mu\nu}$ with $\mu,\nu>3$ vanish.
For $s_i>s_j$, solving these equations gives
$(A_{ij},A_{ji})=(r_j,r_i)J_{ij}/(s_i-s_j)$, so
\begin{equation}
 A_{ij}^2+A_{ji}^2
   =\frac{s_i+s_j}{(s_i-s_j)^2}J_{ij}^2
   \ge\frac{J_{ij}^2}{s_i},
 \label{comb:svd-cost}
\end{equation}
because $s_i(s_i+s_j)-(s_i-s_j)^2=s_j(3s_i-s_j)\ge0$.
For $s_i>0=s_j$, Gauss' law forces $A_{ij}=0$ and the bound is
saturated. If $s_i=s_j$, the equations above give $J_{ij}=0$
even when both singular values vanish.
Put $S_i=\sum_{j>i}J_{ij}^2$, including the directions $j>3$.
Omitting a term when $s_i=S_i=0$, we obtain
\[
 \tfrac12|\Pi|^2\ge\tfrac12\sum_{i=1}^3 S_i/s_i,\qquad
 \sum_iS_i=8,\qquad S_1\le4.
\]
At fixed angular momentum it is energetically favorable to use
the largest moment of inertia. How much of the rotation can we
assign to the direction with squared length $s_1$? The projection
of a unit vector onto the two orthogonal rotation planes has total
squared length at most one. Since the angular momentum in each
plane is two, $S_1=|Je_1|^2\le4$. Thus at least half of the sum
$\sum_i S_i$ must come from the other directions.
Also, a matrix $Y$ of rank at most one would give
$\operatorname{rank}J\le2$, so $s_2>0$.
Since $s_3\le s_2\le s_1$,
$\sum S_i/s_i\ge S_1/s_1+(8-S_1)/s_2\ge4/s_1+4/s_2$.
Also $V_4=s_1s_2+s_1s_3+s_2s_3\ge s_1s_2$. Consequently
\begin{equation}
 \tfrac12|\Pi|^2+V_4
 \ge\frac2{s_1}+\frac2{s_2}+s_1s_2
 \ge\frac4{\sqrt{s_1s_2}}+s_1s_2
 \ge C_0,\qquad C_0=3\,2^{2/3}.
 \label{comb:classical-min}
\end{equation}
The minimum is attained by a rank-two configuration with
$s_1=s_2=2^{1/3}$ and $s_3=0$. For example, take $r=2^{1/6}$ and
\[
 y^1=re_1,\quad \pi^1=(2/r)e_2,\qquad
 y^2=re_3,\quad \pi^2=(2/r)e_4,\qquad y^3=\pi^3=0.
\]
This gives $g=0$, $J=J^0$ and energy $4/r^2+r^4=C_0$.

\subsection{A trial state attaining the classical minimum at leading order}

We now return to the gauge invariant polynomial $P$ in
\eqref{comb:b-polynomial}. We chose $P^k$ for its angular momenta.
Less obviously, raising $P$ to a large power also selects the
shape of the classical minimum.

We work in the original coordinates $x$ and first set $R=1$.
Writing $f=\zeta\wedge\eta\in\Lambda^2\CC^3\simeq\CC^3$, we have
\begin{equation}
 |P|=|f\cdot f|\le\|f\|^2
 =\|\zeta\|^2\|\eta\|^2-|\zeta^\dagger\eta|^2
 \le\tfrac14(\|\zeta\|^2+\|\eta\|^2)^2\le\tfrac14.
 \label{comb:P-max}
\end{equation}
Equality is attained at $x^1=e_1/\sqrt2,x^2=e_3/\sqrt2,x^3=0$.
Every maximum has zero coordinates beyond the first four,
$\|\zeta\|=\|\eta\|=1/\sqrt2$, $\zeta^\dagger\eta=0$, and
$f=e^{i\phi}q$ for a nonzero real color vector $q$.
The last condition follows from equality in
$|\sum f_a^2|\le\sum|f_a|^2$.
Since $\zeta\cdot f=\eta\cdot f=0$, both complex vectors are
orthogonal to $q$. In a real orthonormal basis of the color plane
$q^\perp$ they form the rows of $U/\sqrt2$ for some $U\in\U(2)$.
The real color Gram matrix is therefore
\[
 G_{ab}=\sum_{i=1}^9 x_i^a x_i^b
 =\operatorname{Re}(\bar\zeta_a\zeta_b+\bar\eta_a\eta_b)
 =\tfrac12(\Pi_{q^\perp})_{ab},
\]
where $\Pi_{q^\perp}$ projects onto this plane. Thus at \emph{every}
maximum the squared singular values are $(1/2,1/2,0)$ and
$V_4=1/4$. This is precisely the classical minimizing shape
rescaled to unit radius.

Let $A_k=\int_{S^{26}}|P|^{2k}d\Omega>0$ and $Y_k=P^k/\sqrt{A_k}$.
Outside any neighborhood of the compact maximum set, $|P|\le M-\epsilon$,
$M=1/4$. A smaller open ball near a maximum has positive measure and
$|P|\ge M-\epsilon/2$. The ratio of these fixed measures bounds the outside
probability by a constant times
$((M-\epsilon)/(M-\epsilon/2))^{2k}$.
Continuity and \eqref{comb:P-max} therefore imply
$\bar V_k=\int V_4|Y_k|^2d\Omega\to1/4$.

We normalize the radial and angular wavefunctions separately.
Since $P$ has degree four, multiplying $P^k$ by a fixed radial
cutoff would give a radial probability density proportional to
the square of that cutoff times $R^{8k+26}$. Using $Y_k$ instead
lets us choose the width of the radial wave packet directly.

The leading centrifugal and quartic energies vary as $k^2/R^2$
and $R^4$. Near the minimum of their sum at $R$ of order $k^{1/3}$ the
curvature of the radial potential is of order $k^{2/3}$. Balancing
the localization energy $w^{-2}$ against the variation
$k^{2/3}w^2$ suggests a width $w=k^{-1/6}$.
Fix a smooth profile $a$ supported in $(-1,1)$ with $\int|a|^2=1$.
For $\alpha>0$ set $R_k=\alpha k^{1/3}$, $w_k=k^{-1/6}$ and
\begin{equation}
 g_k(R)=w_k^{-1/2}a((R-R_k)/w_k),\qquad
 u_k(x)=R^{-13}g_k(R)Y_k(\Omega)v.
 \label{comb:b-sharp-trial}
\end{equation}
Here $v$ is the fermion vacuum of weight $(6,0,0,0)$ introduced
in Section~\ref{sec:comb-bfss}. For large $k$ the packet is
supported away from the origin and gives a smooth gauge invariant
state of highest weight $\lambda(k)$. The factor $R^{-13}$ absorbs
the radial measure $R^{26}dR$, so the state has unit norm.
Since $Y_k$ is a spherical harmonic of degree $4k$, we obtain
\begin{equation}
 T[u_k]=\tfrac12\|g_k'\|^2+
       (8k^2+50k+78)\int R^{-2}|g_k|^2dR.
 \label{comb:b-sharp-T}
\end{equation}
The angular kinetic energy contributes $4k(4k+25)/2$ to the
coefficient of $R^{-2}$. The remaining $78$ comes from the
radial measure, since integration by parts gives
$\int|g'-13g/R|^2=\int|g'|^2+156\int|g/R|^2$.
The relative width is $w_k/R_k=1/(\alpha\sqrt{k})$, and
$\|g_k'\|^2=k^{1/3}\int|a'|^2$.
The quartic expectation is $\bar V_k\int R^4|g_k|^2dR$, and the
magnitude of the Yukawa expectation is bounded by
$8\sqrt6\int R|g_k|^2dR$ by \eqref{comb:b-ham}.
Writing $d\rho=|a(t)|^2dt$, we find
\begin{align}
 k^{-4/3}h_{\rm B}[u_k]\le{}&\frac h2\int|a'|^2dt+
 (8+50h+78h^2)\int(\alpha+\sqrt h\,t)^{-2}d\rho\nonumber\\
 &+\bar V_k\int(\alpha+\sqrt h\,t)^4d\rho
             +8\sqrt6h\int(\alpha+\sqrt h\,t)d\rho.
 \label{comb:b-rayleigh}
\end{align}
Uniform convergence on the fixed support yields
$\limsup E_k/k^{4/3}\le8/\alpha^2+\alpha^4/4$.
The minimum occurs at $\alpha=2^{2/3}$ and equals $C_0$, the
classical energy in \eqref{comb:classical-min}.

\subsection{Angular momenta in a highest weight state}
\label{sec:two-d0-highest-momenta}

For the lower bound we turn to the actual lowest energy states in
the sector $\lambda(k)$. Although the components of angular momentum
do not all commute, their fluctuations after division by $k$ become
small in a highest weight state. We will see this directly from the
quadratic Casimir.

For $k\ge60$ the eigenspace of energy $E_k$ in this sector is a
finite sum of copies of $\lambda(k)$. Choose a normalized highest
weight state in one copy and rescale it as in \eqref{comb:scaled-form}.
The resulting wavefunction $u=u_h$ satisfies Gauss' law and has
$\mathcal E_h[u]=E_k/k^{4/3}$. We make no assumption about its
fermion content. We take a subsequence along which the rescaled
energies approach their lower limit. By \eqref{comb:b-rayleigh}
these energies are bounded above by a constant $M$.

We first check that the Yukawa interaction is subleading even
along the flat directions. With $\lambda_2=2k$, the bound
\eqref{comb:b-coercive} becomes
\begin{equation}
 \mathcal E_h[u]\ge\tfrac14\|h\nabla u\|^2+\tfrac13\langle|y|\rangle.
 \label{comb:b-scaled-coercive}
\end{equation}
Consequently,
\[
 \|h\nabla u\|^2\le4M,\qquad \langle|y|\rangle\le3M,\qquad
 |h\,b[u]|\le24\sqrt6 Mh\to0.
\]
It follows from \eqref{comb:scaled-form} that
$\langle V_4\rangle\le M+O(h)$. We also have
$\langle|y|^{-2}\rangle\le M$ by \eqref{comb:b-angular}.

Write the spatial and color generators as sums of orbital and
fermion contributions,
\[
 \mathcal J_{ij}=L_{ij}+S^F_{ij},\qquad
 G_a=L_a^{\rm color}+G_a^F,\qquad
 \|S_{ij}^F\|\le6,\qquad \|G_a^F\|\le8\sqrt2.
\]
The total spatial generators act within a finite-dimensional
representation and the total color generators annihilate $u$.
Since the orbital and fermion rotations commute, we can
differentiate the orbital action on $u$ by differentiating the
total rotation and the inverse fermion rotation. This justifies
acting with the orbital generators even though their coefficients
grow with $|y|$.

In our normalization the $\Spin(9)$ vector has quadratic Casimir
eight. Using $2\rho=(7,5,3,1)$ from the sum of the positive roots,
we find
\[
 C_2(\lambda)=\sum_{i=1}^4\lambda_i(\lambda_i+9-2i)
       =8k^2+48k+78,\qquad
 \sum_{i=1}^4\lambda_i^2=8k^2+24k+36.
\]
The first expression is the sum of $\|\mathcal J_{ij}u\|^2$ over
all 36 rotation planes. The second is the contribution from the
four commuting generators in the $12$, $34$, $56$ and $78$ planes,
whose eigenvalues on $u$ are $(2k+6,2k,0,0)$. Subtracting gives
\begin{equation}
 \sum_{\rm nonCartan}\|\mathcal J_{ij}u\|^2=24k+42.
 \label{comb:b-casimir-residual}
\end{equation}
Thus the two large angular momenta are of order $k$, while the
root mean square fluctuations of the other 32 components are at
most of order $\sqrt{k}$. The fermions can change any component
by at most six. In particular, for the four commuting generators
we have $\|(hL_{ij}-J^0_{ij})u\|\to0$, while
\[
 \sum_{\rm nonCartan}\|hL_{ij}u\|^2
       \le 2h^2(24k+42)+2h^2\cdot32\cdot6^2
       =48h+2388h^2\to0.
\]
Similarly, Gauss' law gives
$\|hL_a^{\rm color}u\|=h\|G_a^Fu\|\le8\sqrt2h$.
We have therefore fixed all 36 components of the rescaled orbital
angular momentum and all three color generators in mean square.

\subsection{Controlling the probability at large positions and momenta}

To take the classical limit we associate a probability distribution
on phase space with each quantum state. We compute the overlaps
of $u$ with minimum uncertainty Gaussian wave packets centered at
position $q$ and momentum $p$. Here $q,p\in\RR^d$, with $d=27$.
The resulting probability distribution is called the
\emph{Husimi distribution}. For background on the semiclassical
limit see \cite{EvansZworski02}. We use
\[
 \phi^h_{q,p}(y)=(\pi h)^{-d/4}
 e^{-|y-q|^2/(2h)+ip\cdot(y-q)/h},\qquad
 d\nu_h=\|\langle\phi^h_{q,p},u\rangle\|_{\mathcal F_{\rm B}}^2
                 \frac{dq\,dp}{(2\pi h)^d}.
\]
The overlap is taken in the spatial coordinates. Its squared norm
sums the probabilities over the fermion polarizations. Integrating
over $p$ gives the position probability density smeared by a
Gaussian of variance $h/2$ in each direction. In particular,
$\int d\nu_h=\|u\|^2=1$. Similarly, integrating over $q$ gives
the momentum distribution for $-ih\nabla_y$ smeared by the same
Gaussian. Both smearings disappear as $h\to0$.

The mean square displacement due to either smearing is $dh/2$.
The triangle inequality for position and the vanishing mean of
the Gaussian for momentum give
\begin{equation}
 \int|q|\,d\nu_h\le\langle|y|\rangle+\sqrt{dh/2},\qquad
 \int|p|^2d\nu_h=\|h\nabla u\|^2+dh/2.
 \label{comb:b-husimi-moments}
\end{equation}
By \eqref{comb:b-scaled-coercive}, the probabilities of $|q|>A$
and $|p|>P$ are bounded by $C/A$ and $C/P^2$, respectively,
uniformly in $h$. We can therefore keep all but an arbitrarily
small probability in a fixed bounded region of phase space as
$h\to0$. This property is called \emph{tightness}. It ensures
that a further subsequence converges weakly to a probability
distribution $\nu$ of total mass one. In other words,
$\int f\,d\nu_h\to\int f\,d\nu$ along this subsequence for every
bounded continuous function $f$ on phase space. The qualification
that $f$ be bounded will be important when we estimate the energy.

\subsection{Support of the limiting measure}

We now show that the limiting distribution assigns probability
one to configurations satisfying Gauss' law and $J=J^0$. The
key observation is that rotating a coherent state just rotates
its center in phase space. Its Gaussian width is unchanged.

Each of the 36 constraints $J_{ij}(q,p)-J^0_{ij}=0$ and the
three constraints $g_a(q,p)=0$ has the form
\[
 F(q,p)=(Aq)\cdot p-c=0,\qquad A^T=-A,
\]
where $A$ generates the corresponding spatial or color rotation
of the 27 coordinates. The quantum operator is
$\widehat F_h=-ih(Ay)\cdot\nabla_y-c$.
By Appendix~\ref{sec:two-d0-highest-momenta},
$\|\widehat F_h u\|\to0$ for every such constraint.

Write $z=y-q$ and $\phi=\phi^h_{q,p}$. Since
$-ih\nabla_y\phi=(p+iz)\phi$ and $(Az)\cdot z=0$, we have
\begin{equation}
 \widehat F_h\phi=F(q,p)\phi+
       \big[(Az)\cdot p+i(Aq)\cdot z\big]\phi .
 \label{comb:b-packet-rotation}
\end{equation}
The error in replacing $\widehat F_h$ on the packet by its
classical value is linear in $z$. To estimate its effect on
the overlaps, integrate first over $p$ as in the normalization
of $\nu_h$. For each coordinate $m$ we obtain
\[
 \int\|\langle z_m\phi,u\rangle\|_{\mathcal F_{\rm B}}^2
          \frac{dq\,dp}{(2\pi h)^d}
 =\int \|u(y)\|_{\mathcal F_{\rm B}}^2\,dy
   \int z_m^2\frac{e^{-|z|^2/h}}{(\pi h)^{d/2}}\,dz
 =\frac h2\|u\|^2 .
\]
On any fixed bounded region $K$ of phase space the coefficients
of $z_m$ in \eqref{comb:b-packet-rotation} are bounded. We can
move $\widehat F_h$ from the Gaussian to $u$ in the inner product
since both are in the domain of the rotation generator. Taking
the overlap of \eqref{comb:b-packet-rotation} with $u$ and using
the preceding variance estimate gives
\begin{equation}
 \int_K |F(q,p)|^2\,d\nu_h
 \le 2\int\|\langle\phi,\widehat F_h u\rangle\|_{\mathcal F_{\rm B}}^2
              \frac{dq\,dp}{(2\pi h)^d}+C_Kh
 =2\|\widehat F_h u\|^2+C_Kh .
 \label{comb:b-local-constraint}
\end{equation}
Here we extended the first integral on the right to all of
phase space. For the error term, Cauchy--Schwarz in the sum
over $m$ and the variance $h/2$ for each coordinate allow us to take
$C_K=d\sup_K(|A^Tp|^2+|Aq|^2)$ for normalized $u$. Thus we need
no bound on the second moment of position.

The right hand side tends to zero. For any continuous cutoff
$0\le\chi\le1$ supported in $K$, weak convergence therefore gives
$\int\chi|F|^2d\nu=0$. Taking cutoffs equal to one on successively
larger balls shows that $F=0$ with probability one. Applying this
argument to all 39 constraints shows that the limiting probability
distribution is supported on the set of points in classical phase
space that satisfy Gauss' law and have the prescribed angular momenta,
\begin{equation}
 \operatorname{supp}\nu\subseteq\{g=0,\ J=J^0\}.
 \label{comb:b-measure-support}
\end{equation}

\subsection{The energy lower bound}

A small probability at very large position or momentum can still
carry a finite amount of energy. Since the kinetic energy and
the quartic potential are nonnegative, any such contribution can
only increase the energy. The Yukawa contribution, which can have
either sign, vanishes in the rescaled energy by
\eqref{comb:b-scaled-coercive}.

To make this argument precise, choose smooth radial cutoffs
$0\le\chi_A,\chi_D\le1$ of compact support increasing to one as
$A,D\to\infty$. Set
\[
 K_A(p)=\tfrac12|p|^2\chi_A(p),\qquad W_D(q)=V_4(q)\chi_D(q).
\]
At fixed $A,D$ we can use weak convergence for $K_A+W_D$.
By \eqref{comb:b-husimi-moments},
\[
 \int K_A\,d\nu_h\le\tfrac12\|h\nabla u\|^2+dh/4 .
\]
Smearing $W_D$ with the position Gaussian changes it by at most
$\|\nabla W_D\|_\infty\sqrt{dh/2}$, uniformly in position.
Since $W_D\le V_4$, taking the limit along the same subsequence gives
\[
 \int(K_A+W_D)\,d\nu
 \le\liminf_{h\to0}\bigl(\tfrac12\|h\nabla u\|^2+\langle V_4\rangle\bigr).
\]
As we remove the cutoffs, the integrand on the left increases to
the full classical energy. By monotone convergence the integrals
increase to its expectation value. Since $\nu$ has total mass one
and is supported on the constraint surface by
\eqref{comb:b-measure-support}, the classical bound
\eqref{comb:classical-min} gives
\[
 \liminf_{k\to\infty}\frac{E_k}{k^{4/3}}
 \ge\int\bigl(\tfrac12|p|^2+V_4(q)\bigr)d\nu
 \ge C_0\nu(\RR^{54})=3\,2^{2/3}.
\]
Together with the trial state of \eqref{comb:b-sharp-trial},
this proves \eqref{comb:bfss-law},
\[
 E_k=3\,2^{2/3}k^{4/3}+o(k^{4/3}).
\]
The classical rotating configuration thus determines the leading
energy without any assumption about the wavefunction of the
lowest energy state in this symmetry sector.

\section{The \texorpdfstring{$\U(2)$}{U(2)} Hamiltonian and its physical states}
\label{app:pair-model}

We give the fermionic completion of \eqref{pair:V}. Two checks
will be useful at large separation. The ground state of the
off-diagonal oscillators must obey Gauss' law, and the remaining
Hamiltonians must have precisely the normalization used for a
single D0-brane.

\subsection{Charges and rotations}

The vector multiplet contains the five Hermitian matrices $X^\mu$
and their fermionic partners $\lambda_A$, with $A=0,1,2,3$ labeling
the generators of $\U(2)$. After removing its free trace, the adjoint
hypermultiplet contains three quaternions $Y_c$ and their fermionic
partners $\eta_c$, with $c=1,2,3$. The $n$ fundamental hypermultiplets
contribute another $2n$ quaternions $q_{af}$ and their fermionic
partners $\chi_{af}$, where $a=1,2$ labels color and $f=1,\ldots,n$
labels flavor.

We collect the $3+2n$ quaternions into $z_h$ and their fermionic
partners into $\psi_h$. Each $\lambda_A$ and $\psi_h$ has eight
real components. The $56+16n$ real fermions $\Xi=(\lambda,\psi)$
obey $\{\Xi_M,\Xi_N\}=\delta_{MN}$ on a common fermion Fock space.

We need the infinitesimal gauge transformations in both the adjoint
and fundamental representations. For a Hermitian matrix $K$ let
\[
 a(K)_{AB}=i\Tr T^A[K,T^B],\qquad
 A(K)z=\left.\frac{d}{dt}\right|_{0}e^{itK}\cdot z .
\]
On the $Y_c$, $A(K)$ acts by the restriction of $a(K)$ to the
three traceless colors. On the two quaternions of each fundamental
hypermultiplet it acts by
$-\operatorname{Im}K\otimes\one_4+\operatorname{Re}K\otimes L_I$.
Here we take the real and imaginary parts entry by entry. We use
the matrices of Appendix~\ref{sec:d1-conventions}. Put
$s_r=s^{r+1}$ for $r=1,2,3$, and let $\mathbb J_r$ act by
$R_I,R_J,R_K$, respectively, on every quaternion. Define
\[
 F(v)_h=\sum_jv_h^j s^j,\quad
 D_A=-\frac12\sum_r(z^t\mathbb J_r A(T^A)z)s_r,\quad
 k_A^{\mu\nu}=-i\Tr T^A[X^\mu,X^\nu].
\]
Thus $F(v)$ is a row of $3+2n$ eight-by-eight matrices, one for
each quaternion. The three coefficients of $D_A$ are
the $T^A$ components of $\mu_R$, $(\mu_C-\mu_C^\dagger)/i$ and
$\mu_C+\mu_C^\dagger$ in that order. With
$\gamma^{\mu\nu}=[\gamma^\mu,\gamma^\nu]/2$ the eight charges are
\begin{align}
 Q={}&\sum_A\left(\gamma^\mu p_{X_A^\mu}
       -\sum_{\mu<\nu}k_A^{\mu\nu}\gamma^{\mu\nu}+D_A\right)\lambda_A
       +F(p_z)\psi+\sum_\mu\gamma^\mu F(A(X^\mu)z)\psi .
 \label{pair:Q}
\end{align}
When the five $X^\mu$ are simultaneously diagonal, their diagonal
entries give the transverse positions of the two D0-branes.
Since $F(L_Iv)=F(v)s^2$ for a single quaternion, the mass coupling
of the fundamental fermions in each color agrees precisely with
that of the corresponding one-D0 system in \eqref{comb-ff-charges}.

Write $G(K)$ for the orbital generator $(\delta Z)\cdot p$ on
$Z=(X,z)$ plus $i\Xi^t A_f(K)\Xi/2$. Here $A_f$ acts by $a(K)$
on the adjoints. On $\chi$ it acts by
$-\operatorname{Im}K\otimes\one_8-\operatorname{Re}K\otimes s^2$.
This follows from invariance of $F(p_z)\psi$. On smooth wavefunctions
of compact support in the Cartesian coordinates we find
\begin{align}
 \{Q_a,Q_b\}&=2\delta_{ab}H+2\gamma^\mu_{ab}
                        \sum_A X_A^\mu G(T^A),\nonumber\\
 H&=-\tfrac12\Delta+V+\tfrac i2\Xi^t\mathcal Y\Xi .
 \label{pair:algebra}
\end{align}
The nonzero blocks of the real skew matrix are
\begin{align}
 \mathcal Y_{\lambda\lambda}
 &=-a(X^\mu)\otimes\gamma^\mu,\qquad
 \mathcal Y_{\eta\eta}=a(X^\mu)|_{\rm traceless}\otimes\gamma^\mu,
 \nonumber\\
 \mathcal Y_{\chi_f\chi_g}
 &=-\delta_{fg}\big(\operatorname{Re}X^\mu\otimes\gamma^\mu s^2
                   +\operatorname{Im}X^\mu\otimes\gamma^\mu\big),
 \nonumber\\
 \mathcal Y_{\lambda_A,\psi}&=-F(A(T^A)z)
                         =-\mathcal Y_{\psi,\lambda_A}^t .
 \label{pair:Y}
\end{align}

To check the signs in \eqref{pair:algebra} and \eqref{pair:Y},
we square an arbitrary real linear combination of the supercharges.
For a real unit spinor $\xi$ write
\[
 \xi^t Q=(c_M^u p_u+w_M)\Xi_M ,
\]
where $u$ runs over the Cartesian coordinates and $w_M$ depends
only on these coordinates. The terms quadratic in momenta give
the kinetic energy. The terms linear in momenta give the orbital
part of the gauge generator. The remaining terms come from
squaring $w_M\Xi_M$ and commuting the momenta through $w_M$.

Set $P=\xi\xi^t$, $v^\mu=\xi^t\gamma^\mu\xi$ and
$P_\pm=(1\pm\gamma(v))/2$. By rotating $\xi$ to the first
coordinate with $\Spin(5)=\mathrm{Sp}(2)$ one finds
\[
 \sum_j(s^j)^t P s^j=P_+,\qquad
 \sum_\mu\gamma^\mu P\gamma^\mu=P_-+P .
\]
When we square $w_M\Xi_M$, the terms proportional to $s_r$ in
$F(A(X^\mu)z)F(A(X^\nu)z)^t$ cancel the cross term between
$-\sum_{\mu<\nu}k_A^{\mu\nu}\gamma^{\mu\nu}$ and $D_A$.
Indeed the coefficient of $s_r$ in
$F(a)F(b)^t$ is $a^t\mathbb J_r b$, and
$(A(X)z)^t\mathbb J_r A(Y)z$ is minus the $r$th moment paired
with $-i[X,Y]$. The antisymmetrized product of two commutators
vanishes under the trace by the Jacobi identity. Thus
$(w_M\Xi_M)^2=w^tw/2=V$. The gauge transformation in the terms
linear in momenta has parameter $v^\mu X^\mu$. Its vector field
has zero divergence, so ordering the momenta adds no scalar term.

The fermion bilinears arise from $[p_u,w_N]=-i\partial_u w_N$.
Set $T_{MN}=c_M^u\partial_u w_N$.
The vector block of $T-T^t$ contains
$\{P_-+P,\gamma^\mu\}-\{P,\gamma^\mu\}
=\gamma^\mu-v^\mu\one$. For a quaternion generator
$a\otimes\one+b\otimes L_I$, $a$ skew and $b$ symmetric, the
hyper block of $T$ is $P_+\gamma^\mu(-a+b s^2)$, suppressing
tensor products. Antisymmetrizing replaces $P_+\gamma^\mu$
by $\gamma^\mu+v^\mu\one$. In the mixed block the two
contributions are $(P_-+P)F(A(T^A)z)$ and
$(P_+-P)F(A(T^A)z)$, using the derivative of the moment.
Consequently $T-T^t=-\mathcal Y-A_f(v^\mu X^\mu)$.
The bilinear $-i\Xi^t(T-T^t)\Xi/2$ therefore gives both the
Yukawa coupling in $H$ and the fermionic part of the gauge
generator. Comparing coefficients of $\xi_a\xi_b$ recovers
\eqref{pair:algebra}. Taking the trace over the supercharge indices
gives $H=\tfrac18\sum_a Q_a^2$, so $H$ is nonnegative even before
we impose Gauss' law.

For the fundamental fermions it is convenient to interchange
creation and annihilation operators relative to
Appendix~\ref{sec:d1-conventions}. We take $w_k=v_k^\dagger$ as
creation operators, suppressing the color and flavor indices.
For each color there are $4n$ modes, so the new occupation number
is $N_w=4n-N_\psi$. The contribution of these fermions to the
corresponding diagonal gauge generator is therefore
\[
 2n-N_\psi=N_w-2n ,
\]
in agreement with \eqref{comb-ff-gauss}.

For a gauge rotation $U$ and a flavor rotation $F$, the field
transformation acts on the one-particle basis by
$U^t\otimes\one_4\otimes F^{-1}$. On products of creation operators
we transform each factor, keeping the fermion signs when we
interchange the colors. Normal ordering subtracts half the
one-particle gauge trace, $2n\Tr K$, so the vacuum transforms by
$(\det U)^{-2n}$. The field transformation includes pullback by
$U$. Its inverse acts on states, with the same invariant subspace.
The center of $\SU(n)$ acts by a gauge rotation.

Left rotations act by left multiplication on $Y$ and right
rotations by right multiplication on $Y,q$. The corresponding
infinitesimal rotations of the fermions act by $-s_r$ on $\eta$
and $s_r$ on $\lambda$, respectively. Write $G_R^r$ for the
generator of the right rotation, including both the orbital and
fermionic contributions. In the conventions of
\eqref{d1:symmetry-generators}, $G_R^r$ generalizes $R_{r+1}$ and
the R-spin generators are $J_R^r=-G_R^r/2$.

Exponentiating the rotations in the four fermion planes gives
$16\Xi_1\cdots\Xi_8$ for a $2\pi$ spatial rotation on each
eight-component fermion, with the indices taken within that block.
The product of the nontrivial central elements of $\Spin(5)$,
$\SU(2)_L$ and $\SU(2)_R$ acts as the gauge transformation
$-\one_2$. Their product therefore acts trivially on physical states.

\subsection{Zero energy and nonzero R-spin}

We now show that every normalizable zero-energy state is an
$\SU(2)_R$ singlet. This excludes zero energy in both families
of representations in Theorem~\ref{thm:pair-d4}.

As in the abelian case, the part of each supercharge linear in
the momenta squares to $|p|^2/2$. We can therefore repeat the
argument of Appendix~\ref{sec:d1-domains-weyl}. If $u$ belongs to the
domain of $Q_a^*$, its first derivatives are locally square integrable. For a solution of
$Q_a^*u=\pm iu$, a radial cutoff of radius $R$ gives
$\|\chi_Ru\|\le C\|u\|/R$. Taking $R\to\infty$ shows that $u=0$.
Smoothing and averaging over the gauge group give a graph core
of smooth gauge invariant wavefunctions of compact support.

On this space \eqref{pair:algebra} gives the same energy
$\|Q_a u\|^2$ for each of the eight supercharges. Their graph
norms therefore agree with the energy norm. As in the abelian case
this gives $D(Q_a)=D(H^{1/2})$ and $Q_a^2=H$ for the physical
operators. Rotations mix the supercharges but leave the sum
$\tfrac18\sum_a\|Q_a u\|^2$ invariant. The local gradient bound and Rellich's
theorem imply that multiplication by a bounded function of compact
support is a compact map from $D(H^{1/2})$ with the energy norm
to $L^2$.

The key observation of \cite{SethiSternInvariance} is that each
R-symmetry generator can be written as a sum of anticommutators
with the supercharges. Since every supercharge annihilates a
zero-energy state, we expect the matrix elements of these generators
between zero-energy states to vanish. Some care is needed because
the operators $v_a^r$ in the anticommutators grow linearly with
the coordinates. In our normalization,
\[
 G_R^r=\sum_a\{Q_a,v_a^r\},\qquad
 v^r=-\frac1{10}\sum_{A,\mu}X_A^\mu\gamma^\mu s_r\lambda_A
      +\frac18\sum_{h,j}z_h^j s_r s^j\psi_h .
\]
In the sum over $a$, each of the five gamma matrices squares to
the identity, giving $i\lambda^ts_r\lambda/2$. The hypermultiplet kinetic term gives
the orbital rotation and
$\sum_j(s^j)^ts_rs^j=0$ removes the other fermion term.
The terms in $Q$ independent of momenta give vanishing traces.

For a zero mode $u$ of fixed R-spin, $w=G_R^r u$ is also a zero
mode. Take the matrix element of the identity for $G_R^r$ between
$\chi_R w$ and $u$, where $\chi_R$ cuts off between radii $R$
and $2R$. Since $Q_a u=Q_a w=0$, only the commutator of each
supercharge with the cutoff remains on the right.
The factor $O(1/R)$ cancels the growth of $v^r$, leaving a bound
by $C\|w\|_{\rm annulus}\|u\|_{\rm annulus}$ which tends to zero.
The left hand side tends to $\|w\|^2$. Thus every $G_R^r$
annihilates $u$.

\subsection{A fermion singlet for one D4-brane}

For the trial state in \eqref{pair:radial} we need a fermion
state invariant under both gauge transformations and rotations.
We first construct such a state for the traceless adjoint fermions.
Quantizing the eight real components of a single $\lambda_c$ gives
the $\Spin(5)\times\SU(2)_R$ representations
\[
 (\mathbf5,0)\oplus(\mathbf4,\tfrac12)\oplus(\mathbf1,1),
\]
where the entries give the dimension of the $\Spin(5)$
representation and the R-spin. For $\eta_c$ the same decomposition
holds with $\SU(2)_L$ in place of $\SU(2)_R$.

Take the vacuum annihilated by $(\lambda_c+i\eta_c)/\sqrt2$ for
all three colors. It is gauge invariant since a gauge rotation
acts on both sets of fermions by the same orthogonal color matrix.
For each color the paired vacuum is also invariant under the
simultaneous $\Spin(5)$ rotation of $\lambda_c$ and $\eta_c$.
Its reduced density matrix for $\lambda_c$ is $\one_{16}/16$,
since every nonconstant product of distinct $\lambda_c$ components
has vanishing expectation value. The probability of finding
$\lambda_c$ in the $\mathbf5$ is therefore $5/16$. In this component
$\eta_c$ must also be in the $\mathbf5$, with the two vectors
coupled to a $\Spin(5)$ singlet. Both have left and right spin zero.

The three colors are paired independently, so this component
has probability $(5/16)^3$. This proves that the vacuum has a
nonzero rotation singlet component. Projecting separately in
each color could spoil gauge invariance since gauge rotations
mix the colors. We therefore average the paired vacuum over the
global rotation group, which commutes with the gauge group.

It remains to combine the fundamental fermions with the trace
fermion $\lambda_0$. We construct a gauge invariant $\mathbf5$
of $\Spin(5)$ from four fundamental creation operators. For
$\Spin(5)=\mathrm{Sp}(2)$, antisymmetric tensors on the spinor
representation decompose as
\[
 \wedge^2\mathbf4=\mathbf1\oplus\mathbf5 .
\]
The symplectic form $\omega$ spans the singlet. The $\mathbf5$
consists of the two-forms $A$ with vanishing symplectic trace,
$\omega^{ab}A_{ab}=0$, also called primitive two-forms.

Write $w_{ia}$ for the fundamental creation operators, where $i$
labels color and $a$ is a spinor index. For an antisymmetric
matrix $M$ form the symmetric two-by-two color matrix
$p^M_{ij}=w_{ia}M_{ab}w_{jb}$. The term linear in $t$ in
$\det p^{\omega+tA}$ transforms as a $\mathbf5$ and has gauge
factor $(\det U)^2$. This cancels the vacuum factor $(\det U)^{-2}$
for one flavor. To check that the linear term is nonzero, take
$\omega_{12}=\omega_{34}=1$ and $A_{12}=-A_{34}=1$ with the
other independent entries zero. The coefficient of
$w_{11}w_{12}w_{21}w_{22}$ in this term is $12$. Contracting
this $\mathbf5$ with the $\mathbf5$ of $\lambda_0$ and taking
the tensor product with the projected adjoint vacuum gives the
desired singlet.

\section{The escape channels of two D0-branes}
\label{app:pair-escape}

The difficulty in estimating the energy of separated D0-branes
is that a small fractional error in an oscillator frequency can
give an arbitrarily large error in the energy. We keep the
cancellation with the fermions until we have obtained an estimate
at fixed spin.

There are three possibilities to consider. The two D0-branes can
move away from the D4-branes together, they can separate from one
another, or the fundamental hypermultiplets can become large.
The last possibility is particularly important for several D4-branes
because of the Higgs branch. We will see how the quantum numbers
in Theorem~\ref{thm:pair-d4} exclude escape along this branch.
For one D4-brane we must compare the energies of a pair leaving
together and of two separated D0-branes. For several D4-branes
the flavor quantum numbers also exclude the first process. In
both cases we will derive a lower bound on the energy of separated
branes by reducing the problem to two physical one-D0 Hamiltonians.

Write $c$ for the five trace coefficients of $X$ and $M$ for
the $3\times9$ array of traceless coefficients of $(X,Y)$. We use
\[
 Z=(X,Y,q),\qquad Q=|q|,\qquad |Z|^2=|c|^2+|M|^2+Q^2 .
\]
Here $Q$ denotes the radius of the fundamental hypermultiplets.
In the trial state of Section~\ref{sec:pair-d4} we used $Q$ for
the squared radius on the unit sphere. The pure adjoint potential is
\begin{equation}
 V_{\rm adj}=\sum_{a<b}|M_a\times M_b|^2 ,
 \label{pair:minors}
\end{equation}
where $M_a$ denotes a column. Indeed the mixed terms between
different commutators of the four $Y$'s sum to zero by the
trace Jacobi identity. Each commutator contributes the square
of a color cross product in our normalization.

To bound the breakup threshold from below, it suffices to bound
the mean energy of normalized wavefunctions supported outside
successively larger balls. Indeed, by the local compactness
established in Appendix~\ref{app:pair-model}, a sequence of
normalized states of bounded energy that converges weakly to zero
has vanishing probability in every fixed ball. We first work
with smooth wavefunctions of compact support and then extend the
estimates by approximation in the energy norm.

We separate regions according to the relative sizes of the
coordinates. Multiplying the wavefunction by smooth invariant
cutoffs $\chi_i$ with $\sum_i\chi_i^2=1$ increases the sum of
the kinetic energies by the expectation value of
$\tfrac12\sum_i|\nabla\chi_i|^2$. For cutoffs depending only
on the direction $Z/|Z|$ this error is $O(|Z|^{-2})$.
We first set aside the region $Q\ge t_0|Z|$, treated in
Appendix~\ref{pair:large-q}. On the remaining region we can
take $Q\le 2t_0|Z|$, allowing for overlap of the cutoffs.
We choose $t_0>0$ sufficiently small below.

\subsection{The pair far from the D4-branes}

Take $|M|\le\alpha|c|$ with $\alpha$ small. Since
$(1-4t_0^2)|Z|^2\le(1+\alpha^2)|c|^2$, the distance
$T=|c|/\sqrt2$ of the center of mass from the D4-branes tends
to infinity in this region. Write $K$ for the fundamental oscillator
Hamiltonian at $M=0$, including the fermion mass. The oscillator
has $8n$ real coordinates and frequency $T$. Filling the two
negative-energy modes among the four complex fermion modes per
color and flavor cancels the zero point energy $4nT$. The resulting
ground state is gauge neutral and a flavor singlet. The gap to
the excited states is $T$.

For $n\ge2$ only the fundamental fields carry flavor. The ground
state therefore cannot contribute to the nontrivial flavor
representation in \eqref{pair:rays}.
After dropping the nonnegative quartic term in $q$, the perturbation
of the bosonic potential is bounded below by $-C(T|M|+|M|^2)Q^2$.
The additional fermion couplings are bounded in norm by
$C_n(|M|+Q)$. Using $T^2Q^2\le2(K+4nT)$, $K\ge T$ in this
sector and positivity of the pure adjoint Hamiltonian gives a
lower bound of $T/2$ for small $\alpha$ and large $T$.

For $n=1$ we drop the kinetic energy of the center of mass and,
at fixed $c$, project onto the ground state of $K$. The pure
adjoint Hamiltonian commutes with this projection. We estimate
separately the expectation value of the perturbation in the
ground state and its matrix elements connecting the ground state
to excited states. In the expectation value, terms linear in $M$
vanish by the color trace and terms odd in $q$ vanish by parity.
The remaining terms lower the energy by at most $C|M|^2/T$.

The second and fourth moments of the Gaussian bound the norm of
the coupling to excited states by $C(|M|+T^{-1/2})$. As above,
the excited states retain a gap of order $T$. Completing the
square with half this gap bounds the additional decrease in
energy by
\[
 C\frac{(|M|+T^{-1/2})^2}{T}\le C'(|M|^2/T+T^{-2}).
\]
Since the occupied fermion state is a gauge singlet, the remaining
degrees of freedom obey the adjoint Gauss law. Up to the error
just estimated, their internal Hamiltonian is the relative
Hamiltonian of Section~\ref{sec:comb-bfss}. The identification of the adjoint
fermion term follows directly from \eqref{pair:Y}. The two
opposite transverse Clifford blocks and the four off-diagonal
quaternion blocks form nine Clifford matrices.

As explained in Section~\ref{pair:breakup}, the second $\Spin(9)$
weight of the internal state is at least $m-1$. For any unit
color vector $a$, take $M^ta$ as the first of the three spatial
vectors in the argument leading to \eqref{comb:b-oscillator}.
By \eqref{comb:b-branch} the first weight under the $\Spin(8)$
fixing this vector is at least $m-1$. The fermions contribute
at most six, so the oscillator degree is at least $m-7$.
The sixteen oscillators, including their zero point energy,
therefore contribute at least $(m+1)|M^ta|$. This uses only
half the kinetic energy.

We can improve the bound by averaging over all color directions.
Let $s_i$ be the three singular values of $M$ and $a_i$ the
components of $a$ in the corresponding color basis. For $M\ne0$
put $p_i=s_i^2/\sum_j s_j^2$. Then
\[
 \frac{|M^ta|}{|M|}=\sqrt{\sum_i p_i a_i^2}
 \ \ge\ \sum_i p_i|a_i| .
\]
The average of each $|a_i|$ over the unit two-sphere is $1/2$,
giving a lower bound of $(m+1)|M|/2$.

The sum of the first two Cartan weights of the fermions is
likewise at most six, from four unit planes per color. Thus the
scalar harmonic degree in 27 dimensions is at least $u=2m-8$.
The fermion coupling is bounded below by $-8\sqrt6|M|$ by
\eqref{comb:b-ham}. Including the angular contribution from
the remaining half of the kinetic energy gives
\begin{equation}
 \frac{u(u+25)}{4|M|^2}+b_m|M|\ge B_m,\qquad
 b_m=\frac{m+1}{2}-8\sqrt6,\qquad
 B_m^3=\frac{27}{16}u(u+25)b_m^2 .
 \label{pair:B}
\end{equation}
We use this estimate at large $m$, where $b_m>0$. Since
$|M|^2/T\le\sqrt2\alpha|M|$, we can choose $\alpha$ small
enough that the projection error uses at most half the linear
growth at large $|M|$. Beyond a fixed radius the remaining bound
already exceeds $B_m$. For bounded $|M|$ the error tends to
zero uniformly as $T\to\infty$, leaving the full bound $B_m$.

\subsection{Large hypermultiplets and nearly commuting matrices}
\label{pair:large-q}

We return to the region $Q\ge t_0|Z|$, with no restriction on
the relative sizes of $|c|$ and $|M|$. For $n\ge2$ hold $Y,q$
fixed. If
$h_1\ge h_2$ are the eigenvalues of $II^\dagger+J^\dagger J$,
then $2(h_1+h_2)=Q^2$. In a color basis diagonalizing this
matrix, the terms $\|X^\mu I\|^2+\|JX^\mu\|^2$ in
\eqref{pair:V} give four transverse vectors with squared frequencies
\[
              2h_1,\quad 2h_2,\quad h_1+h_2,\quad h_1+h_2 .
\]
Even at $h_2=0$, three frequencies are at least $Q/\sqrt2$.
At most one transverse vector can remain light. A large first
transverse weight could be carried entirely by this vector.
A large second weight requires angular momentum in the other
transverse directions and hence excitation of the heavy oscillators.

To see this, fix the vector of lowest frequency. Restricting
$(2k+1,2k)$ to the $\Spin(4)$ subgroup fixing this vector gives
a first weight of at least $2k$. Polynomials of oscillator degree
$d$ in the other vectors contribute at most $d$ and the fermions
contribute at most a fixed $C_n$. The oscillator energy is
therefore at least $(2k-C_n)Q/\sqrt2$. The fermion couplings
can lower this by at most $C_n|Z|$. Since $Q\ge t_0|Z|$, the
net lower bound grows linearly with $|Z|$ for sufficiently large
$k$. We have dropped the $q$ kinetic energy, so we never
differentiate the $q$-dependent color basis.

For $n=1$ we can exclude this region directly. The only zeros of
$V$ have $q=0$ and
$\operatorname{rank}M\le1$. To see this, trace the moment
equations to obtain $|I|=|J|$ and $JI=0$. If $I\ne0$, taking
the trace of $B_i[B_1,B_2]$ gives $JB_i I=0$. Both matrices
preserve the line of $I$. In an upper triangular basis the
real equation on this line adds two squared off-diagonal
entries to $|I|^2$, an impossibility. For $I=J=0$ triangularize
the commuting pair and use the same equation, then
\eqref{pair:minors}. Compactness on the unit sphere now gives
quartic growth of $V$ throughout $Q\ge t_0|Z|$.

It remains to consider $Q\le 2t_0|Z|$ outside the region
treated in the preceding subsection. Here $|c|\le C|M|$, so
$|Z|\le C'|M|$ and $Q\le C''t_0|M|$. A commuting configuration
of two D0-branes has all nine traceless matrices proportional
to a single color generator. Equivalently, $M$ has rank at most
one. Outside a fixed narrow neighborhood of the rank-one
matrices on the sphere $|M|=1$, \eqref{pair:minors} is strictly
positive. By homogeneity this gives a lower bound proportional
to $|M|^4$. The cross term in the moment map potential can
lower the energy by at most $C|M|^2Q^2$. We therefore choose
the width of the neighborhood first and then $t_0$ small enough
that the quartic growth persists outside it.

Near rank one we separate the relative position of the D0-branes
from the fluctuations of the strings connecting them. We temporarily
distinguish the two D0-branes and impose interchange symmetry later.
Write
\[
 M=\nu u^t+N,\quad |\nu|=1,\quad \nu^tN=0,\quad Nu=0,\qquad
 \rho=\sqrt2|u|,\quad x_{1,2}=(c\pm u_X)/\sqrt2 .
\]
The largest singular value $|u|$ is simple and $\nu$ is the
corresponding unit color vector. The nine-vector $u=(u_X,u_Y)$
has five transverse and four parallel components. At $N=0$ the
separation vector is $\sqrt2u$, and $x_1,x_2$ are the transverse
positions. The two choices $(\nu,u)$ and $(-\nu,-u)$ interchange
the branes. This is the ordered double cover of the configurations
near rank one.

The constraints on $N$ leave a two-by-eight array of independent
coordinates normal to the commuting configurations. These are the
sixteen physical off-diagonal bosonic fluctuations. Their quadratic
potential in \eqref{pair:minors} is $\rho^2|N|^2/2$. There is no
cubic term since a cross product of two columns of $N$ is parallel
to $\nu$, while a cross product with $\nu$ is perpendicular to it.

\subsection{The displaced oscillator}

The fundamental hypermultiplets exert a force on the off-diagonal
oscillators, shifting their equilibrium position away from $N=0$.
At fixed $q$ this displacement tends to zero as the D0-branes
separate. The associated change in energy can remain finite because
the oscillator frequency grows with the separation.

We localize to shells $\rho\asymp R$, meaning that $\rho/R$ lies
between two fixed positive constants. For $Q$ we take a bounded
region $Q\le S$ with $S$ fixed and large, followed by successive
shells $S\le Q\le 2S$ with $S$ doubled at each step. We allow
slight overlaps for the smooth cutoffs. On these growing shells
we write $Q\asymp S$. Let $q_i$ be the two color rows of $q$ in
a basis diagonalizing $\nu\cdot T$.
Write
\[
 V_X=\tfrac12\sum_i |x_i|^2|q_i|^2,\qquad
 W_d=\tfrac12\|\boldsymbol\mu_{q,\rm diag}\|^2,\qquad
 C_o=\tfrac12\|\boldsymbol\mu_{q,\rm off}\|^2 ,
\]
where we split the contribution of $q$ to the Hermitian triplet
of Appendix~\ref{app:pair-model} into diagonal and off-diagonal
parts. The terms linear in $N$ come from the moment maps and
the $X$-dependent mass term. We denote their coefficients by
$L_Y$ and $\Pi L_X$, respectively, where $\Pi$ projects onto
the normal space. They obey
\begin{equation}
 |L_Y|^2=2\rho_Y^2 C_o,\qquad L_Y\cdot\Pi L_X=0,\qquad
 |\Pi L_X|^2\le CS^2 V_X,\qquad \rho_Y=\sqrt2|u_Y| .
 \label{pair:source}
\end{equation}
For example, at $N=0$ rotate the parallel quaternion to give
$B_1=0$ and $B_2=\diag(d/2,-d/2)$ with $d=|u_Y|$.
For the fluctuations perpendicular to $u_Y$, write the off-diagonal
entries of $B_1,B_2$ as $(a,b)$ and $(w,-\bar w)$. A fluctuation
along $u_Y$ does not change the moment maps to first order.
If the off-diagonal matter entries in $\mu_R$
and $\mu_C$ are $s$ and $(t,l)$, the shifted entries are
$s-2dw$ and $(t-da,l+db)$. The normal lengths are measured
by $2|a|^2+2|b|^2+4|w|^2$. This proves the first identity.
The $X$ source before projection has squared norm
$2|x_1+x_2|^2|(II^\dagger+J^\dagger J)_{12}|^2$.
Cauchy's inequality gives the bound and the projection adds
parallel components only along $u_Y$.

The force from the moment maps alone can be of order $RS^2$.
The corresponding displacement is of order $S^2/R$, but the
energy decrease can be of order $S^4$, the same order as $C_o$.
Put $N=y+N_0$ with $N_0=-(L_Y+\Pi L_X)/\rho^2$. Completing
the square leaves
\begin{equation}
 C_o-\frac{|L_Y+\Pi L_X|^2}{2\rho^2}
 =\frac{2|u_X|^2}{\rho^2}C_o-\frac{|\Pi L_X|^2}{2\rho^2}
 \ge -C(S/R)^2V_X .
 \label{pair:loss}
\end{equation}
In particular, when the separation is entirely parallel to the
D4-branes, the displacement due to $L_Y$ cancels all of $C_o$.
Besides \eqref{pair:loss}, $\rho^2|y|^2/2$ and $V_X$, the
remaining potential terms are nonnegative. They include the square
$\tfrac12\|\boldsymbol\mu_{q,\rm diag}+\boldsymbol\mu_Y^{(2)}(N)\|^2$,
where the second term is quadratic in $N$. On bounded shells
retain $W_d$ at a cost $CS^2|y|^2+CS^6/R^2$. For $n=1$ we
can do this even on growing shells since
$W_d=(|q_1|^4+|q_2|^4)/8\ge Q^4/16$. For several flavors
we drop the whole square on growing shells. Expanding it
would introduce an error $CS^6/R^2$ larger than the lower bound
linear in $S$ that we obtain below,
for example when $S=R/\log R$.

The off-diagonal fermion mass is the product of an antisymmetric
matrix acting on the two off-diagonal colors and a real symmetric
$16\times16$ matrix. By \eqref{pair:Y} the latter has diagonal
blocks given by opposite transverse Clifford contractions
with $x_1-x_2$, and the off-diagonal blocks are, up to orientation,
$\sqrt2\sum_j u_Y^j s^j$ and its transpose. Its square is
$\rho^2\one_{16}$ and its trace vanishes. Filling the eight
negative-energy modes gives relative gauge charge $8-8=0$ and
energy $-8\rho$, canceling the zero point energy of the sixteen
bosonic oscillators. Let $\Omega$ be the product of this filled
fermion state and the normalized Gaussian centered at $N_0$.
Write $P$ for the projection onto $\Omega$ and $H_{\rm root}$
for the off-diagonal fermion mass term. The combined oscillator
Hamiltonian has a gap $\rho$ and satisfies
\begin{equation}
 K=\tfrac12(-\Delta_y+\rho^2|y|^2)+H_{\rm root}
 \ge\rho(1-P),\qquad
 \tfrac12(-\Delta_y+\rho^2|y|^2)\le K+8\rho .
 \label{pair:gap}
\end{equation}

\subsection{The kinetic energy after projection onto the oscillator ground state}

We need to retain the slow kinetic energy with its correct
coefficient. For example, reducing the $q_i$ kinetic energy by
a fixed fraction reduces the zero point energy of the $q_i$
oscillator by a fixed fraction. The resulting error grows like
$|x_i|$ and can spoil the cancellation with the fermion mass
even when the fraction is very small.

The normal coordinates $N$ describe departures from a commuting
configuration. Their basis changes as we vary $\nu$ and $u$.
We call a derivative \emph{horizontal} if we vary the remaining
coordinates while parallel transporting the normal basis and
holding the components of $N$ in that basis fixed. For instance,
differentiating $\nu^tN=0$ and $Nu=0$ gives
\[
 \nu^t dN=-d\nu^t N,\qquad (dN)u=-N\,du .
\]
Thus in $dM=d\nu\,u^t+\nu\,du^t+dN$ the two displacements
$|u|d\nu$ and $du_\perp$ mix, where $du_\perp$ is perpendicular
to $u$. The matrix $\mathcal B$ taking these displacements to
their components in $dM$, and its Jacobian $\mathcal J$, are
\[
 {\cal B}=\begin{pmatrix}\one_2&-N/|u|\\-N^t/|u|&\one_8\end{pmatrix},
 \qquad {\cal J}=\det(\one_2-NN^t/|u|^2),
\]
where we use orthonormal bases perpendicular to $\nu$ and $u$.
The metric in these directions is $\mathcal B^t\mathcal B$.
The other directions have the identity metric. The two angular
directions of $\nu$ supply a further factor $|u|^2$ in the
volume element. Multiplying the wavefunction by
$|u|\sqrt{\mathcal J}$ therefore restores the product measure
$d\nu\,du\,dN$ with $d\nu$ the area measure on the unit sphere.
The logarithmic derivatives of this factor and the first metric
derivatives are $O(R^{-1})$, and their derivatives are $O(R^{-2})$.
Transport of the normal basis preserves volume. Integration by
parts thus bounds the resulting correction to the energy by
$O(R^{-2})$.

We extend wavefunctions supported in this neighborhood by zero
to all $N$ and now translate to $y=N-N_0$. By the chain rule
the horizontal derivative becomes
\[
 D=\nabla-(\nabla N_0)\cdot\partial_y .
\]
Write the transformed wavefunction as
\[
 v=\Omega f+z,\qquad Pz=0 .
\]
Here $f$ is the wavefunction of the remaining degrees of freedom
and $z$ contains all excitations of the off-diagonal oscillators.
The gap in \eqref{pair:gap} allows larger errors in the kinetic
energy of $z$ than in that of $f$.

The negative-energy eigenspace of the real symmetric fermion
mass matrix has a real orthonormal basis locally in the direction
$u/|u|$. Filling all eight modes gives a normalized real state,
unique up to sign. Its Berry connection vanishes in each such
basis since a normalized real state is orthogonal to its derivative.
As the sphere $S^8$ of ordered separation directions is simply
connected, we can choose the sign consistently over the sphere.
Continuous rotations preserve this choice since they could only
change it by a sign. The state is also neutral under relative
gauge rotations. We still have to impose the discrete interchange
of the two colors.

To estimate the mixing between the ground state and the excited
states under differentiation, we use \eqref{pair:source} to obtain
\[
 |N_0|\le CS^2/R,\quad |\nabla_q N_0|\le CS/R,\quad
 |\nabla_{c,u} N_0|\le CS^2/R^2.
\]
The derivative of the Gaussian with respect to $y$ has norm
$O(\sqrt R)$. Derivatives due to the changing width and to the
changing fermion state have norm $O(1/R)$. Consequently, summing
over the $c,u_X,q$ directions and taking norms in the fast variables,
\[
 g=\sum_i\|(1-P)D_i\Omega\|^2\le C(S^2/R+S^4/R^3+R^{-2}),
 \qquad \langle\Omega,D_i\Omega\rangle=0 .
\]

Set $P^\perp=1-P$ and $b=(S/R)^2+R^{-3}$. We extend
$\mathcal B$ smoothly to the identity outside a slightly larger
neighborhood of the commuting configurations, keeping
$\|\mathcal B-\one\|\le\eta$ for small fixed $\eta$.
This changes the Gaussian integrals by $O(e^{-cR^3})$.
Since $\mathcal B-\one$ is linear in $N/|u|$ in the original
neighborhood, its expectation in $\Omega$ is of order
$|N_0|/R=O((S/R)^2)$ up to these tails. Its matrix elements
between the ground state and excited states are controlled by
the Gaussian width $O(R^{-1/2})$ divided by $|u|$, giving
$\|P^\perp\mathcal B P\|=O(R^{-3/2})$. Hence
\[
 {\cal B}\big[(1-C_\eta b)P+(1+4\eta)^{-2}P^\perp\big]{\cal B}^t
 \le\one .
\]
Indeed the excited-state block on the left is below the identity
by at least a constant times $\eta$. Completing the square in
this block gives a correction $O_\eta(R^{-3})$ to the ground-state
block, which we include in $C_\eta b$. Multiplying on the left
by $\mathcal B^{-1}$ and on the right by its transpose gives a
lower bound on the inverse metric. We apply this bound to $Dv$
before dropping the derivatives along the gauge orbit and in
the relative parallel coordinate $u_Y$.

Differentiating $\langle\Omega,z\rangle=0$ gives
$\sum_i\|PD_i z\|^2\le g\|z\|^2$. Since $PD_i v=\Omega\partial_i f
+PD_i z$, Cauchy's inequality gives, for a large fixed $A$ and
$Ab<1$,
\[
 \sum_i\|PD_i v\|^2\ge
 (1-Ab)\sum_i|\partial_i f|^2-\frac{g}{Ab}\|z\|^2 .
\]
Since $g/b\le CR$, choosing $A$ large makes the last term smaller
than any prescribed fraction of the excitation energy.
In $P^\perp Dv$ we can retain all but a small fixed fraction of
$\|P^\perp Dz\|^2$ at a cost $Cg|f|^2$. Restoring the omitted
$PD_q z$ term costs at most $g\|z\|^2$. Undoing the translation
in the resulting $D_q z$ norm gives the usual $q$ kinetic energy
at fixed $N$. Thus the kinetic energy of $f$ retains a coefficient
$1-O(b)$. For $z$ the coefficient of the $q$ kinetic energy can
be made arbitrarily close to one by choosing $\eta$ and the
fraction discarded in Cauchy's inequality sufficiently small.

\subsection{The resulting comparison}

We now combine the kinetic energy estimate with the potential
and fermion terms. By \eqref{pair:gap}, the terms in \eqref{pair:Y}
linear in $y$ can lower the energy by at most the expectation
value of $C_n(R^{-3/2}K+R^{-1/2})$. The shift of the oscillator
center contributes at most $C_n S^2/R$ in magnitude, and
$CS^2|y|^2$ is bounded by $C(S/R)^2K+CS^2/R$. The remaining
coupling of an off-diagonal fermion to a fundamental fermion has
norm $O_n(S)$. Its expectation in the fast ground state vanishes
by fermion parity. The cross term between $\Omega f$ and $z$ is
bounded in magnitude by
$\epsilon R\|z\|^2+C_{n,\epsilon} S^2\|f\|^2/R$.

For the excited component $z$, the zero point energy $2n|x_i|$
of each $q_i$ oscillator cancels the most negative contribution
of the corresponding fermion mass, even if one frequency vanishes.
Reducing the kinetic and potential energies by a small fixed
fraction introduces an error bounded by a small multiple of $R$,
since $|x_i|\le C R$. The excitation gap absorbs this error.
This estimate holds on the entire excited subspace without
imposing any additional gauge constraints.

Since $\Omega$ is neutral, the two diagonal Gauss laws on $f$
are precisely those of the two abelian theories. The diagonal
fermions give the two one-D0 couplings in \eqref{comb-ff-H} and
the eight fermions of the relative parallel motion. The change
of variables from $c,u_X$ to $x_1,x_2$ is orthogonal, so each
transverse kinetic energy has the one-D0 normalization.

Write $h[v]$ for the expectation value of the full physical
Hamiltonian in the transformed coordinates and $h_c[f]$ for the
sum of the two physical one-D0 energy expectations in $f$. We
keep $u_Y$ as a parameter in the latter sum, integrating over it
but omitting its nonnegative kinetic energy. Both expressions
are quadratic in their arguments, without dividing by the norm
squared. For $Q\le S$ we have proved
\begin{equation}
 h[v]\ge (1-Cb)h_c[f]+c_*R\|z\|^2
 -C_n(S^6/R^2+S^2/R+R^{-1/2})\|v\|^2 .
 \label{pair:comp}
\end{equation}
At fixed $S$ the coefficient of $h_c[f]$ tends to one and the
error tends to zero as $R\to\infty$. At the same time an excitation
of the strings connecting the D0-branes costs an energy growing
linearly with $R$. Thus for a sequence of normalized states of
bounded energy in this region, $\|z\|^2=O(1/R)$. The off-diagonal
oscillators approach their ground state, leaving two physical
one-D0 systems.

In factoring out $1-Cb$ we have allowed for an error $O_n(bR)$
from the one-D0 fermion terms, whose norms are $O_n(R)$.
This error is included in \eqref{pair:comp}. Allowing both
orderings of the branes without imposing interchange symmetry
enlarges the space of trial states and thus gives a lower bound.

We must still rule out escape with $Q$ growing more slowly than
the separation, or with $Q/R$ small but fixed. For one flavor,
$W_d\ge Q^4/16$ absorbs the $S^6/R^2$ error when $S/R$ is small.
The zero point energies of the $q_i$ oscillators again cancel the
negative fermion masses. In the fast ground state the remaining
lower bound grows at least as $cS^4-C S-C S^2/R-O(R^{-1/2})$.

For $n\ge2$ on these growing shells, \eqref{pair:comp} holds
with $W_d$ removed from $h_c$ and the $S^6/R^2$ error absent.
Since $|q_1|^2+|q_2|^2=Q^2$, we can localize $f$ to regions
where one of the $|q_i|$ is at least a fixed multiple of $S$.
The localization error is $O(S^{-2})$. For this constituent use
\[
 \tfrac14 |q_i|^2|x_i|^2-2n|x_i|\ge-4n^2/|q_i|^2 .
\]
The remaining mass term and the $x_i$ kinetic energy give an
oscillator of frequency $|q_i|/\sqrt2$. Fix the other transverse
vector and apply the second-weight estimate of
Appendix~\ref{pair:large-q}. For the other constituent the
$q$ oscillator cancels the negative fermion mass. This gives a
lower bound $c k S-C_n(S+S^{-2})$ before the common factor and
the errors in \eqref{pair:comp}. Since $S^2/R=(S/R)S$, the
error proportional to $S^2/R$ cannot offset this growth for
large $k$. The estimate allows either one-D0 system to be near
its Higgs branch.

The order of limits is important. Having chosen the angular
regions, we fix the symmetry representation, taking $k$
sufficiently large when $n\ge2$. We choose the initial cutoff
in $Q$ large enough that the energy on every growing shell
exceeds the proposed finite lower bound and the sum of the
localization errors in $Q$ is arbitrarily small. With this
cutoff fixed we take $R$ to infinity. The remaining radial
localization errors are $O(R^{-2})$, so \eqref{pair:comp}
leaves the full sum of the two one-D0 energies. Only after
bounding the threshold at fixed quantum numbers do we take
the angular momenta large.

Together with the estimate for the pair leaving a single D4-brane
in \eqref{pair:B}, this proves the lower bound in \eqref{pair:floor}.
For several D4-branes it remains to bound $h_c$ in the sectors
\eqref{pair:rays}. We do this in Appendix~\ref{app:pair-spin}.

\minorheading{Reaching the one-flavor threshold}

For the upper bound in Section~\ref{pair:breakup} keep the
two one-D0 packets fixed. For the relative motion along the
D4-brane take a normalized radial wave packet centered at
$|u_Y|=D$ with width $\sqrt D$. As $D\to\infty$ the width
diverges, so the radial kinetic energy is $O(D^{-1})$. The
relative width $1/\sqrt D$ tends to zero, so the branes remain
far apart throughout the packet. Multiply by $\Omega$, cut off
at fixed normal distance and divide by $|u|\sqrt{\mathcal J}$
to return to the original measure.
On the support of the two internal packets, $N_0=O_m(D^{-1})$
and \eqref{pair:loss} is $O_m(D^{-2})$. Differentiating the
Gaussian through its center gives a term of norm $O_m(D^{-1/2})$.
The color derivatives carry a factor $1/|u|$, the centered
Gaussian is invariant under rotations of the normal basis, and
$\mathcal B$ tends to the identity in Gaussian mean square.
The fermion energy cancels the normal zero point energy and the
remaining normal terms vanish in expectation.

Interchanging the colors maps the filled fermion state to the
corresponding state at the opposite separation direction up to
a constant phase in our choice of basis. The two ordered packets
assign different transverse $\Spin(5)$ representations to the
first constituent. Thus their overlap and the matrix element of
the limiting sum of one-D0 Hamiltonians between them both vanish.
Projecting onto states invariant under interchange gives a nonzero
state whose energy after normalization tends to the sum of the
two individual energies.

We can choose arbitrarily many disjoint shells so far out that
the mean energy of each packet lies within $\epsilon$ of this sum.
Disjoint supports make both the overlaps and the off-diagonal
Hamiltonian matrix elements vanish. Thus every normalized linear
combination has mean energy at most the sum plus $\epsilon$.
By the min--max principle, if the bottom of the essential spectrum
were higher, there could be only finitely many independent states
in such a subspace. Letting $\epsilon$ tend to zero gives the
desired upper bound on the breakup threshold.

\section{Dividing the spin and flavor charges}
\label{app:pair-spin}

For $n\ge2$, Appendix~\ref{app:pair-escape} reduces the estimate
of the breakup threshold to a question about two separated
D0-branes. How should we distribute the R-spin and flavor charges
between them to minimize the sum of their energies in
\eqref{pair:comp}? The complication is that the two rotations
have coupled moments of inertia.

First recall why \emph{each} D0-brane must carry a large transverse
angular momentum. Holding the other transverse vector fixed, we
restrict the total $\Spin(5)$ representation $(2k+1,2k)$ to the
$\Spin(4)$ subgroup fixing that vector, as in
Appendix~\ref{pair:large-q}. The first weight is at least $2k$.
The fermions can contribute only a bounded amount at fixed $n$,
so the transverse orbital degree on each D0-brane is at least
$2k-O_n(1)$.

Let $j_i$ be the R-spin of constituent $i$ and $f_i$ the square
root of its quadratic flavor Casimir. As in Section~\ref{pair:breakup},
the relative orbital motion along the D4-branes can carry at most
one unit of R-spin since the total left spin is zero. Thus
$j_1+j_2\ge(3+\delta)k-1$.

For the flavor charges, normalize the generators in the fundamental
representation by $\Tr T^a T^b=\delta^{ab}/2$. On a normalized
state $\Psi$ with the specified constituent and total representations,
form the two vectors
\[
 \mathcal T_i\Psi=(T_i^1\Psi,\ldots,T_i^{n^2-1}\Psi),\qquad
 \|\mathcal T_i\Psi\|=f_i ,
\]
where $T_i^a$ acts on constituent $i$. The total flavor representation
in \eqref{pair:rays} has highest weight $l\theta$ with
$l=(1+\delta)k+4$. Its quadratic Casimir is $l(l+n-1)$.
The triangle inequality and its reverse give
\[
 |f_1-f_2|\le\|(\mathcal T_1+\mathcal T_2)\Psi\|
 =\sqrt{l(l+n-1)}\le f_1+f_2 .
\]

\subsection{The inertia of one constituent}

For one constituent write $A=(I^\dagger,J)$ for the $n\times2$
matrix of hypermultiplet coordinates, with metric
$2\Re\Tr dA^\dagger dA$. As in Section~\ref{sec:singlet-energy},
choose a basis of singular vectors in which the first two rows
of $A$ form the diagonal matrix $\diag(a,b)$ and the remaining
rows vanish. We first take $a>b>0$. Recall from
\eqref{eq:singlet-shape} that
\[
 s^2=2(a^2+b^2),\qquad d=\frac{a^2-b^2}{a^2+b^2},\qquad
 e=\frac{2ab}{a^2+b^2}.
\]
Thus $d^2+e^2=1$ and the moment map potential is $s^4d^2/8$.
Consider flavor rotations of the first two rows, right rotations
of the two columns and gauge transformations. Denote the
derivatives along these orbits by $\mathcal F_r,R_r^{\rm orb}$
and $g$, respectively. The corresponding tangent vectors are
\[
 i\sigma_r A/2,\qquad -iA\sigma_r/2,\qquad iA ,
\]
where the Pauli matrices on the left act only on the first two
rows. For $r=1,2$ the Gram matrix of the flavor and right
rotations is
\[
 \frac{s^2}4\begin{pmatrix}1&-e\\-e&1\end{pmatrix}.
\]
For the third axis $R_3^{\rm orb}=-\mathcal F_3$ and the Gram
matrix of the flavor and gauge rotations is
$s^2\left(\begin{smallmatrix}1/4&d/2\\d/2&1\end{smallmatrix}\right)$.
Although Gauss' law bounds the orbital gauge momentum by the
fermionic gauge charge, the gauge and flavor directions are
not orthogonal. We must include both when inverting the metric.
The angular kinetic energy involves this inverse metric. Inverting
the two-by-two matrices gives the following lower bound in units
of $2/s^2$,
\begin{equation}
 \sum_{r=1,2}\frac{\|\mathcal F_r\|^2+\|R_r^{\rm orb}\|^2+
                     2e\Re\langle\mathcal F_r,R_r^{\rm orb}\rangle}{d^2}
 +\frac{\|\mathcal F_3-dg/2\|^2}{e^2}+\frac{\|g\|^2}{4}.
 \label{pair:inverse}
\end{equation}
Here $\|\mathcal F_r\|$ denotes the norm of the derivative of a
normalized angular wavefunction at fixed $a,b$, and similarly
for the other derivatives.

Shift the third components to $\mathcal F_3-dg/2$ and
$R_3^{\rm orb}+dg/2$. They are equal and opposite. Denote their
common squared norm by $t$ and the norms of the shifted flavor
and right triples by $A_F$ and $A_R$. Applying Cauchy's inequality
to the first two components and dropping $\|g\|^2/4$ bounds
\eqref{pair:inverse} below by
\[
 \frac{A_R^2+A_F^2-2t-2e\sqrt{(A_R^2-t)(A_F^2-t)}}{d^2}
 +\frac t{e^2}.
\]
At fixed $A_R,A_F$ the derivative of this expression with respect
to $t$ is at least $e^{-2}-2/(1+e)\ge0$. Setting $t=0$ therefore
gives a lower bound for every distribution of angular momentum
among the three axes.

We must also include flavor rotations mixing either of the first
two rows with any of the remaining $n-2$ rows. For the usual
real and imaginary off-diagonal generators these directions are
mutually orthogonal and orthogonal to the previous ones. Their
squared lengths are $a^2/2$ or $b^2/2$, at most $s^2/4$.
If $C$ is the sum of the squared derivative norms in these
directions, they contribute at least $2C/s^2$ to the energy.
For $n=2$, $C=0$. Rotations confined to the last $n-2$ rows
leave $A$ fixed, and any remaining diagonal generator orthogonal
to these rotations and $\mathcal F_3$ acts by a multiple of $g$.
Thus with $B^2=A_F^2+C$ we have
\[
 A_R=j_i+O_n(1),\qquad B=f_i+O_n(1).
\]
Indeed $\|g\|\le2n$ and the fermion generators are bounded at
fixed $n$. As in Section~\ref{sec:singlet-energy}, we rotate
the derivatives after taking them, so their summed squared
norms are unchanged and we never differentiate the singular
vectors. The bounded shifts are made
\emph{before} dividing by a possibly small moment of inertia.
Combining the estimates and using $A_F\le B$ gives the bound
on the hypermultiplet kinetic energy
\[
 T_q\ge\frac2{s^2}\left[B^2+\frac{(A_R-eA_F)^2}{d^2}\right]
 \ge\frac2{s^2}\left[B^2+\frac{(A_R-eB)_+^2}{d^2}\right].
\]
Here $x_+=\max\{x,0\}$. The configurations with $a=b$ or $b=0$
have measure zero. Integrating the nonnegative bounds over
successively larger subsets of $a>b>0$ gives the bound on the
full kinetic energy in the hypermultiplet coordinates.

Consider a constituent with $\max(j_i,f_i)\ge\eta k$ for fixed
$\eta>0$. We will see that the centrifugal barriers make the
negative fermion contributions subleading. The last bracket in
the bound on $T_q$ is at least $\max(A_R^2,B^2)$. For $A_R>eB$
this follows from
\[
 B^2+\frac{(A_R-eB)^2}{d^2}
 = A_R^2+\frac{(B-eA_R)^2}{d^2}.
\]
Thus $T_q\ge c_\eta k^2/s^2$ for sufficiently large $k$, with
$c_\eta>0$. The transverse orbital degree gives a second barrier
with leading term $2k^2/x^2$, where $x=|x_i|$.

The fermion terms can lower the energy by at most $2nx+4s$.
To leading order the transverse barrier and the mixed potential
satisfy
\[
 \frac{2k^2}{x^2}+\frac{x^2s^2}{2}\ge 2ks .
\]
It therefore suffices to set aside a fraction of order $1/k$
of these terms to compensate for $4s$. Similarly,
$c_\eta k^2/s^2+x^2s^2/2\ge\sqrt{2c_\eta}\,kx$ compensates for
$2nx$ using another fraction of order $1/k$. The total relative
error, including the bounded shift in the transverse degree, is
$O_{n,\eta}(k^{-1})$.

Minimizing over $x$ gives $2ks$ to leading order. Put
$s=k^{1/3}u$ and write $J=A_R/k$, $F=B/k$ for the scaled charges
of this constituent. For $J\ge F$ we obtain \eqref{pair:inertia}
in units of $k^{4/3}$, since
\[
 2\left[F^2+\frac{(J-eF)^2}{1-e^2}\right]
 =\frac{(J-F)^2}{1-e}+\frac{(J+F)^2}{1+e}.
\]
By the arithmetic-geometric mean inequality the term proportional
to $(J-F)^2$ and the quartic potential in \eqref{pair:inertia}
sum to at least $(J-F)u\sqrt{(1+e)/2}$. Minimizing the remaining
linear and inverse square terms in $u$ gives the lower bound
\begin{equation}
 \frac32\left[(J+F)\left(J-F+2\sqrt{\frac2{1+e}}\right)\right]^{2/3}.
 \label{pair:retain}
\end{equation}
For $F>J$ we minimize $2u+2F^2/u^2$ after dropping the other
nonnegative terms. Using $\sqrt{2/(1+e)}\ge1$ in
\eqref{pair:retain}, we obtain a lower bound independent of the
shape in both cases. It is $\tfrac32 H(J,F)^{2/3}$ with
\[
 H(J,F)=\begin{cases}
 (J+F)(2+J-F)& J\ge F,\\
 4F&J<F .
 \end{cases}
\]
If both charges of a constituent are below $\eta k$, we use
positivity of its physical Hamiltonian and count its energy as
zero in the lower bound. Setting both its scaled charges to zero
then relaxes the constraints in \eqref{pair:triangles} by at most
$2\eta+O_n(k^{-1})$ for the pair. Since $H\ge4F$ and
$H\ge\min\{J(J+2),4J\}$, bounded scaled energies imply bounded
individual charges in scaled units, even when the two flavor
charges nearly cancel. We can therefore take convergent
subsequences. Taking the lower limit as $k\to\infty$ at fixed
$\eta$ and then letting $\eta\downarrow0$ restores
\eqref{pair:triangles} for the limiting charges $J_i,F_i$.

\subsection{The asymmetric division of charge}

The bound independent of shape allows a particularly inexpensive
division of charge. Give one D0-brane all the R-spin and flavor,
$(J_1,F_1)=(3+\delta,1+\delta)$, and leave the other uncharged.
Writing $H_i=H(J_i,F_i)$, we then have $H_1=16+8\delta$ and
$H_2=0$.

For \eqref{pair:retain} to approach the bound independent of shape,
the two singular values of the charged constituent would have to
become equal.
But as $e\to1$ the moment of inertia for the difference of the
two rotations vanishes. Here $J_1-F_1=2$, so the corresponding
energy in \eqref{pair:inertia} diverges at fixed $u$. Retaining
the shape dependence gives a uniform improvement even when the
second D0-brane carries a small fraction of the charges.

Order the constituents so that $H_1\ge H_2$ and put
\[
 t=H_2,\qquad M=16+8\delta,\qquad Z=M+\frac1{40}.
\]
Our goal is a lower bound $\tfrac32 Z^{2/3}$ on the sum of the
energies in units of $k^{4/3}$. For $t\ge1/32$ we will show that
\[
 H_1^{2/3}+t^{2/3}>Z^{2/3}.
\]
For smaller $t$ we need the stronger estimate on the first
constituent alone.

Suppose first that $t\le1/32$. The definition of $H$ gives
$H_i\ge4F_i$ and $H_i\ge(J_i+1)^2-(F_i-1)^2$. Hence $F_2\le1/128$ and
$(J_2+1)^2\le t+(F_2-1)^2\le1+t$. Thus $J_2\le1/64$ and
\[
 D=J_1-F_1\ge2-3/128,\qquad L=J_1+F_1\ge4-3/128 .
\]
Here we used both flavor inequalities in \eqref{pair:triangles}.
For $e\le7/8$ the expression inside the brackets in
\eqref{pair:retain} is at least $L(D+33/16)>Z$.
For $e\ge7/8$ drop the quartic in \eqref{pair:inertia}.
The remaining energy is at least $2u+(8D^2+L^2/2)/u^2$.
Its minimum is $3(8D^2+L^2/2)^{1/3}$, again greater than
$\tfrac32 Z^{2/3}$.

At the other extreme, for $t\ge567/100$ we have
$H_1^{2/3}+t^{2/3}\ge2t^{2/3}>Z^{2/3}$ since $8t^2>Z^2$.
It remains to treat $1/32\le t\le567/100$. Set $w=F_2\le t/4$.
Again $J_2+1\le\sqrt{t+(1-w)^2}$. Combining this with
$J_1+J_2\ge3+\delta$ and $|F_1-1|\le w+\delta$ gives
\[
 H_1\ge (5+\delta-\sqrt{t+(1-w)^2})^2-(w+\delta)^2 .
\]
The quadratic terms in $w$ cancel, leaving a concave function.
Its minimum on an interval is at one of the endpoints. For
$t\le4$ the endpoints $w=0,t/4$ give the first two rows of
the table below. For $t\ge4$ we first use concavity on
$0\le w\le1$. At $w=1$ the bound is
$(5+\delta-\sqrt t)^2-(1+\delta)^2$.

On $1\le w\le t/4$ we are done if $H_1\ge8$ since
$8^{2/3}+4^{2/3}>Z^{2/3}$. Otherwise $4F_1\le H_1<8$,
so $|F_1-1|\le1$. Using $\sqrt{t+(1-w)^2}\le1+t/4$
gives the third row, which also bounds the endpoint $w=1$
from below.

For each candidate lower bound $v$ on $H_1$ it suffices to
prove $t^{2/3}+v^{2/3}>Z^{2/3}$. We use $x=\sqrt{1+t}$ in
the first row and $x=t$ in the other two. The first interval
has been enlarged slightly to give rational endpoints.
\[
\begin{array}{ccc}
 t & \text{candidate lower bound }v & \text{interval for }x\\[2pt]
 \hline
 x^2-1 &(5+\delta-x)^2-\delta^2 &[203/200,259/100]\\
 x &M-(2+\delta)x &[1/32,4]\\
 x &(4+\delta-x/4)^2-(1+\delta)^2 &[4,567/100]
\end{array}
\]
We can check these inequalities exactly. Put $X=t^{2/3}$,
$Y=v^{2/3}$ and $W=Z^{2/3}$. The identity
\[
 X^3+Y^3-W^3+3XYW
 =(X+Y-W)(X^2+Y^2+W^2-XY+XW+YW)
\]
has a strictly positive second factor. Thus $X+Y>W$ is
equivalent to $3XYW>Z^2-t^2-v^2$. Cubing both sides gives
the polynomial inequality
\[
 P(x)=27t^2v^2Z^2-(Z^2-t^2-v^2)^3>0 .
\]
For each interval $[a,b]$ in the table, the substitution
$x=(a+by)/(1+y)$ maps $0\le y<\infty$ onto $[a,b)$.
Clearing denominators gives the polynomial
\[
 (1+y)^p P\left(\frac{a+by}{1+y}\right),
 \qquad p=12,6,12
\]
for the three rows, respectively. For both $\delta=0$ and
$\delta=1/1000$ all $p+1$ coefficients are positive. One can
check this with rational arithmetic by replacing each $x^i$ in
$P$ by $(a+by)^i(1+y)^{p-i}$. Positivity of the coefficients
gives $P(x)>0$ throughout $[a,b)$, and the leading coefficient
is $P(b)>0$. This proves the lower bound in \eqref{pair:many}.

\section{A rotating configuration for several D4-branes}
\label{app:pair-packet}

For each value of $\delta$ it suffices to find a family of trial
states whose energies lie below the breakup threshold of
Appendix~\ref{app:pair-spin} for sufficiently large $k$.
We first minimize the classical
kinetic energy at fixed positions and angular momenta, subject
to Gauss' law. We then construct a quantum state with the quantum
numbers in \eqref{pair:rays} concentrated near the symmetry orbit
of the chosen configuration. We need no assumption that this
configuration minimizes the energy over all possible shapes.

\subsection{The classical kinetic energy}

Start with two flavors. Each half of the table specifies a
configuration $Z$ in the Cartesian coordinates of
Section~\ref{sec:pair-d4}. Divide every entry by $10^9$ and
use the resulting rational numbers exactly. The four entries
in each $X^\mu$ row are the coefficients of $T^A$ in order
$A=0,1,2,3$. In the $Y_c$ and $q_{af}$ rows they are the
quaternion components in order $j=1,\ldots,4$. For example,
the first row for $\delta=0$ gives
\[
 X^1=\frac{-142815154\,\one+41166879\,\sigma_1-80653155\,\sigma_2
                  +38298028\,\sigma_3}{\sqrt2\,10^9}.
\]
\begin{center}
\begingroup
\setlength{\tabcolsep}{1.8pt}
\scriptsize
\begin{tabular}{@{}l@{\hspace{.65em}}rrrr@{\hspace{1.35em}}rrrr@{}}
\toprule
&\multicolumn{4}{c}{$\delta=0$}&\multicolumn{4}{c}{$\delta=1/1000$}\\
\midrule
$X^1$ & $-142815154$ & $41166879$ & $-80653155$ & $38298028$ & $-142801132$ & $41162378$ & $-80640357$ & $38288486$\\
$X^2$ & $-234243139$ & $-112080074$ & $218889242$ & $-103861183$ & $-234236897$ & $-112072599$ & $218872939$ & $-103853846$\\
$X^3$ & $-213379715$ & $-43404174$ & $84478672$ & $-40049739$ & $-213368546$ & $-43401655$ & $84478278$ & $-40046439$\\
$X^4$ & $-192686096$ & $81102054$ & $-158716819$ & $75376910$ & $-192664791$ & $81089049$ & $-158693265$ & $75368039$\\
$X^5$ & $0$ & $3014$ & $7491$ & $12533$ & $-1$ & $6171$ & $9963$ & $14337$\\
\midrule
$Y_1$ & $-117793413$ & $-228368870$ & $36002668$ & $-78967950$ & $-117796341$ & $-228369603$ & $36003212$ & $-78969532$\\
$Y_2$ & $-119652484$ & $376095221$ & $-7471032$ & $20249764$ & $-119653498$ & $376095431$ & $-7470919$ & $20249961$\\
$Y_3$ & $159558104$ & $-157900994$ & $-14900124$ & $29775140$ & $159559794$ & $-157900895$ & $-14899567$ & $29776634$\\
\midrule
$q_{11}$ & $-179937256$ & $174591057$ & $-79287232$ & $-127888473$ & $-179930652$ & $174602481$ & $-79271132$ & $-127903530$\\
$q_{21}$ & $-193131575$ & $-87957805$ & $141934203$ & $255356885$ & $-193144672$ & $-87979948$ & $141951119$ & $255364992$\\
$q_{12}$ & $-162475121$ & $-238263740$ & $-48091657$ & $-1052645$ & $-162479551$ & $-238263935$ & $-48107466$ & $-1073913$\\
$q_{22}$ & $145081827$ & $-60692524$ & $320248407$ & $-55848576$ & $145112229$ & $-60697556$ & $320261827$ & $-55854340$\\
\bottomrule
\end{tabular}
\endgroup
\end{center}
Each infinitesimal rotation or gauge transformation generates
a tangent vector to the symmetry orbit through $Z$. We assemble
these vectors into the columns of a $48\times23$ matrix $W$.
In the Euclidean metric of Section~\ref{sec:pair-d4} the Gram
matrix $W^tW$ is the matrix of moments of inertia for these
motions. We use the following generators.
\begin{itemize}
\item The ten plane rotations of $X$. The generator $P_{ab}$
takes component $b$ into $a$ and $a$ into minus $b$.
\item The three left multiplications $L_I,L_J,L_K$ divided by
two on $Y$, and the three right multiplications $R_I,R_J,R_K$
divided by two on both $Y$ and $q$, as in
Appendix~\ref{sec:d1-conventions}.
\item The three flavor variations $(-iIT,iTJ)$ of $(I,J)$,
with $T=\sigma_a/2$ on the two occupied axes.
\item The four gauge variations
$i([K,X],[K,Y],KI,-JK)$, with $K=\sigma_a/2$ for $a=0,1,2,3$.
\end{itemize}
The momentum conjugate to each motion is the inner product of
its tangent vector with the Cartesian momentum $p$. Denote by
$m$ the prescribed momenta divided by $k$ in the limit of large
$k$. The shifts by one and four in \eqref{pair:rays} drop out
in this limit. The entries along $P_{12},P_{34},R_K/2$ and
the flavor generator $\sigma_3/2$ are $2,2,3+\delta,1+\delta$,
respectively. All other entries vanish.

In these scaled units the constraints are $W^tp=m$. Minimizing
$|p|^2/2$ with Lagrange multipliers $\lambda$ gives $p=W\lambda$.
For both configurations $W$ has rank 23, so
\[
 p_{\min}=W(W^tW)^{-1}m,\qquad
 K=\tfrac12m^t(W^tW)^{-1}m .
\]
Reversing all the momenta leaves $K$ unchanged. Although the
four gauge momenta vanish by Gauss' law, the gauge directions
need not be orthogonal to the rotation directions. Omitting them
before inverting the matrix would allow the minimizer to carry
gauge charge.

The cube of the energy coefficient after minimizing over the
overall scale in \eqref{pair:dilation} is $27K^2V(Z)/4$. Both
$K$ and the potential \eqref{pair:V} are rational for the
coordinates in the table. We give their approximate values
and compute the last column exactly before rounding either one.
\[
\begin{array}{cccc}
 \delta & K\ \text{(approx.)}&V\ \text{(approx.)}
 &\lfloor 10^{12}\,27K^2V/4\rfloor\\ \hline
 0&60.065548&0.033918885&826030771119019\\
 1/1000&60.088603&0.033914214&826551165378901
\end{array}
\]
If the last entry in a row is $N$, the cube lies between
$N/10^{12}$ and $(N+1)/10^{12}$. Taking cube roots gives
approximately $9.3827917062$ and $9.3847616594$, respectively.
Rounding upwards to six decimal places gives the coefficients
in \eqref{pair:many}.

\subsection{The stabilizer and the wavefunction}

To specify a wavefunction on the orbit, we must know which
group elements leave $Z$ fixed. These elements form its
\emph{stabilizer}. If $h$ belongs to the stabilizer, then $g$
and $gh$ describe the same point on the orbit and must give
the same value of the wavefunction.

For $n>2$ we put the two flavors in the table along the first
and last flavor axes and set $q_{af}=0$ for $1<f<n$.
We can now determine the stabilizer for all $n\ge2$ at once.

Write $A$ for the $5\times3$ traceless part of the transverse
array and $c$ for its trace column. At both points $(A,c)$ has
rank four, the three rows $Y_c$ have rank three and the
two-by-two submatrix of $I$ on the occupied flavors is invertible.
With $M=A^tA$ and $v=A^tc$, direct evaluation with the rational
coordinates gives $\det(v,Mv,M^2v)\ne0$ in both cases. Keeping
the full precision matters here since both determinants are of
order $10^{-21}$.

An adjoint color rotation that can be undone by a transverse
rotation must preserve the inner products of the columns of
$(A,c)$. It therefore commutes with $M$ and fixes $v$. It fixes
$Mv$ and $M^2v$ as well. These three vectors form a basis of
color space, so the adjoint color rotation is the identity and
the gauge transformation is central. The proper transverse
and parallel rotations now fix four independent vectors in
five dimensions and three in four dimensions, respectively.
Both rotations are therefore the identity on $X$ and $Y$.
The full stabilizer in
$\U(2)\times\Spin(5)\times\SU(2)_L\times\SU(2)_R\times\SU(n)$
therefore consists of
\[
 U=z\one_2,\quad g_5=\pm1,\quad g_L=g_R=\zeta\one_2,
 \quad F=(\zeta z)\one_{\{1,n\}}\oplus D,\quad
 (\zeta z)^2\det D=1 ,
\]
where $\zeta=\pm1$, $|z|=1$ and $D\in\U(n-2)$. For $n=2$
we omit $D$ and set $\det D=1$. The restriction on $F$ follows
from $\zeta z I=IF$ and the corresponding equation for $J$.

Why does adding flavors leave the classical bound unchanged?
Rotations mixing the two occupied flavors with the other $n-2$
give tangent vectors supported entirely in the previously empty
flavor directions. They are orthogonal to the columns of $W$
and their prescribed momenta vanish. Rotations among the empty
flavors leave the configuration fixed. The extra diagonal flavor
generator acts on the two occupied flavors by a common phase,
which can be undone by a gauge transformation. Thus $p_{\min}$
already satisfies all the additional constraints, and both $K$
and $V$ are unchanged.

We next choose a unit highest weight vector $v_\tau$ in the
representation $\tau=\tau_k$ of \eqref{pair:rays}, with the
Cartan directions chosen as above. Let $E_{1n}$ be the matrix
whose only nonzero entry is a one in row one and column $n$.
It is a highest weight vector of the adjoint representation
of $\SU(n)$. For $l=(1+\delta)k+4$, the tensor product
$E_{1n}^{\otimes l}$ is a highest weight vector of weight
$l\theta$. We use it for the flavor part of $v_\tau$.
Since $F$ acts by the same phase on the first and last axes,
$FE_{1n}F^{-1}=E_{1n}$. The $\Spin(5)$ weights are integral,
the left spin is zero and the R-spin is an integer. Thus the
rotation centers also fix $v_\tau$.

We need a unit fermion state $a$ fixed by the same stabilizer.
For each of two fixed complex spin components, fill all $2n$
color and flavor modes of the fundamental fermions. This creates
$4n$ fermions. Filling complete flavor multiplets gives a flavor
singlet, and the gauge factor $(\det U)^{2n}$ cancels the
vacuum factor $(\det U)^{-2n}$ of Appendix~\ref{app:pair-model}.
Pair the traceless adjoint fermions as in that appendix and
choose the trace fermions in a state on which the $\Spin(5)$
center acts as $+1$. The paired vacuum is a $\Spin(5)$ singlet
and $4n$ is even, so the $\Spin(5)$ center fixes $a$.
By Appendix~\ref{app:pair-model}, the product of all three
rotation centers acts as the gauge transformation $-\one_2$.
Gauge invariance therefore implies that the simultaneous sign
change in $\SU(2)_L$ and $\SU(2)_R$ fixes $a$ as well.

We localize the wavefunction in the directions perpendicular to
the orbit of $b_0Z$ and specify its angular dependence using
the representation $\tau$. Sufficiently close to the orbit
each point has a unique nearest point $g b_0Z$ on it. Write the
point as $g(b_0Z+y)$ with $y$ perpendicular to the orbit at
$b_0Z$. Let $\phi_\epsilon$ be a smooth radial function supported
in $|y|<\epsilon$, obtained by rescaling a fixed nonzero function.
Define a matrix of wavefunctions
\[
 {\cal W}\big(g(b_0 Z+y)\big)
   =\phi_\epsilon(y)\,S(g)|a\rangle\langle v_\tau|D_\tau(g)^{-1} .
\]
Here $S(g)$ acts on the fermion states and $D_\tau(g)$ acts
in $\tau$, with trivial gauge action. Replacing $(g,y)$ by
$(gh,h^{-1}y)$ for $h$ in the stabilizer leaves the expression
unchanged since $\phi_\epsilon$ is radial and $h$ fixes both
$a$ and $v_\tau$. We extend $\mathcal W$ by zero outside this
neighborhood.

Each column is a fermion-valued wavefunction. Under a symmetry
transformation $g'$ the columns transform according to
\[
 S(g')\,\mathcal W(g'^{-1}Z')=\mathcal W(Z')D_\tau(g') .
\]
In particular each column obeys Gauss' law. Since the inner
product and Hamiltonian are invariant, Schur's lemma implies
that the overlap matrix and the Hamiltonian matrix in this
basis are each proportional to the identity.%
\footnote{Schur's lemma states that a linear operator commuting
with every element of an irreducible complex representation is
a multiple of the identity. Here both matrices commute with
$D_\tau(g')$ for all $g'$.}
The pointwise sum of the squared norms of the columns is
$|\phi_\epsilon(y)|^2$, so the overlap matrix is nonzero.
We can compute the mean energy of any column by dividing the
sum of the diagonal Hamiltonian matrix elements by the sum of
the squared norms of all the columns.

Differentiating $D_\tau(g)^{-1}$ along the orbit gives mean
momenta $-km+O(1)$ in the directions used to define $W$. The
minus sign comes from the inverse and drops out of the kinetic
energy. To estimate the fluctuations we use the same argument
as in \eqref{comb:b-casimir-residual}. In a highest weight state
the commuting Cartan generators have definite values and the
remaining generators have zero mean. The sum of the variances
is therefore the quadratic Casimir minus the squared length
of the highest weight.

For $\Spin(5)$ the weights are $(\lambda_1,\lambda_2)=(2k+1,2k)$.
With $j_R=(3+\delta)k$ and the flavor normalization of
Appendix~\ref{app:pair-spin}, the three nonzero contributions are
\[
 \begin{aligned}
 \Spin(5):\quad &
 \lambda_1(\lambda_1+3)+\lambda_2(\lambda_2+1)
 -\lambda_1^2-\lambda_2^2=8k+3,\\
 \SU(2)_R:\quad & j_R(j_R+1)-j_R^2=(3+\delta)k,\\
 \SU(n):\quad & l(l+n-1)-l^2=(n-1)l .
 \end{aligned}
\]
The large angular momenta are of order $k$ while the root mean
square fluctuations are at most of order $\sqrt k$ for fixed
$n$. Derivatives of the fermion action $S(g)$ are bounded at
fixed $n$. Thus at $b_0Z$, where the metric in the directions
of $W$ is $b_0^2W^tW$, the leading angular kinetic
energy is $k^2K/b_0^2$ with corrections of order $k$.

At the orbit the normal and tangent directions are orthogonal.
Moving a distance $\epsilon$ changes the inverse metric and the
potential by $O(\epsilon)$ in smooth local coordinates. After
dilating all coordinates by $k^{1/3}$ and dividing the energy
by $k^{4/3}$, the mean energy in these units is bounded above by
\[
 \frac{K}{b_0^2}+b_0^4V(Z)
 +O_{n,Z,b_0}\!\left(\epsilon+k^{-1}
               +\frac1{k\epsilon}+\frac1{k^2\epsilon^2}\right).
\]
Each derivative of the normal profile introduces a factor of
order $1/\epsilon$. The last two terms bound the cross term
with an angular derivative and the normal kinetic energy,
respectively. The fermion couplings are linear in the coordinates
and contribute only $O(k^{-1})$ in these units. Choosing
$\epsilon=k^{-1/2}$ makes the relative width of the packet tend
to zero while keeping the localization energy subleading. The
total error is then $O(k^{-1/2})$. Minimizing the leading energy
over $b_0$ gives $b_0^6=K/(2V(Z))$ as in \eqref{pair:dilation}
and proves both upper bounds in \eqref{pair:many}. The size of
the neighborhood and the error constants can depend on $n$.

\clearpage
\renewcommand{\bibsection}{\section*{\refname}\addcontentsline{toc}{section}{\refname}}
\setlength{\bibsep}{3pt plus 1pt minus 1pt}
\providecommand{\href}[2]{#2}\begingroup\raggedright\endgroup

\end{document}